\documentclass[aps,prl,reprint,floatfix,amsmath,amssymb,nofootinbib]{revtex4-2}
\usepackage{graphicx}
\usepackage{xcolor}
\usepackage[colorlinks=true,citecolor=blue!55!black,linkcolor=blue!55!black,urlcolor=blue!55!black]{hyperref}
\hypersetup{pdftitle={Direction of One-Way Quantum Steering},pdfauthor={Qiu-Cheng Song and Joonwoo Bae}}
\newcommand{\Tr}{\operatorname{Tr}}
\newcommand{\id}{\mathbb I}
\newcommand{\ket}[1]{\lvert #1\rangle}
\newcommand{\pr}[1]{\ket{#1}\!\langle #1\rvert}
\newcommand{\diag}{\operatorname{diag}}
\begin{document}
\title{Direction of One-Way Quantum Steering}
\author{Qiu-Cheng Song$^{1}$}
\email{songqiucheng@kaist.ac.kr}
\author{Joonwoo Bae$^{2}$}
\email{joonwoo.bae@kaist.ac.kr}
\affiliation{$^{1}$Information \& Electronics Research Institute, Korea Advanced Institute of Science and Technology (KAIST), 291 Daehak-ro, Yuseong-gu, Daejeon 34141, Republic of Korea}
\affiliation{$^{2}$School of Electrical Engineering, Korea Advanced Institute of Science and Technology (KAIST), 291 Daehak-ro, Yuseong-gu, Daejeon 34141, Republic of Korea}
\begin{abstract}
Quantum steering can be one-way: Alice steers Bob, not vice versa. We show that invertible local filters can make a steerable state one-way if and only if every impossible coincidence of outcomes has a classical explanation. For two qubits filters can always reverse the direction. With more levels it can be intrinsic: No local operations and classical communication (LOCC) on single pairs reverse it, but for some states LOCC on two pairs does. We demonstrate that every steerable bound entangled state can be made one-way, and for every $N$ some such states have a direction that no LOCC on $N$ copies reverses.
\end{abstract}
\maketitle

\emph{Introduction.---}Entanglement is shared by two parties, yet its certification may depend on which party's measuring device is trusted. By measuring her half of an entangled pair and reporting the outcome, Alice can prepare different ensembles of the same density operator on Bob's side \cite{epr,sch}. If no common ensemble prepared in advance explains all her reports, Alice steers Bob. Bob thereby certifies entanglement while trusting only his own device \cite{wiseman,review}, as in one-sided device-independent cryptography \cite{branciard}.

For some states Alice can steer Bob but not vice versa \cite{midgley,bowles14,quintino,bowles16}, and then only her device may remain untrusted. One-way steering has been observed \cite{handchen,wollmann,sunk,multiset,tischler,certify}. Local filters, losses, and noise can create it or change its direction for special states \cite{pramanik,hao,zeng,unlimited,qin}. Steering is possible even with bound entangled states \cite{moroder,vb}, from which no singlets can be distilled \cite{hordistill}. To our knowledge no bound entangled state has been shown to be one-way steerable, although known results on noise and loss imply examples \cite{unlimited,critical,flagged}. In these examples a filter that heralds the particle restores the lost direction.

In this Letter we address three questions. Which states can be made one-way? The answer (Theorem~1) rests on impossible coincidences, pairs of local outcomes that never occur together \cite{epr}. Such a coincidence has a classical explanation if in every run one of the two outcomes is impossible by itself. Invertible local filters can make a steerable state one-way if and only if all its impossible coincidences have such an explanation. Otherwise both parties can steer, and no such filter changes this.

\begin{figure}[t]
\includegraphics[width=\columnwidth]{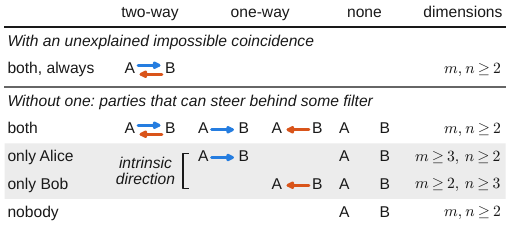}
\caption{Steering patterns that invertible local filters can produce from an entangled state, for measurements with two outcomes. Arrows point from the steering to the steered party. States without an unexplained impossible coincidence are sorted by the parties that can steer behind some filter. In the shaded rows the direction of one-way steering is intrinsic: No LOCC on single pairs lets the other party steer. The last column gives the dimensions of Alice ($m$) and Bob ($n$) for which such states exist. For general measurements and $m,n\ge3$ bound entangled states occur in the second to fourth row.}
\label{classes}
\end{figure}

What sets the direction? For two qubits it always comes from unequal local filters on a symmetric state. After noise on one qubit of a Bell pair it points to this qubit, for projective measurements (Theorem~2). Can the direction be reversed? Filters can do this whenever a qubit steers by projective measurements. If the steering party has more levels, the direction can instead be intrinsic to the state: No local operations and classical communication (LOCC) on single pairs let the other party steer, but for some states LOCC on two pairs reverses the direction (Theorem~3 and Fig.~\ref{classes}). To our knowledge no intrinsic direction was known. Bound entangled states show both kinds of one-way steering, and for every $N$ some have a direction that no LOCC on $N$ independent pairs reverses (Theorem~4).

We consider bipartite states of finite dimension, and single pairs unless stated otherwise. Joint measurements on many pairs can restore a lost direction \cite{superactivation,barizien,zwc}.

\emph{Which states can be made one-way?---}Suppose Bob wants to steer Alice with a state $\rho$. She trusts only her device. When his device reports outcome $i$ of measurement $y$, she holds the unnormalized state $\sigma_{i|y}$. A local-hidden-state (LHS) model explains all reports without entanglement: Alice's system comes from an ensemble $H$ of states, and Bob's device knows the state $\lambda$ and reports $i$ with a probability $p(i|y,\lambda)$,
\begin{equation}
 \sigma_{i|y}=\int p(i|y,\lambda)\,H(d\lambda),\qquad
 \int H(d\lambda)=\rho_A .
 \label{lhs}
\end{equation}
Bob can steer Alice if no such model explains all his positive operator-valued measures (POVMs). If either party can steer, the state is steerable. If only Alice can, it is one-way and its steering points to Bob.

A local filter $F$ maps $\rho$ to $F\rho F^\dagger$, up to normalization, and succeeds with some probability. It is invertible if another filter can undo it. Filters and LOCC protocols are completed before any measurement is chosen, so that no later outcome is discarded. A filter of the trusted party turns LHS models into LHS models \cite{quintino,ku}. If Alice steers, Bob is trusted, and his invertible filters do not matter.

Restrict Alice and Bob to the supports of their local states, of dimensions $m,n\ge2$. An impossible coincidence is a product vector $\ket{a,b}$ with $\rho\ket{a,b}=0$, so that Alice never finds $a$ together with Bob's $b$. It has a classical explanation if $\rho$ is a mixture of a state in which Alice never finds $a$ and a state in which Bob never finds $b$. Such a mixture exists if and only if \cite{sm}
\begin{equation}
 \langle e,b|\rho|a,f\rangle=0\quad\text{for all }e,f .
 \label{control}
\end{equation}
Different coincidences may have different explanations, whereas an LHS model must explain all measurements by one ensemble.

\textbf{Theorem 1 (Control).} \emph{If every impossible coincidence of a state has a classical explanation, each party has an invertible local filter behind which it cannot steer by any POVMs. Otherwise both parties can steer by projective measurements, whatever invertible local filters they first apply.}

The second statement is known \cite{song,boundary,rankzc} (see also Refs.~\cite{purestate,wang}): A single nonzero element in Eq.~\eqref{control} suffices for two-way steering. The converse is new: Nothing else keeps a party from switching off its steering.

One photon shared by two parties illustrates the second statement. They never both find it. If in every run it is with one party or the other, this is explained. Let these alternatives instead be coherent with a visibility $V$ \cite{guerreiro}. If Bob finds the photon, Alice has none. If he tilts his projector slightly and accepts $\ket1+u\ket0$, the weight with which Alice has the photon grows as $u^2$, but the coherence of her state grows as $Vu$. Hidden states that supply this coherence carry a weight that does not shrink with $u$, and very different tilts need different hidden states. An LHS model for all tilts would need infinite weight. Bob can thus steer for every $V\ne0$.

For the first statement let Bob's filter $\pr q+t_B(\id-\pr q)$ keep a generic ray $q$ and weaken all orthogonal ones. It does not change which normalized states he can prepare for Alice, but for small $t_B$ it makes most of them rare. If Eq.~\eqref{control} holds for every impossible coincidence, such coherence is absent, and all these states are mixtures of finitely many fixed ones, which can serve as hidden states (End Matter). States of full rank have no impossible coincidences. Every steerable one can thus be made one-way. Strong losses, which add a level, were known to do this \cite{unlimited,critical}. With LOCC every two-way steerable state can be made one-way in either direction, because a little white noise gives full rank without ending the steering.

\emph{What sets the direction?---}For two qubits an impossible coincidence with a classical explanation implies that the state is separable, and one without implies two-way steering \cite{song,boundary}. Every other state has, with Pauli matrices $\sigma_i$, the form \cite{verstraete,sm}
\begin{equation}
 \rho\propto(A\otimes B)\,\chi\,(A\otimes B)^\dagger,\quad
 \chi=\tfrac14\Bigl(\id+\sum_is_i\,\sigma_i\otimes\sigma_i\Bigr).
 \label{normal}
\end{equation}
The Bell-diagonal state $\chi$ is symmetric under exchange of the parties, and all asymmetry of $\rho$ comes from the invertible filters $A$ and $B$. Up to local unitaries these are given by $A^\dagger A\propto\id+\boldsymbol\alpha\cdot\boldsymbol\sigma$ and $B^\dagger B\propto\id+\boldsymbol\beta\cdot\boldsymbol\sigma$ with vectors $\boldsymbol\alpha$ and $\boldsymbol\beta$ shorter than one. Because the filter of the trusted party does not matter, one set $\mathcal S$ of vectors decides about both directions for a given $\chi$ and a unitarily invariant class of measurements: Alice can steer if and only if $\boldsymbol\alpha\in\mathcal S$, and Bob if and only if $\boldsymbol\beta\in\mathcal S$.

The density matrix of an X state has in suitable local bases nonzero elements only on the two diagonals. Both vectors then lie on one axis, which we call the third. Let $\bar s$ be the mean length of $(s_1e_1,s_2e_2,s_3e_3)$ for random unit vectors $\mathbf e$.

\textbf{Theorem 2 (Direction).} \emph{For two qubits let both parties measure projectively, or both by POVMs with at most three outcomes. (a) If the local state of one qubit is maximally mixed, one-way steering can only point to the other qubit. (b) One-way steering with an X state can only point to the qubit whose local state is purer. (c) For a state \eqref{normal} no local filters let either party steer if $\bar s\le1/2$, and some let both parties steer if $\bar s>1/2$.}

Part~(a) covers a source in Alice's laboratory that sends one qubit of a Bell pair to Bob. Whatever noise acts on the way, Alice's local state stays maximally mixed. Bob can thus steer only if she can, and one-way steering points to the noisy qubit. If Bob's qubit suffers only amplitude damping at zero temperature, an unexplained impossible coincidence remains, and both parties can steer until the decay is complete. If a warm environment also excites it, the coincidence becomes possible, and Bob's steering can end first. The proof leads from $\boldsymbol\beta$ to $-\boldsymbol\alpha$ by steps that preserve steering (End Matter).

\begin{figure}[t]
\includegraphics[width=\columnwidth]{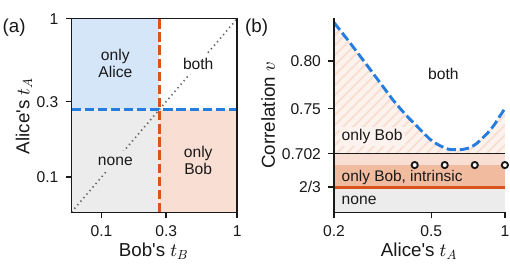}
\caption{Direction of steering behind local filters. (a) Werner state with singlet weight $w=0.7$ behind $\diag(1,t_A)$ of Alice and $\diag(1,t_B)$ of Bob with $0<t_A,t_B\le1$, for projective measurements. Each party can steer if and only if its own amplitude exceeds about $0.267$. The local states are equally pure on the dotted diagonal. (b) State~\eqref{spinone} of Alice's qubit behind $\diag(1,t_A)$ and Bob's unfiltered spin 1. By measurements with two outcomes Bob can steer above the line at $v=2/3$ and only there. By projective measurements Alice can steer above the dashed curve. Between $v=2/3$ and the thin line at $v=0.702$ no filter lets her steer by measurements with two outcomes, and the direction is intrinsic. In the dark band, up to $v=0.69$, this holds for all POVMs (proved with models at the circles). Dashed lines and the regions they bound are numerical, all else is proved.}
\label{direction}
\end{figure}

In part~(b) the party with the longer vector has the purer local state. If $\mathcal S$ contains a vector on the axis, it contains all shorter ones \cite{sm}. The party with the purer local state is thus the first to lose its steering. The first known one-way two-qubit states \cite{bowles14} and all filtered Werner states follow the rule [Fig.~\ref{direction}(a)]. Other states can violate it, and two states with the same local states and the same spectrum can even be one-way in opposite directions \cite{sm}.

In part~(c) the number $\bar s$, which follows from the density matrix \cite{verstraete,sm}, decides whether $\chi$ itself is steerable \cite{jevtic,nguyenvu}. If $\chi$ is not, as for about $57\%$ of random entangled two-qubit states (Hilbert--Schmidt measure) \cite{sm}, neither party can steer with up to three outcomes after any LOCC on single pairs. If $\bar s\le0.467$, this holds for all POVMs \cite{sm}.

Would POVMs with four outcomes change Theorem~2? Not if $5\%$ of their answers are random \cite{sm}. Numerical evidence says no in general \cite{nguyen}, with a proof for Bell-diagonal states \cite{unital,ens}. For X states with a single nonzero element above the main diagonal parts~(a) and~(b) hold for all POVMs if $|s_3|\le0.95$, $|s_1|\ge0.39$, or a diagonal element vanishes \cite{sm}. This covers Bell pairs after amplitude damping at any temperature, depolarization, or energy-basis dephasing of one qubit. With Werner states of singlet weight $w\le1/2$ no POVMs behind any filters show steering or violate a Bell inequality \cite{sm}, which was known for $w\lesssim0.366$ \cite{hirsch}.

\emph{Can the direction be reversed?---}For two qubits it always can, also for all POVMs. Filters that exchange $\boldsymbol\alpha$ and $\boldsymbol\beta$ also exchange the roles of Alice and Bob, as demonstrated for one family of states \cite{hao}.

\textbf{Theorem 3 (Reversal).} \emph{(a) If Alice holds a qubit and can steer by projective measurements, an invertible filter of Bob lets him do so as well, whatever his dimension. If only Alice could steer before, an invertible filter of hers then switches off her steering and completes the reversal. (b) For all dimensions $m\ge2$ of Alice and $n\ge3$ of Bob there is a nonempty open set of states with an intrinsic direction: Bob can steer, while Alice cannot by any POVMs, even after any LOCC on single pairs. With two independent pairs in any states of this set, however, an LOCC protocol reverses the direction with certainty.}

Part~(a) rests on a duality. If Alice measures her spin along the unit vector $\mathbf m$, her two outcomes leave Bob with $\frac12[\rho_B\pm Y(\mathbf m)]$, where $Y(\mathbf m)$ is linear in $\mathbf m$. If no hidden states explain these operators for all $\mathbf m$, a positive operator $K$ on Bob's side reveals this. Behind the filter $K^{1/2}$ the sign of $K^{1/2}Y(\mathbf m)K^{1/2}$ is correlated with Alice's spin along $\mathbf m$, by more than $1/2$ on average over $\mathbf m$ (End Matter). Hidden states of Alice allow at most $1/2$, the average of $|\mathbf n\cdot\mathbf m|$ for a Bloch vector $\mathbf n$ of unit length. Bob can thus steer. Alice's filter exists by Theorem~1.

\emph{An intrinsic direction.---}For part~(b) let Bob hold a spin 1 with spin matrices $J_i$, and let
\begin{equation}
 \rho_v=\tfrac16\Bigl(\id-v\sum_i\sigma_i\otimes J_i\Bigr),\qquad0\le v\le1 .
 \label{spinone}
\end{equation}
For $v=1$ this is a singlet whose second qubit has passed an optimal cloning machine \cite{gisinmassar}. The two copies form Bob's spin. White noise lowers $v$. The state is entangled for $v>1/2$ \cite{schliemann}.

To steer, Bob chooses a random direction $\mathbf m$ and asks whether both copies point along $-\mathbf m$. The answer yes has probability $1/3$ and leaves Alice with the Bloch vector $v\mathbf m$. Let every yes score Alice's spin result $\pm1$ along $\mathbf m$ minus $\frac13$. A hidden state with the Bloch vector $\mathbf n$ gains only if $\mathbf n\cdot\mathbf m>\frac13$, and at most $\frac19$ on average. The mean score of $\rho_v$ is $\frac13(v-\frac13)$, and Bob can steer if $v>2/3$. At $v=0.69$ spin measurements along ten axes, with all three results, show this with at most $102\,000$ independent pairs, at $5\%$ significance and $95\%$ power \cite{sm}. The fidelity $0.82$ of photonic cloning \cite{fasel} corresponds to $v\simeq0.96$.

Alice is weaker, because her spin results have probability $1/2$ and leave his spin in a mixture even at $v=1$. Without a filter she can steer by projective measurements only if $v>3/4$ \cite{sm}. Behind a suitable filter projective measurements suffice for $v\ge0.7059$ [Fig.~\ref{direction}(b)]. We prove that no filter lets her steer by projective measurements of her qubit for $v\le0.702$, or by any POVMs for $v\le0.69$. The proof (End Matter) reduces all filters and POVMs to finitely many, for which a computer checks the responses of fixed hidden states in integer arithmetic \cite{hirsch,cavalcanti,hirschalg,porto,sm}.

For $2/3<v\le0.69$ the direction is intrinsic: The copies can steer Alice's qubit, but it cannot steer them behind any filter. Nor does LOCC on single pairs enable Alice, because its output is a mixture of filtered states. This output violates no Bell inequality. From two pairs, however, LOCC prepares two qubits in the state $\chi$ with $(s_1,s_2,s_3)=(v^2,v^2,-v)$ and $\bar s>1/2$, with which both parties can steer. A filter of Bob then leaves only Alice's steering, and no run is discarded \cite{sm}. If $v<0.69$, the intrinsic direction and its reversal by two independent pairs persist near $\rho_v$.

Theorem~2(a) has no analog for $d\ge3$ levels: After some noise on Bob's half of a maximally entangled pair only he can steer, and the direction is intrinsic \cite{sm}.

\emph{One-way steering with bound entanglement.---}The first known steerable bound entangled states \cite{moroder,vb} are, up to local filters, symmetric under exchange of the parties \cite{sm}. Yet bound entangled states allow both kinds of one-way steering, even without loss.

\textbf{Theorem 4 (Bound entanglement).} \emph{(a) A party that can steer with a bound entangled state can switch off its steering, for all POVMs, by an invertible local filter, and the state remains bound entangled. If both parties can steer, this makes the state one-way in the direction of choice. (b) For all dimensions $m,n\ge3$ and every $N$ there is a nonempty open set of bound entangled states with the following property: If $N$ independent pairs are in any states of this set, Bob can steer with each pair, while Alice cannot by any joint POVMs, even after any LOCC on the $N$ pairs.}

Part~(a) follows from Theorem~1, because with a bound entangled state every impossible coincidence has an explanation. Otherwise local projections would leave two qubits with a negative partial transpose \cite{boundary}, from which singlets can be distilled \cite{distill}. The filtered state is still entangled, because the filter can be undone, and not distillable, because otherwise the original pairs could be filtered and distilled.

\begin{figure}[t]
\includegraphics[width=\columnwidth]{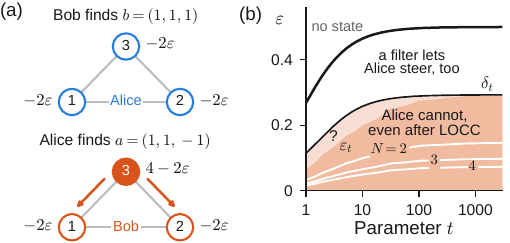}
\caption{One-way steering with the bound entangled states~\eqref{bound}. (a) What a result leaves to the other party: weights of the levels, beside positive weights of $\ket j\pm\ket l$ (edges). All of Alice's weights can be negative (open circles), which hidden states cannot explain. At most two of Bob's are, and tilted hidden states can shift weight to them (arrows). (b) Who can steer. The states exist for $\varepsilon>0$ up to the thick line, and Bob can always steer. In the dark region, up to $\varepsilon_t$, Alice cannot, for all POVMs and even after any LOCC on single pairs. Up to the white lines $\varepsilon_t/N$ she cannot after any LOCC on $N$ independent copies. Above $\delta_t$ (numerical values) a filter enables her. For single pairs the light region is undecided.}
\label{ppt}
\end{figure}

For part~(b) consider the two-qutrit states
\begin{equation}
 \rho\propto\sum_{(j,k,l)}\bigl[(1{+}t{-}\varepsilon)P_j\otimes P_k+\ket j\!\langle l|\otimes P_k-tP_k\otimes\ket j\!\langle l|\bigr] ,
 \label{bound}
\end{equation}
where $P_j=\pr j$ and $(j,k,l)$ runs over the six orders of $1,2,3$. The terms are a mixture of different levels, a coherence between two levels of Alice, and one between two levels of Bob with the weight $-t$. The states exist for $t>0$ and $0<\varepsilon\le1+t-\sqrt{1+t+t^2}$ and equal their partial transpose. The parties never find the same level. If Bob measures the levels, each hidden state $x$ of Alice gives some result $j$, thus lacks this level and obeys $|x_1+x_2+x_3|^2\le2\|x\|^2$. When Bob finds $\ket1+\ket2+\ket3$, her state violates this bound on average. His two measurements, of the levels and of this state, show steering for every $\varepsilon>0$, whatever invertible filter Alice applies.

Can a filter enable Alice? Figure~\ref{ppt}(a) compares the two directions. When Bob finds $\ket1+\ket2+\ket3$, Alice's state is a sum of projectors with positive weights on the vectors $\ket j+\ket l$ and with the negative weight $-2\varepsilon$ on every level, which reveals his steering. When Alice finds a real vector $a$, Bob's state is such a sum with the vectors $\ket j-\ket l$ and with the weights $(a_j+a_l)^2-\varepsilon(a_j^2+a_l^2)$ on the levels $k$. At most two of them are negative, because two of the numbers $a_j$ always have the same sign. Slightly tilted hidden states can shift weight to these levels. For $\varepsilon\le1/10$ and $t\ge10$ eight hidden states explain all her POVMs behind every filter. We prove this by hand (End Matter). With more hidden states a computer extends the proof, in exact arithmetic, to the dark region of Fig.~\ref{ppt}(b) \cite{sm}. Above a border $\delta_t$ a filter that almost suppresses one level enables her. For $t\ge300$ the undecided gap is below $3/t$ \cite{sm}.

What if several pairs are processed jointly? The sum in Eq.~\eqref{bound} has the form $R_\varepsilon=S-\varepsilon D$ with separable operators $S$ and $D$. For two pairs
\begin{equation}
 R_\varepsilon\otimes R_\varepsilon=\tfrac12\bigl(R_{2\varepsilon}\otimes S+S\otimes R_{2\varepsilon}\bigr)+\varepsilon^2D\otimes D .
 \label{pairs}
\end{equation}
Let $R_{2\varepsilon}$ be proportional to a state with which Alice can never steer. In every term at least one pair is separable and could be prepared by LOCC. Unlike with $\rho_v$, she thus cannot steer with two pairs at $\varepsilon$. Likewise she cannot steer with $N$ pairs at $\varepsilon_1,\dots,\varepsilon_N$ if she never can with one pair at $\varepsilon_1+\dots+\varepsilon_N$ (End Matter, extending Ref.~\cite{critical}). Any number of pairs whose $\varepsilon_i$ add up to at most $1/10$ at $t=10$ thus keeps its direction.

To prove entanglement to Alice, who does not trust his device, Bob needs only three probabilities: that both find the same level, that he finds $\ket1+\ket2+\ket3$, and that both do \cite{sm}. At $t=5$ and $\varepsilon=1/(6N)$, where the direction is intrinsic for $N$ pairs, this test tolerates $0.05\%/N^2$ of white noise, and no test with these measurements of Bob tolerates $0.08\%/N^2$. Another bound entangled state, two-way steerable without noise, lets Bob steer up to $1.277\%$, and a numerical search found hardly more \cite{sm}. The intrinsic direction of the state~\eqref{spinone} survives $5\%$ at $v=0.702$ for measurements with two outcomes, and $3.3\%$ at $v=0.69$ for all POVMs.

\emph{Conclusion.---} The direction of one-way steering can be reversed by local filters or is intrinsic to the state. Invertible filters can make two-way steering one-way, in either direction, if and only if every impossible coincidence has a classical explanation. If a qubit steers by projective measurements, filters can reverse the direction, and for two qubits they always can. Noise on one qubit of a Bell pair can only make it point to this qubit, for projective measurements. If the steering party has more levels, the direction can be intrinsic: No LOCC on single pairs lets the other party steer, and the state fixes which device may remain untrusted. For an open set of such states LOCC on two pairs reverses the direction. Every steerable bound entangled state can be made one-way and remains bound entangled, and for every $N$ some bound entangled states have a direction that no LOCC on $N$ independent pairs reverses. Can one state have this property for all $N$? It would have to be bound entangled, because with many pairs every other entangled state violates a Bell inequality \cite{barizien,zwc} and is thus two-way steerable. It is also open whether Theorems~2 and~3(a) hold for all POVMs.

\emph{Acknowledgments.---} This work is supported by the Institute for Information \& Communication Technology Promotion (RS-2025-02304540, RS-2025-25464876, RS-2025-25464616).

{\emph{Use of AI tools.---}The authors conceived the study and formulated the initial research approach. They used ChatGPT and Codex (OpenAI) and Claude (Anthropic) to refine the approach, assist with derivations, calculations and proofs, write programs, search the literature and prepare the manuscript. The authors verified the manuscript and take responsibility for its contents.}

\emph{Data availability.---}Scripts, data, and logs of complete runs, with the commands and checksums, are ancillary files of the Supplemental Material. Table~S4 lists those on which the computer-assisted proofs rest.

\clearpage
\section*{End Matter}
\emph{Theorem 1: from classical explanations to an LHS model.---}Let $\Phi(M)=\Tr_B[(\id\otimes M)\rho]$ be Alice's unnormalized state when Bob finds the effect $M$, and write $\Phi(b)$ for $M=\pr b$ with any vector $b$. Then $\Phi(b+b')=\Phi(b)+L_b(b')+\Phi(b')$ with $L_b(b')=\langle b|\rho|b'\rangle+\langle b'|\rho|b\rangle$. If $a$ lies in the kernel of $\Phi(b)$, then $\rho\ket{a,b}=0$, and Eq.~\eqref{control} gives $L_b(b')\ket a=0$. The first two terms therefore act within the range of $\Phi(b)$. For small $b'$ their sum is positive there and is a mixture of finitely many fixed positive operators. Finitely many balls of radius below $1/2$ in which this holds cover the unit sphere. Let $\mathcal K$ be the cone generated by the fixed operators of all balls. Only the remainder $\Phi(b')$ can lie outside $\mathcal K$. It is quadratic in $b'$, so the largest distance of $\Phi(b)$ from $\mathcal K$ over unit $b$ is at most a quarter of itself and thus zero. Finitely many hidden states thus represent all of Alice's conditional states. Their weights still depend on the POVM, but behind the filter all outcomes outside a cap around $q$ have total weight $O(t_B^2)$. A reserve of this order for each hidden state serves every POVM. The outcomes inside the cap leave Alice with positive multiples of operators close to $\Phi(q)>0$ and absorb what is left over \cite{sm}.

\emph{Theorem 2: filters that cannot help.---}Filters of the steering party can create steering \cite{pramanik}, but two facts limit this. First let Bob hold a qubit and suppose that he cannot steer. Let a filter $F=e^{\theta\mathbf e\cdot\boldsymbol\sigma/2}$ with a unit vector $\mathbf e$ and $\theta>0$ only add to Alice's state, $\Phi(F^2)\ge\rho_A$. Then he cannot steer behind the filter either. Indeed let his POVM have the effects $M_i=w_i(\id+\mathbf m_i\cdot\boldsymbol\sigma)$, and choose probabilities $r_i\propto w_i[1+\coth\frac\theta2\;\mathbf m_i\cdot\mathbf e]_+$ with the positive part $[\cdot]_+$. Then
\begin{equation}
 FM_iF=M_i'+r_i(F^2-\id)
 \label{strong}
\end{equation}
with another POVM $M_i'$ \cite{sm}. The hidden ensemble that explains all $\Phi(M_i')$, together with the positive operator $\Phi(F^2)-\rho_A$, thus also explains all $\Phi(FM_iF)$. In Eq.~\eqref{normal} let $\chi_{\boldsymbol\beta}$ be the unnormalized state that $\chi$ leaves to Alice behind a filter of Bob with the vector $\boldsymbol\beta$ and determinant one. If $\boldsymbol\beta\notin\mathcal S$ and $\chi_{\boldsymbol\beta'}\ge\chi_{\boldsymbol\beta}$, then $\boldsymbol\beta'\notin\mathcal S$.

Second, let filters of determinant one turn $\chi$ into an unnormalized state with trace $z$, and let $T_{ij}=\langle\sigma_i\otimes\sigma_j\rangle$ be its correlation matrix after normalization. For $\chi$ this matrix is $\Sigma=\diag(s_1,s_2,s_3)$. Let $\mathcal N$ be a norm that is invariant under rotations on either side and equal to one for pure product states. Then \cite{sm}
\begin{equation}
 z\,[\mathcal N(T)-1]\le\mathcal N(\Sigma)-1,\qquad z\ge1 .
 \label{best}
\end{equation}
Indeed weak filters that reduce both local Bloch vectors in proportion to their lengths never lower the left side, and their repeated action ends at $\chi$. One such norm, $\mathcal N_{\rm p}(T)$, is twice the mean length of $T\mathbf e$ for random unit vectors $\mathbf e$. If $\boldsymbol\beta$ lies in the ellipsoid of all $\Sigma\mathbf q$ with $|\mathbf q|\le1$, Bob can steer by projective measurements if and only if some filter of Alice raises $\mathcal N_{\rm p}$ above one \cite{ens,spectral,sm}. If no filter does, hidden states labeled by random unit vectors $\mathbf x$ explain his results. For a measurement along $\mathbf m$ they report the sign of $\mathbf m\cdot\mathbf x$, and the rest of Alice's state answers at random. By Eq.~\eqref{best} no such $\boldsymbol\beta$ lies in $\mathcal S$ if $\mathcal N_{\rm p}(\Sigma)=2\bar s\le1$. For every other $\boldsymbol\beta$ the ellipsoid contains a vector $\boldsymbol\beta_*$ with $\chi_{\boldsymbol\beta}\ge\chi_{\boldsymbol\beta_*}$, and the first fact applies. If $2\bar s>1$, undoing $A$ and $B$ lets both parties steer. This proves part~(c) for projective measurements. By an average over planes the same hidden states also explain all POVMs with at most three outcomes, and all others if $5\%$ of the answers are random. The first fact holds for both kinds of POVMs, and so does part~(c) \cite{sm}.

\emph{Theorem 2: a curve that relates the two directions.---}Let $\chi$ be entangled, so that all $s_i\ne0$. The signs of the $s_i$ and $\beta_i$ do not matter. Take them nonnegative, and let $\boldsymbol\beta_\varrho$ have the components
\begin{equation}
 \frac{\varrho\,s_i\beta_i}{\sqrt{\varrho^2-1+s_i^2}},\qquad1<\varrho<\infty .
 \label{curve}
\end{equation}
They form a curve from $\boldsymbol\beta$ to $\boldsymbol\beta_\infty=\Sigma\boldsymbol\beta$. If $\boldsymbol\beta$ lies outside the ellipsoid $\sum_i\beta_i^2/s_i^2\le1$, the curve enters it at the vector $\boldsymbol\beta_*$ used above, which is in $\mathcal S$ if $\boldsymbol\beta$ is. Inside the ellipsoid consider the largest value of $z\,[\mathcal N_{\rm p}(T)-1]$ that filters of Alice reach. At this maximum the derivative along the curve consists of expectation values of products of commuting positive matrices, so that the value never decreases \cite{sm}. For projective measurements $\mathcal S$ thus contains with $\boldsymbol\beta$ also $\boldsymbol\beta_\infty$. If Alice's local state is maximally mixed, then $\boldsymbol\alpha=-\boldsymbol\beta_\infty$, and she can steer if Bob can. This proves part~(a), also for these POVMs \cite{sm}. In X states the curve runs along the axis, where $\mathcal S$ contains with a vector all shorter ones. This gives part~(b).

\emph{Theorem 2: all POVMs.---}For an X state with one coherence and $|s_3|\le0.95$ let the filter vector of the untrusted party be at most $|s_3|$ long. If projective measurements show no steering, a mixture of two ensembles with labels $\mathbf x$ explains all POVMs. If such an ensemble failed, the labels that answer one outcome would form a convex cone on which a certain function of cones is negative. For the worst cone with a given number of faces this value is stationary under rotations of a face. A known function $G(\mathbf x)$ therefore has a vanishing first moment along each arc in which a face cuts the sphere. The value is proportional to the sum of the integrals of $G$ over the triangles between these arcs and a point inside the cone. The model works if no triangle has a negative integral. This is an inequality in four variables, which interval arithmetic proves for all ensembles that occur. With the first fact this extends parts (a) and (b) to all POVMs \cite{sm}.

\emph{Theorem 3(a): the duality.---}Let $Y(\mathbf e)=\Tr_A[(\mathbf e\cdot\boldsymbol\sigma\otimes\id)\rho]$, and let a bar denote the mean over random unit vectors $\mathbf e$. Suppose that there are operators $X(\mathbf e)\ge\pm Y(\mathbf e)$ with $2\,\overline{X(\mathbf e)}\le\rho_B$. Then the positive operators $X(\mathbf e)+Y(\mathbf e)$ and $X(\mathbf e)-Y(\mathbf e)$ form an LHS model. For Alice's measurement along $\mathbf m$ the first ones answer with the sign of $\mathbf m\cdot\mathbf e$, the second ones with the opposite sign, and the rest of $\rho_B$ at random. This works because $2\,\overline{\operatorname{sgn}(\mathbf m\cdot\mathbf e)\,\mathbf e}=\mathbf m$. If Alice can steer by projective measurements, there are no such $X(\mathbf e)$, and a separating hyperplane provides an operator $K>0$ with \cite{sm}
\begin{equation}
 2\,\overline{\|K^{1/2}Y(\mathbf e)K^{1/2}\|_1}>\Tr(K\rho_B) .
 \label{dual}
\end{equation}
Half the ratio of the two sides is the mean correlation behind the filter $K^{1/2}$, which thus exceeds $1/2$.

\emph{Theorem 3(b): all filters.---}To show that Alice cannot steer with $\rho_v$, it suffices by rotation symmetry to consider her filters $\diag(e^{-\theta},1)$ with $\theta\ge0$. An effect $w(\id-\mathbf m\cdot\boldsymbol\sigma)$ with $|\mathbf m|\le1$ then leaves Bob, up to a common factor, with $w[\Phi_\theta+Y_\theta(\mathbf m)]$, where $\Phi_\theta=\cosh\theta+v\sinh\theta\,J_3$ and
\begin{equation}
 Y_\theta(\mathbf m)=m_3(\sinh\theta+v\cosh\theta\,J_3)+v(m_1J_1+m_2J_2) .
 \label{behind}
\end{equation}
Suppose that at some filters there are hidden states with the sum $\Omega\le c\,\Phi_\theta$ that prepare $w_i[\Omega+Y_\theta(\mathbf m_i)]$ for all POVMs. If $c\le1$, she cannot steer there, because the rest of $\Phi_\theta$ can answer at random. Three facts extend such models to all filters. (1)~For smaller $v$ the state is a mixture of $\rho_v$ and white noise, which preserves a model. (2)~For $\theta_1<\theta<\theta_2$ and $\Delta=\theta_2-\theta_1$ put $W_1=\sinh(\theta_2-\theta)/\sinh\Delta$, $W_2=\sinh(\theta-\theta_1)/\sinh\Delta$, $W=W_1+W_2$ and $\mathbf f=(m_1,m_2,Wm_3)$. Then
\begin{equation}
 \Phi_\theta=\sum_jW_j\Phi_{\theta_j},\qquad Y_\theta(\mathbf m)=\sum_j\frac{W_j}W\,Y_{\theta_j}(\mathbf f) .
 \label{mix}
\end{equation}
Since $|\mathbf f|\le1$, such vectors belong to another POVM, which both models explain. With the weights $W_j/W$ their hidden states add up to at most $\Phi_\theta$ if neither $c$ exceeds $W$, and $W\ge1/\cosh(\Delta/2)$. (3)~Let the last filter have $\tanh\theta\ge v$. For larger $\theta$ also $\Phi_\theta$ is larger, and by Eq.~\eqref{strong} with exchanged roles steering does not return.

\emph{Theorem 3(b): finitely many POVMs.---}The operators are linear in $\mathbf m$, so that finitely many directions suffice \cite{cavalcanti,hirschalg}. If the unit ball lies in the convex hull of vectors $\mathbf d_j$, every effect is a positive combination of the operators with $\mathbf m=\mathbf d_j$. It remains to explain $\pi_j[\Omega+Y_\theta(\mathbf d_j)]$ for all distributions $\pi_j$ with $\sum_j\pi_j\mathbf d_j=0$. They form a polytope, whose vertices suffice. For $v=0.69$ we use $250$ rational vectors, the four filters with $\tanh(\theta/2)=0$, $0.141$, $0.276$ and $0.401$, and for each of them about $10^3$ hidden states with $c=0.99$. For each of the $2.5\times10^6$ vertices, up to symmetry, a computer proposes responses, and integer arithmetic shows that a small reserve of hidden states can correct them exactly. For projective measurements six filters suffice up to $v=0.702$ \cite{sm}.

\emph{Theorem 3(b): from filters to LOCC.---}Let $\mathcal V$ be the set of states with which Alice cannot steer by any POVMs behind any filter. It is convex, because hidden states can be mixed. It contains all separable states and thus a ball around the maximally mixed state. States of $\mathcal V$ stay there if the systems are embedded in larger ones. A little white noise then moves $\rho_v$ into the interior of $\mathcal V$, while Bob can still steer if $2/3<v\le0.69$. This gives open sets with an intrinsic direction for all $m\ge2$ and $n\ge3$. Let the parties process a pair by LOCC before the settings are chosen and keep the runs with certain records. Refined far enough, each record acts as a product operator $A\otimes B$, possibly singular or into larger spaces. To Alice's original system a later effect $E$ then appears as $A^\dagger EA$. This is an effect behind the filter $(A^\dagger A)^{1/2}$, or a limit of such effects. Since models survive limits, filters of Bob, and mixing, the output lies in $\mathcal V$.

\emph{Theorem 4: hidden states for bound entanglement.---}Let Alice measure the state \eqref{bound} behind a filter $F$. The state is real and equals its partial transpose. Her results can therefore be refined to real vectors $a$ whose sum $\sum aa^{\mathsf T}=\mathcal F$ depends on $F$ only. Label the levels such that $\mathcal F_{33}$ is its smallest diagonal element. The hidden states are $\ket1$, $\ket2$, $\ket3$, $\ket1-\ket2$ and, for $k=1,2$, the tilted states $\sqrt r\ket k-\ket3/\sqrt r$ with the tilts $r=r_-$ and $r=r_+$, where $0<r_-<1<r_+$. Compared with $\ket k-\ket3$ the tilt $r_-$ saves weight at the level $k$ and costs weight at the level 3, and $r_+$ does the reverse. Let $\omega_k$ be the weights of the levels without tilts, and let $\zeta_1$ and $\zeta_2$ be what a result $a$ saves at levels 1 and 2. All weights are nonnegative if
\begin{equation}
\begin{gathered}
 -\xi_+a_2^2\le\zeta_1\le\xi_-a_2^2,\qquad-\xi_+a_1^2\le\zeta_2\le\xi_-a_1^2,\\
 \zeta_1\ge-\omega_1,\qquad\zeta_2\ge-\omega_2,\qquad\zeta_1+\zeta_2\le\ell
\end{gathered}
 \label{polygon}
\end{equation}
with $\xi_-=(1-r_-)t$, $\xi_+=(r_+-1)t$ and $\ell=r_-r_+\omega_3-\xi_-\xi_+(a_1^2+a_2^2)/t$, which is what the level 3 can give. The sums of $\zeta_1$ and $\zeta_2$ over the results must not depend on the POVM. We prescribe them as linear functions of $\mathcal F$. The possible sums form a polygon, whose sides have the same five directions as those of \eqref{polygon}. Five inequalities decide. They follow from $\mathcal F_{33}\le\mathcal F_{11},\mathcal F_{22}$ if eleven matrices with two or three rows are positive. This holds for $t\ge10$ and $\varepsilon\le\frac1{10}$ with $r_-=1-\frac7{10t}$ and $r_+=1+\frac7{5t}$ \cite{sm}.

\emph{Theorem 4(b): $N$ pairs.---}We combine each negative term of the product with positive ones of lower order. Let $\varepsilon_{\mathcal I}$, $D_{\mathcal I}$ and $S_{\mathcal I}$ be the products of the numbers $\varepsilon_i$ and of the operators $D$ and $S$ for a set $\mathcal I$ of pairs, and let $\bar{\mathcal I}$ contain all other pairs. Then
\begin{equation}
 \bigotimes_iR_{\varepsilon_i}=\sum_{\mathcal I}\varepsilon_{\mathcal I}D_{\mathcal I}\otimes\Bigl(S_{\bar{\mathcal I}}-\sum_{i\in\bar{\mathcal I}}\tfrac{\varepsilon_i}{|\mathcal I|+1}D_i\otimes S_{\bar{\mathcal I}\setminus i}\Bigr)
 \label{npairs}
\end{equation}
with all sets $\mathcal I$ of an even number $|\mathcal I|$ of pairs. Let $R_\delta$ be proportional to a state with which Alice can never steer, and let the $\varepsilon_i$ add up to at most $\delta$. Every nonzero term is then, up to normalization, a mixture of states in which at most one pair is entangled. This pair is in the state $R_\delta$, and the parties could prepare all others next to it by LOCC. The whole sum thus belongs to the set $\mathcal V$ of all $N$ pairs together. White noise on every pair makes the partial transposes strictly positive, and the argument for $\rho_v$ yields the open sets of part~(b) \cite{sm}.

\clearpage
\onecolumngrid
\setcounter{equation}{0}
\renewcommand{\theequation}{S\arabic{equation}}
\renewcommand{\theHequation}{S\arabic{equation}}
\allowdisplaybreaks[1]
\raggedbottom
\begin{center}
{\large\bfseries Supplemental Material for\\[4pt] Direction of One-Way Quantum Steering\par}
\end{center}
This Supplemental Material proves the statements of the Letter in their order (Secs.~I to~V), compares them with earlier work (Sec.~VI), and lists the files of the computer-assisted proofs (Sec.~VII). Table~S1 shows where, for which measurements, and by which means each statement is proved, and Table~S2 lists the symbols that keep their meaning throughout. No theorem rests on a numerical result that is not certified, and no statement rests on measured data. Equations without the letter S are those of the Letter and its End Matter.

\emph{Conventions.---}All states in this work are bipartite: They are shared by two parties, Alice with $m$ and Bob with $n$ levels, where $m$ and $n$ are finite and each local space is restricted to the support of the local state. If the parties hold several pairs, all systems of Alice count as one system and all systems of Bob as another one, so that their joint state is again bipartite. The matrices $\sigma_1,\sigma_2,\sigma_3$, the components of $\boldsymbol\sigma$, are the Pauli matrices, whereas $\sigma_{i|y}$ always denotes a conditional state. The effects of a POVM are its positive operators, whose sum is $\id$. If Bob finds the effect $M$, Alice is left with the unnormalized state
\begin{equation}
 \Phi(M)=\Tr_B[(\id\otimes M)\rho] ,
 \label{S:map}
\end{equation}
and for a vector $b$, normalized or not, we write $\Phi(b)=\Phi(\pr b)$. An LHS model explains the operators $\sigma_{i|y}=\Phi(M_{i|y})$ by Eq.~(1) of the Letter. The ensemble $H$ is the same for all settings, but the responses may depend on the whole POVM. A single setting always has a model, in which its conditional states themselves are the hidden states. A party can steer by the POVMs of a class if no single ensemble explains all of them together. All settings behind one filter share one ensemble, whereas different filters may have different ones. Filters and LOCC protocols act before the settings are chosen, and the records for which a pair is kept are fixed before as well. The protocols may use local ancillas and common random numbers, but no further entanglement. A filter or protocol enables a party if this party can steer behind it. We call a state steerable if at least one party can steer, and two-way steerable if both can. Where a statement is restricted to a class of measurements, both parties are restricted to it unless two classes are named. An overline denotes the mean over uniformly distributed unit vectors, and $[\cdot]_+$ is the positive part. A direction is intrinsic if one party can steer with the given state and no filter, no LOCC protocol on single pairs, and no record of such a protocol enables the other one. Such a protocol may still destroy the steering that is present. If the same holds for LOCC protocols and POVMs that act jointly on $N$ independent pairs in this state, we call the direction intrinsic for $N$ pairs.

\emph{Three general facts.---}(F1) An invertible filter of the trusted party maps the hidden states of a model to those of a model for the filtered state, and so does its inverse \cite{quintino,ku}. It never changes whether the other party can steer.

(F2) Models can be mixed, and they survive the merging of outcomes. Every measurement with two outcomes is a mixture of projective ones, some of them trivial, because an effect is the average over $0\le u\le1$ of the projectors on its eigenvalues above $u$. Every POVM on $n$ levels with finitely many outcomes arises by mixing and merging from POVMs with at most $n^2$ effects of rank one \cite{darianorank}. An ensemble that explains these explains all.

(F3) Models survive limits. An ensemble $H$ can be regarded as a measure on the compact set of states of the trusted party. It explains a POVM with finitely many outcomes if and only if it is a sum of positive measures $H_i$, one for each outcome $i$, such that the hidden states of $H_i$ add up to the conditional state for this outcome. The weights of these measures are bounded, so that every sequence of them has a convergent subsequence. This has three consequences. First, the ensembles with the sum $\rho_A$ form a compact set, and those that explain a given POVM form a closed subset. If every finite set of POVMs has a model, there is therefore one ensemble for all of them. Second, this ensemble $H$ also explains POVMs with a continuum of outcomes. As usual we assume that the outcomes form a standard Borel space, which can be regarded as a Borel subset of $[0,1]$. Divide $[0,1]$ into $2^k$ intervals of equal length, and replace every outcome by a fixed point of its interval. The responses to this POVM with finitely many outcomes define a joint measure of the hidden state and the outcome with the marginal $H$. For $k\to\infty$ a subsequence of these measures converges weakly. The mean of the hidden state, multiplied by any continuous function of the outcome, thereby converges to the value that the original POVM prescribes. The limit thus prepares the right conditional states. Their traces show that the outcomes are distributed as in the original POVM and thus almost surely lie in the given Borel set. The conditional probabilities of the outcomes for given hidden states are the responses. Third, the states for which given measurements with finitely many outcomes have a common model form a closed set. Hence steering can always be shown with finitely many settings and outcomes, and it is an open property: it survives small changes of the state.

\medskip\noindent\begin{minipage}{\textwidth}
\centering\small
TABLE S1. Where and how the statements are proved. The third column names the measurements of the steering party. If one party cannot steer and the other one can, it names those of the first and of the second party, in this order. `Exact' stands for a computer proof with integers and fractions, in Prop.~S6(b) also with numbers $x+y\sqrt2$ with rational $x$ and $y$, and an invariant class is one that unitaries do not change and that contains all projective measurements.\\[3pt]
\footnotesize
\begin{tabular}{l@{\hspace{.8em}}l@{\hspace{.8em}}l@{\hspace{.8em}}l}
\hline\noalign{\vskip3pt}
Statement & Proof & Measurements & Kind of proof\\
\noalign{\vskip2pt}\hline\noalign{\vskip3pt}
Theorem 1, steering can be switched off & End Matter, Sec.~I & all POVMs & analytic\\
Theorem 1, both can always steer & Sec.~I & projective & analytic, known \cite{boundary,rankzc}\\
LOCC makes steerable states one-way & Sec.~IV, Cor.~S4 & all POVMs & analytic\\
One set $\mathcal S$, reversal for two qubits & Letter, Sec.~II & every invariant class & analytic\\
Theorem 2(a)--(c) & End Matter, Sec.~II & up to 3 outcomes & analytic; share $57\%$ sampled\\
One coherence, $|s_3|\le0.95$ & End Matter, Lemma~S5, Cor.~S1 & all POVMs & interval arithmetic\\
One coherence, $|s_3|\ge0.95$, $|s_1|\ge0.39$ & Sec.~III, Cor.~S1 & all POVMs & analytic\\
No filter helps Werner states with $w\le\frac12$ & Sec.~III, Cor.~S2 & all POVMs & analytic, uses Ref.~\cite{ens}\\
No filter helps if $\bar s\le0.467$ & Sec.~III, Cor.~S3 & all POVMs & exact\\
Theorem 2, $5\%$ of the answers random & Sec.~III, after Lemma~S3 & all POVMs & analytic\\
Theorem 2 for all other POVMs & Sec.~III, Conjecture~S1 & all POVMs & open\\
Opposite directions at equal local states & Sec.~II, Eqs.~\eqref{S:opposite}, \eqref{S:cubic} & up to 3 outcomes & analytic\\
Steering to the less pure qubit & Sec.~II, example after Eq.~\eqref{S:weak} & up to 3 outcomes & exact\\
Theorem 3(a) & End Matter, Sec.~IV, Prop.~S5 & projective & analytic\\
Theorem 3(b), intrinsic direction & End Matter, Lemma~S7 & all POVMs/2 outcomes & exact\\
Intrinsic direction for $\frac23<v\le0.702$ & Sec.~IV, Lemma~S7 & 2 outcomes/2 outcomes & exact\\
Unfiltered, Bob steers exactly for $v>\frac23$ & Sec.~IV, Lemma~S7(a) & 2 outcomes & analytic\\
Test with ten axes of Bob & Sec.~IV & 3 outcomes & exact\\
Theorem 3(b), reversal by two pairs & Sec.~IV, Lemma~S8 & all POVMs/projective & analytic\\
A filter enables Alice for $v\ge0.7059$ & Sec.~IV, Lemma~S7(b) & projective & analytic\\
Dashed lines in Fig.~2 & Sec.~II, Eq.~\eqref{S:lp}; Sec.~IV & projective & numerical\\
Noise on one of two $d$-level systems & Sec.~IV, Cor.~S5 & all POVMs/2 outcomes & from Lemma~S7\\
Theorem 4(a) & Letter, Sec.~V & all POVMs & analytic\\
Theorem 4(b) & End Matter, Sec.~V, Prop.~S7 & all POVMs/3, 2 outcomes & analytic\\
Fig.~3(b), only Bob can steer & Sec.~V, Prop.~S6(b) & all POVMs/3, 2 outcomes & exact\\
Fig.~3(b), Alice for $\varepsilon>\delta_t$ & Sec.~V, Prop.~S6(c) & projective, 3, 2 outcomes & analytic\\
Fig.~3(b), gap below $3/t$ for $t\ge300$ & Sec.~V, Prop.~S6(b), (c) & all POVMs/projective & exact/analytic\\
Test with three probabilities, best test & Sec.~V, Eqs.~\eqref{S:threeprob}, \eqref{S:exacttest} & 3, 2 outcomes & analytic\\
Tolerance of $1.277\%$ & Sec.~V, Eq.~\eqref{S:exacttest} & 3, 2 outcomes & exact\\
Largest tolerance found, $1.2773\%$ & Sec.~V & 3 outcomes & numerical search\\
\noalign{\vskip2pt}\hline
\end{tabular}
\end{minipage}\par\medskip

\medskip\noindent\begin{minipage}{\textwidth}
\centering\small
TABLE S2. Symbols with a fixed meaning. All others are local to the paragraph, proof, or section that introduces them.\\[3pt]
\footnotesize
\begin{tabular}{l@{\hspace{.8em}}l@{\hspace{2em}}l@{\hspace{.8em}}l}
\hline\noalign{\vskip3pt}
$a$; $b$ & vectors of Alice; of Bob &
$X(\mathbf e)$, $Y(\mathbf e)$, $K$ & operators of the duality, Prop.~S5\\
$\sigma_{i|y}$, $H$, $p(i|y,\lambda)$ & conditional states, hidden states, responses &
$\Phi_{\mathbf r}$, $Y(\mathbf m)$ & operators of the trusted party, Eq.~\eqref{S:explain}\\
$F$, $A$, $B$; $t_A,t_B$ & filters; amplitudes they leave for Alice, for Bob &
$\theta$, $\Phi_\theta$, $Y_\theta$ & strength of a filter; Eq.~\eqref{S:boosted}\\
$\Phi(M)$, $\Phi(b)$ & Alice's state for Bob's result, Eq.~\eqref{S:map} &
$\rho_v$, $J_i$ & qubit and spin 1, Eq.~\eqref{S:spinone}; spin matrices\\
$w_i$, $\mathbf m_i$ & effects $w_i(\id+\mathbf m_i\cdot\boldsymbol\sigma)$, for $\rho_v$ with $-\mathbf m_i$ &
$\mathcal V$ & states with which Alice can never steer\\
$\chi$, $s_i$, $\Sigma$ & Bell-diagonal state; $\Sigma=\diag(s_1,s_2,s_3)$ &
$\rho_{t,\varepsilon}$; $\varepsilon_t$, $\delta_t$ & bound entangled states \eqref{S:bestate}; Prop.~S6\\
$\boldsymbol\alpha$, $\boldsymbol\beta$, $\mathcal S$ & filter vectors, Eq.~\eqref{S:strength}; vectors that allow steering &
$S$, $D$, $R_\varepsilon$ & separable operators and $S-\varepsilon D$, Eq.~(6)\\
$\chi_{\boldsymbol\alpha}$, $\gamma_{\boldsymbol\alpha}$ & Eq.~\eqref{S:left}; $(1-|\boldsymbol\alpha|^2)^{-1/2}$ &
$r_\mp$; $\xi_\mp$ & tilts, $0<r_-<1<r_+$, Eqs.~\eqref{S:eight}, \eqref{S:tilts}\\
$T$, $\mathcal N_{\rm p}$ & correlation matrix; norm \eqref{S:pnorm} &
$\omega_k$, $\Psi(a)$ & Eq.~\eqref{S:beout}\\
$\bar s$ & mean length $\overline{|\Sigma\mathbf e|}$, Eq.~\eqref{S:pnorm} &
$\zeta_1$, $\zeta_2$ & weights that tilts save at the levels 1 and 2\\
$c(\mathbf r)$, $Q$ & criterion for steering, Eqs.~\eqref{S:scale}, \eqref{S:qmatrix} &
$\nu$ & weight of white noise\\
$C$, $\mathbf d$, $P(\mathbf x)$ & ensemble of hidden states, Eq.~\eqref{S:pool} &
$w$ & singlet weight of a Werner state\\
$\tau$, $c_\perp$ & ratio of its axes and transverse axis, Lemma~S5 &
$\Omega$ & sum of the hidden states of a model\\
$m$, $n$ & numbers of levels of Alice, of Bob &
$N$ & number of pairs processed jointly\\
\noalign{\vskip2pt}\hline
\end{tabular}
\end{minipage}\par\medskip

\section*{I. Theorem 1: control by filters}\label{S:proofcone}
The assumptions of the theorem are symmetric between the parties, so that it suffices to treat the steering by Bob. After a discussion of classical explanations we prove the second statement and then the first one.

\emph{Classical explanations.---}Different impossible coincidences may have different explanations. For each of them the criterion is Eq.~(2) of the Letter: If $\rho\ket{a,b}=0$, then $\langle e,b|\rho|a,f\rangle=0$ for all $e,f$ if and only if $\rho=\rho_1+\rho_2$ with positive operators such that Alice never finds $a$ in $\rho_1$ and Bob never finds $b$ in $\rho_2$. Indeed, for such a sum the matrix element vanishes, because $\rho_1\ket{a,f}=0$ and $\langle e,b|\rho_2=0$. Conversely let $P$ project on the subspace $\sqrt\rho\,(\ket a\otimes\mathbb C^n)$. The equations say that it is orthogonal to $\sqrt\rho\,(\mathbb C^m\otimes\ket b)$. Put $\rho_1=\sqrt\rho(\id-P)\sqrt\rho$ and $\rho_2=\sqrt\rho P\sqrt\rho$. Then $\rho_1\ket{a,f}=0$ and $\rho_2\ket{e,b}=0$. \hfill$\square$

Every separable state satisfies the equations, since each product vector $\ket{a',b'}$ in a decomposition has $\langle a|a'\rangle=0$ or $\langle b|b'\rangle=0$. For two qubits the converse holds as soon as there is an impossible coincidence. If it has a classical explanation, $\rho_1$ and $\rho_2$ are product operators, and $\rho$ is separable.

\emph{Classical explanations and LHS models.---}These two notions must not be confused. A classical explanation concerns a single impossible coincidence: In every run a classical variable decides which of its two outcomes cannot occur. An LHS model has to explain all measurements of a party by one ensemble of hidden states and is the stronger notion. If at least one party cannot steer, every impossible coincidence has a classical explanation, as the next paragraph shows. The converse fails. A state of full rank has no impossible coincidences at all but can be steerable, and with a steerable bound entangled state every impossible coincidence has a classical explanation (Sec.~V). Theorem~1 connects the two notions: Every impossible coincidence has a classical explanation if and only if each party has an invertible filter behind which an LHS model explains all its POVMs.

\emph{A coincidence without explanation implies steering in both directions.---}Suppose that some equation fails. The matrix element vanishes for $e=a$ and for $f=b$, so that we may take unit vectors $e\perp a$ and $f\perp b$ with $c=\langle e,b|\rho|a,f\rangle>0$. If the parties apply invertible filters $A$ and $B$, the vectors $A^{-\dagger}a$ and $B^{-\dagger}b$ take the place of $a$ and $b$, and again some equation fails. It therefore suffices to show that Bob can steer without filters. This is known \cite{boundary,rankzc}. Here is a short proof.

Put $p_e=\langle e|\rho_A|e\rangle$ and $p_f=\langle a,f|\rho|a,f\rangle$. Since $\rho\ge0$, these numbers obey $0<c^2\le p_ep_f$. We show that $k_{\max}$ projective measurements with two outcomes suffice for Bob if the integer $k_{\max}$ exceeds $p_ep_f/c^2$. Let $R=\frac12(\ket a\!\langle e|+\ket e\!\langle a|)$. If $e$ and $f$ both change their signs, $c$ does not change. We may therefore assume that $\Tr[R\,\Phi(f)]\ge0$. With a number $s>1$ let Bob test the unit vectors $v_k\propto b+s^{-k}f$ for $k=1,\dots,k_{\max}$. For his result yes let Alice measure $\gamma s^kR-\gamma^2s^{2k}\pr a$ with $\gamma=c/(2p_f)$. The score is the sum of the $k_{\max}$ expectation values
\begin{equation}
 \Tr\bigl[\bigl(\gamma s^kR-\gamma^2s^{2k}\pr a\bigr)\,\Phi(v_k)\bigr] .
 \label{S:witness}
\end{equation}
Consider first a pure hidden state $x$ with the components $x_a$ and $x_e$ along $a$ and $e$. For every $k$ it gains at most $[\gamma s^k|x_ax_e|-\gamma^2s^{2k}|x_a|^2]_+$. If $x_a=0$, it gains nothing. Otherwise the terms are positive exactly for $k\le j$ with some $j\ge0$. For $j>0$ their sum is
\[
 \gamma\,|x_ax_e|\sum_{k=1}^js^k-\gamma^2|x_a|^2\sum_{k=1}^js^{2k}\ \le\ \frac{|x_e|^2}4\,\frac{\bigl(\sum_{k=1}^js^k\bigr)^2}{\sum_{k=1}^js^{2k}}=\frac{|x_e|^2}4\,\frac{s+1}{s-1}\,\frac{s^j-1}{s^j+1}\ \le\ \frac{s+1}{4(s-1)}\,|x_e|^2 ,
\]
where the first bound is the maximum over $\gamma$. The weights $|x_e|^2$ of all hidden states add up to $p_e$. LHS models thus reach at most $(s+1)\,p_e/[4(s-1)]$. For the state $\rho$ insert $\Phi(b+uf)=\Phi(b)+u\,[\langle b|\rho|f\rangle+\langle f|\rho|b\rangle]+u^2\Phi(f)$ with $u=s^{-k}$. The brackets are taken over Bob's system and give operators of Alice. Since $\rho\ket{a,b}=0$, the first term does not contribute, and the second one contributes $uc$ to the expectation value of $R$ and nothing to that of $\pr a$. The score is therefore
\[
 \sum_{k=1}^{k_{\max}}\frac{\gamma c-\gamma^2p_f+\gamma s^{-k}\,\Tr[R\,\Phi(f)]}{1+s^{-2k}}\ \ge\ \frac{k_{\max}\,c^2}{4p_f\,(1+s^{-2})} .
\]
It exceeds the bound of the LHS models if $g>(1+s^{-2})(s+1)/(s-1)$ with $g=k_{\max}\,c^2/(p_ep_f)>1$. This holds for $s=1+4/(g-1)$, because the two sides then differ by $(2s+1)/s^2$. Hence Bob can steer. \hfill$\square$

\emph{Finitely many hidden states suffice for all outcomes.---}Let every impossible coincidence have a classical explanation, so that Eq.~(2) of the Letter holds for all of them. For vectors $b$ and $b'$ of Bob
\begin{equation}
 \Phi(b+b')=\Phi(b)+L_b(b')+\Phi(b'),\qquad L_b(b')=\langle b|\rho|b'\rangle+\langle b'|\rho|b\rangle ,
 \label{S:expand}
\end{equation}
where the brackets are again taken over Bob's system. If $a$ lies in the kernel of $\Phi(b)$, then $\rho\ket{a,b}=0$, because $\rho$ is positive. The equations then give $L_b(b')\ket a=0$. Hence $L_b(b')$ acts within the range of $\Phi(b)$. For $\|b'\|<r_b<\frac12$ with a suitable $r_b$ the sum of the first two terms therefore lies in the convex hull of finitely many positive operators. One can take $\Phi(b)\pm\epsilon Z_j$ with a small $\epsilon>0$ and a basis $Z_j$ of the Hermitian operators on this range.

Finitely many such balls cover the unit sphere. Let $\mathcal K$ be the cone generated by all their operators. It is closed, because the generators have a positive trace. Let $d_{\mathcal K}$ be the largest distance of $\Phi(u)$ from $\mathcal K$ over unit vectors $u$. In one of the balls write $u=b+b'$. The first two terms of Eq.~\eqref{S:expand} lie in $\mathcal K$, so that the distance of $\Phi(u)$ is at most that of $\Phi(b')$, which is at most $\|b'\|^2d_{\mathcal K}\le\frac14d_{\mathcal K}$. Hence $d_{\mathcal K}=0$. All $\Phi(u)$ lie in $\mathcal K$. An orthonormal eigenbasis of every generator provides a finite list of pure states $P_1,\dots,P_r$, and every conditional state of Alice is a mixture of them. The weights in this mixture still depend on the POVM.

\emph{The retained ray.---}Let $q$ be a unit vector for which $\Phi(q)$ has the largest rank. By the last paragraph $\Phi(q)+L_q(b')$ has the same range as $\Phi(q)$ for small $b'$. Adding $\Phi(b')\ge0$ cannot increase the rank, so that the range of $\Phi(b')$ is contained in that of $\Phi(q)$, for every $b'$. The sum of $\Phi(b')$ over an orthonormal basis is $\rho_A>0$. Hence $\Phi(q)>0$. Since $\det\Phi(b)$ is a homogeneous real polynomial that does not vanish identically, almost every ray can be retained.

\emph{One ensemble for all POVMs.---}Alice is trusted, and a filter on her side with $\Phi(q)^{-1/2}$ does not matter. Let therefore $\Phi(q)=\id$. We show that Bob cannot steer behind $F=\pr q+t_B(\id-\pr q)$ if $t_B$ is small. By (F2) it suffices to explain POVMs with nonzero effects $\pr{v_i}$ of rank one. Write $v_i=c_iq+v_i'$ with $v_i'\perp q$ and put $p_i=|c_i|^2$. Then $\sum_ip_i=1$ and $\sum_i\|v_i'\|^2=n-1$, and the outcome $i$ leaves Alice with $\Phi(Fv_i)$, where $Fv_i=c_iq+t_Bv_i'$. For a small fixed $\epsilon>0$ we call an outcome near if $t_B\|v_i'\|\le\epsilon\sqrt{p_i}$ and far otherwise. Near outcomes have $p_i>0$, because $v_i\ne0$, and $\Phi(Fv_i)/p_i$ is close to $\id$. For far outcomes $\Tr\Phi(Fv_i)$ is at most a constant times $t_B^2\|v_i'\|^2$, so that their sum is $O(t_B^2)$, and their $p_i$ add up to less than $(n-1)t_B^2/\epsilon^2$. The sum $p=\sum_{\rm near}p_i$ is thus close to one.

Far outcomes are explained by the list $P_1,\dots,P_r$. The weights with which the $P_j$ make up the operator of an outcome add up to its trace. The weights that one $P_j$ has to supply to all far outcomes of a POVM therefore add up to $O(t_B^2)$. We reserve this weight for each $P_j$ and add a positive operator such that the reserve has the sum $\zeta\id$ with a small fixed $\zeta$. The part of the reserve that the far outcomes do not need goes to the near ones. It reports the near outcome $i$ with the probability $p_i/p$. The near outcome $i$ then still lacks
\begin{equation}
 \Phi(Fv_i)-\frac{p_i}p\Bigl[\zeta\id-\sum_{\rm far}\Phi(Fv_j)\Bigr] .
 \label{S:residual}
\end{equation}
These operators have the sum $\Phi(F^2)-\zeta\id$, which does not depend on the POVM. Divided by $p_i$ they are as close to $\id$ as desired if $\epsilon$, $\zeta$ and then $t_B$ are chosen small. Now take $m^2$ positive operators $Q_k$ that form a basis of the Hermitian operators and whose cone contains a ball around $\id$. One can take the corners of a small regular simplex with the center $\id$ in the space of the Hermitian operators with the trace $m$. In this basis the operators \eqref{S:residual} have nonnegative coordinates, and for every $k$ the sum of the coordinates over $i$ is the same for all POVMs. Hidden states $Q_k$ with these total weights thus answer $i$ with a probability proportional to the coordinate. Together with the reserve they form one ensemble that explains all POVMs. \hfill$\square$

\section*{II. Theorem 2: projective measurements and up to three outcomes}\label{S:proofdirection}
All parts are first proved for projective measurements. The last step extends them to all POVMs whose Bloch vectors lie in a plane, which may change from setting to setting. These include all POVMs with at most three outcomes.

\emph{Normal form.---}Let a two-qubit state $\rho$ have no impossible coincidence. Then the smallest value $p_0$ of $\langle a,b|\rho|a,b\rangle$ over product unit vectors is positive. For positive operators $K$ and $K'$ with determinant one we have $\Tr[\rho(K\otimes K')]\ge p_0\Tr K\,\Tr K'$, so that the left side attains its minimum. Put $\chi\propto(\sqrt K\otimes\sqrt{K'})\rho(\sqrt K\otimes\sqrt{K'})$ at a minimum. Stationarity under $K\to\sqrt Ke^Z\sqrt K$ with traceless Hermitian $Z$, and under the same variation of $K'$, shows that both local states of $\chi$ are maximally mixed. Local unitaries make its correlation matrix diagonal. Hence there are invertible filters $A$ and $B$ with \cite{verstraete}
\begin{equation}
 \rho\propto(A\otimes B)\,\chi\,(A\otimes B)^\dagger,\qquad
 \chi=\tfrac14\Bigl(\id+\sum_is_i\,\sigma_i\otimes\sigma_i\Bigr),\qquad |s_i|<1 .
 \label{S:normal}
\end{equation}
If some $|s_i|$ were one, $\chi$ and therefore $\rho$ would have an impossible coincidence. As in the Letter
\begin{equation}
 A^\dagger A\propto\id+\boldsymbol\alpha\cdot\boldsymbol\sigma,\qquad
 B^\dagger B\propto\id+\boldsymbol\beta\cdot\boldsymbol\sigma,\qquad
 |\boldsymbol\alpha|,|\boldsymbol\beta|<1 .
 \label{S:strength}
\end{equation}
For example $\diag(1,t_A)$ has $\boldsymbol\alpha=(0,0,\frac{1-t_A^2}{1+t_A^2})$.

The numbers $|s_i|$ do not change under invertible filters and follow from the state. Let $G$ be the $4\times4$ matrix with the elements $G_{\mu\nu}=\Tr[\rho(\sigma_\mu\otimes\sigma_\nu)]$, $\sigma_0=\id$, and let $\mathsf g=\diag(1,-1,-1,-1)$. Let $\lambda_0$ be the largest eigenvalue of $G\mathsf gG^{\mathsf T}\mathsf g$. The three other eigenvalues, divided by $\lambda_0$, are the numbers $s_1^2$, $s_2^2$ and $s_3^2$ \cite{verstraete}. Their order is a matter of convention, because local unitaries can permute the axes. For X states the index 3 always belongs to the axis of $\boldsymbol\alpha$ and $\boldsymbol\beta$, whether or not $|s_3|$ is the smallest number. For $2\times10^6$ random states (Hilbert--Schmidt measure) $(75.72\pm0.03)\%$ are entangled, and $(57.19\pm0.04)\%$ of the entangled ones obey the condition $\bar s\le\frac12$ of Theorem~2(c) (script \texttt{random\_two\_qubit\_states.py} with a fixed random seed). The errors are the standard errors of the sample.

\emph{One set for both directions.---}By (F1) Alice can steer with $\rho$ if and only if she can with $(A\otimes\id)\chi(A\otimes\id)^\dagger$. By polar decomposition $A=U(A^\dagger A)^{1/2}$, and the unitary $U$ only relabels her measurements. Her steering thus depends only on $\chi$ and $\boldsymbol\alpha$. Let $\mathcal S$ be the set of all $\boldsymbol\alpha$ with which she can steer. Since $\chi$ does not change if the parties are exchanged, Bob can steer if and only if $\boldsymbol\beta\in\mathcal S$. This holds for every class of measurements that is invariant under unitaries. \hfill$\square$

\emph{Reversal for two qubits.---}Bob's filter $(A^\dagger A)^{1/2}B^{-1}$ turns $\boldsymbol\beta$ into $\boldsymbol\alpha$, and Alice's filter $(B^\dagger B)^{1/2}A^{-1}$ turns $\boldsymbol\alpha$ into $\boldsymbol\beta$. Both together exchange the roles of the parties, up to local unitaries. The direction of every one-way state of the form \eqref{S:normal} can thus be reversed, for each such class of measurements. A state with an impossible coincidence does not have this form. By Theorem~1 it is never one-way if the class contains all projective measurements.

\emph{What a filter leaves to the other party.---}Put $\Sigma=\diag(s_1,s_2,s_3)$ and $\gamma_{\boldsymbol\alpha}=(1-|\boldsymbol\alpha|^2)^{-1/2}$. The operator $\gamma_{\boldsymbol\alpha}(\id+\boldsymbol\alpha\cdot\boldsymbol\sigma)$ has the determinant one. If one party applies its square root to $\chi$, the other one holds the unnormalized state
\begin{equation}
 \chi_{\boldsymbol\alpha}=\tfrac12\gamma_{\boldsymbol\alpha}\bigl[\id+(\Sigma\boldsymbol\alpha)\cdot\boldsymbol\sigma\bigr],
 \label{S:left}
\end{equation}
no matter which party filters. In $\rho$ Alice's unnormalized local state is $\frac12A[\id+(\Sigma\boldsymbol\beta)\cdot\boldsymbol\sigma]A^\dagger$ if $A^\dagger A=\id+\boldsymbol\alpha\cdot\boldsymbol\sigma$ and $B^\dagger B=\id+\boldsymbol\beta\cdot\boldsymbol\sigma$. Its determinant is $\frac14(1-|\boldsymbol\alpha|^2)(1-|\Sigma\boldsymbol\beta|^2)$. With the corresponding expression for Bob
\begin{equation}
 \frac{\det\rho_B}{\det\rho_A}=\frac{h(\boldsymbol\alpha)}{h(\boldsymbol\beta)},\qquad
 h(\boldsymbol\alpha)=\frac{1-|\Sigma\boldsymbol\alpha|^2}{1-|\boldsymbol\alpha|^2}=4\det\chi_{\boldsymbol\alpha}.
 \label{S:localpurity}
\end{equation}
Along every ray $h$ grows strictly because $|s_i|<1$.

\emph{Filters that only add to the trusted state.---}A channel on the side of the untrusted party preserves every LHS model for all POVMs \cite{baker}, but a filter can create steering \cite{pramanik}. The next statement gives a condition under which it cannot.

\textbf{Proposition S1 (Filters that only add).} \emph{Let Bob hold a qubit and Alice a system of any finite dimension, and let $F$ be an invertible filter of Bob with $\Phi(F^\dagger F)\ge|\det F|\,\rho_A$. If Bob cannot steer Alice without the filter, he cannot steer her behind it either. This holds if he may use all POVMs, POVMs with at most a given number of outcomes, projective measurements, or, for a given $\eta<1$, all POVMs with the effects $w_i(\id+\mathbf m_i\cdot\boldsymbol\sigma)$ and $|\mathbf m_i|\le\eta$.}

\emph{Proof.} Divide $F$ by $|\det F|^{1/2}$ and drop a unitary that only relabels Bob's measurements. This leaves $F=e^{\theta\,\mathbf e\cdot\boldsymbol\sigma/2}$ with a unit vector $\mathbf e$ and $\theta\ge0$. Let $\theta>0$ and $k=\tanh\frac\theta2$. The condition now reads $\Phi(F^2)\ge\rho_A$. Write the effects of a POVM as $M_i=w_i(\id+\mathbf m_i\cdot\boldsymbol\sigma)$, so that $\sum_iw_i=1$ and $\sum_iw_i\mathbf m_i=0$, and let $|\mathbf m_i|\le\eta$ with $0<\eta\le1$. We look for numbers $r_i\ge0$ with the sum one for which the operators $M_i'$ in
\begin{equation}
 FM_iF=M_i'+r_i(F^2-\id)
 \label{S:strongfilter}
\end{equation}
form another POVM of this kind. They sum to $\id$. An operator $u_0\id+\mathbf u\cdot\boldsymbol\sigma$ has the required form if $|\mathbf u|\le\eta u_0$, and these operators form a convex cone. It contains $M_i'$ if $r_i$ is one of the two numbers
\[
 r_i^{(0)}=w_i\Bigl(1+\frac{\mathbf m_i\cdot\mathbf e}k\Bigr),\qquad
 r_i^{(1)}=w_i\,\frac{(1-\eta^2)(1+k\,\mathbf m_i\cdot\mathbf e)}{1-\eta^2k^2}\ge0 ,
\]
because in both cases $\eta^2u_0^2-|\mathbf u|^2=w_i^2(\eta^2-|\mathbf m_i|^2)$, with $u_0=w_i$ and $u_0=w_i(1+2k\,\mathbf m_i\cdot\mathbf e+\eta^2k^2)/(1-\eta^2k^2)\ge0$, respectively. By convexity it contains $M_i'$ for all numbers in between, and $\max\{r_i^{(0)},0\}$ is one of them. The sum of these maxima is at least $\sum_ir_i^{(0)}=1$, whereas $\sum_ir_i^{(1)}=(1-\eta^2)/(1-\eta^2k^2)<1$. A common mixture of $\max\{r_i^{(0)},0\}$ and $r_i^{(1)}$ therefore has the sum one.

Hence $\Phi(FM_iF)=\Phi(M_i')+r_i[\Phi(F^2)-\rho_A]$. The hidden ensemble that explains all $\Phi(M_i')$, together with the positive operator $\Phi(F^2)-\rho_A$, which answers $i$ with the probability $r_i$, explains the filtered state. The number of outcomes does not change, which by (F2) also covers projective measurements. The proof applies to several of these classes together, because it does not change the class of a POVM. \hfill$\square$

If a filter of determinant one turns Bob's vector $\boldsymbol\beta$ into $\boldsymbol\beta'$, the condition of the proposition means $\chi_{\boldsymbol\beta'}\ge\chi_{\boldsymbol\beta}$, up to Alice's filter. Hence
\begin{equation}
 \boldsymbol\beta\notin\mathcal S\ \ \text{and}\ \ \chi_{\boldsymbol\beta'}\ge\chi_{\boldsymbol\beta}
 \quad\Longrightarrow\quad\boldsymbol\beta'\notin\mathcal S .
 \label{S:order}
\end{equation}
By Eq.~\eqref{S:left} the order means $\gamma_{\boldsymbol\beta'}-\gamma_{\boldsymbol\beta}\ge|\Sigma(\gamma_{\boldsymbol\beta'}\boldsymbol\beta'-\gamma_{\boldsymbol\beta}\boldsymbol\beta)|$. For $\boldsymbol\beta=\tanh\theta\;\mathbf e$ and $\boldsymbol\beta'=\tanh\theta'\,\mathbf e$ on one ray with $\theta<\theta'$ it reads
\begin{equation}
 \tanh\frac{\theta+\theta'}2\ge|\Sigma\mathbf e| .
 \label{S:ray}
\end{equation}
Once $\tanh\theta\ge|\Sigma\mathbf e|$, steering that is lost at $\theta$ therefore does not return under any stronger filter along the same ray.

\emph{The best filter.---}Let $T_{ij}=\langle\sigma_i\otimes\sigma_j\rangle$ be the correlation matrix of a normalized state.

\textbf{Proposition S2 (The best filter).} \emph{Let $\mathcal N$ be a norm on the real $3\times3$ matrices with $\mathcal N(OTO')=\mathcal N(T)$ for all orthogonal $O,O'$ and with $\mathcal N(\mathbf u\mathbf v^{\mathsf T})=1$ for unit vectors $\mathbf u,\mathbf v$. Let $\chi$ be the state in Eq.~\eqref{S:normal}, let $A$ and $B$ be filters of determinant one, and let $z$ be the trace of $(A\otimes B)\,\chi\,(A\otimes B)^\dagger$ and $T$ the correlation matrix of this operator after normalization. Then $z\ge1$ and}
\begin{equation}
 z\,[\mathcal N(T)-1]\le\mathcal N(\Sigma)-1 .
 \label{S:bestfilter}
\end{equation}

\emph{Proof.} Collect the expectation values $\langle\sigma_\mu\otimes\sigma_\nu\rangle$ of an unnormalized state in the matrix $G$ as above. For $\chi$ this is $\Delta=\diag(1,s_1,s_2,s_3)$. Filters of determinant one act by Lorentz transformations on both sides. Let $G_s$ be the spatial block of $G$, and let $\mathbf x$ and $\mathbf y$ have the components $G_{i0}$ and $G_{0j}$. Then $z=G_{00}$ and $T=G_s/z$, so that $\varphi(G)=\mathcal N(G_s)-G_{00}$ equals $z\,[\mathcal N(T)-1]$. Let $G$ evolve under the infinitesimal boosts $-\mathbf x\,d\theta$ on the left and $-\mathbf y\,d\theta$ on the right. This gives
\[
 \frac{dG_{00}}{d\theta}=-|\mathbf x|^2-|\mathbf y|^2,\qquad
 \frac{dG_s}{d\theta}=-2\,\mathbf x\mathbf y^{\mathsf T}.
\]
A subgradient $M$ of $\mathcal N$ at $G_s$ obeys $\mathbf u^{\mathsf T}M\mathbf v\le\mathcal N(\mathbf u\mathbf v^{\mathsf T})=1$ for unit vectors, so that $\|M\|\le1$ and, for almost every $\theta$,
\begin{equation}
 \frac{d\varphi}{d\theta}\ge|\mathbf x|^2+|\mathbf y|^2-2\,\mathbf x^{\mathsf T}M\mathbf y\ge(|\mathbf x|-|\mathbf y|)^2\ge0 .
 \label{S:flow}
\end{equation}
The matrix remains of the form $\Lambda\Delta\Lambda'$ with Lorentz transformations that map $e_0=(1,0)$ to $\Lambda^{\mathsf T}e_0=\gamma_{\boldsymbol\alpha}(1,\boldsymbol\alpha)$ and $\Lambda'e_0=\gamma_{\boldsymbol\beta}(1,\boldsymbol\beta)$. Then $G_{00}=\gamma_{\boldsymbol\alpha}\gamma_{\boldsymbol\beta}(1+\boldsymbol\alpha\cdot\Sigma\boldsymbol\beta)\ge(1-\max_i|s_i|)\gamma_{\boldsymbol\alpha}\gamma_{\boldsymbol\beta}$. Since $G_{00}$ does not grow, $G$ stays in a compact set. The flow exists for all $\theta$, and $\int(|\mathbf x|^2+|\mathbf y|^2)\,d\theta$ is finite. Hence $G$ has a limit point with $\mathbf x=\mathbf y=0$. There $\Delta\Lambda'e_0=G_{00}\Lambda^{-1}e_0$ and $\Delta\Lambda^{\mathsf T}e_0=G_{00}(\Lambda'^{-1})^{\mathsf T}e_0$, that is, $\gamma_{\boldsymbol\beta}(1,\Sigma\boldsymbol\beta)=G_{00}\gamma_{\boldsymbol\alpha}(1,-\boldsymbol\alpha)$ and the same with $\boldsymbol\alpha$ and $\boldsymbol\beta$ exchanged. These equations require $\Sigma^2\boldsymbol\beta=\boldsymbol\beta$, and $\boldsymbol\alpha=\boldsymbol\beta=0$ because $|s_i|<1$. The limit point is $\Delta$ up to rotations, with $\varphi=\mathcal N(\Sigma)-1$ and $G_{00}=1$. Along the flow $\varphi$ has not decreased and $G_{00}$ has not increased. \hfill$\square$

For the root of the sum of the two largest squared singular values, which decides about the Clauser-Horne-Shimony-Holt (CHSH) inequality, this is the result of Ref.~\cite{vwolf}. For projective measurements we need the norm
\begin{equation}
 \mathcal N_{\rm p}(T)=2\,\overline{|T\mathbf e|} .
 \label{S:pnorm}
\end{equation}
For $T=\Sigma$ it is twice the mean length $\bar s=\overline{|\Sigma\mathbf e|}$ of the Letter.

\emph{A criterion for projective measurements.---}Let $\mathbf a$ and $\mathbf b$ be the Bloch vectors of the untrusted and the trusted party, and let the first index of $T$ belong to the untrusted party. For $|\mathbf r|<1$ let $L_{\mathbf r}$ act as the identity along $\mathbf r$ and as $\sqrt{1-|\mathbf r|^2}$ perpendicular to it. Then $|\mathbf r+L_{\mathbf r}\mathbf n|=1+\mathbf r\cdot\mathbf n$ for every unit vector $\mathbf n$. Let the trusted party measure the observables $(\mathbf r\cdot\mathbf e)\id+(L_{\mathbf r}\mathbf e)\cdot\boldsymbol\sigma$ with uniformly distributed unit vectors $\mathbf e$. A pure hidden state with the Bloch vector $\mathbf n$ gives $\overline{|\mathbf e\cdot(\mathbf r+L_{\mathbf r}\mathbf n)|}=\frac12(1+\mathbf r\cdot\mathbf n)$. The untrusted party reaches $\overline{|(\mathbf r\cdot\mathbf e)\mathbf a+TL_{\mathbf r}\mathbf e|}$ if it measures its spin along the direction of this vector, or along any axis if the vector vanishes. It can therefore steer if
\begin{equation}
 c(\mathbf r)=\frac{2\,\overline{|(\mathbf r\cdot\mathbf e)\mathbf a+TL_{\mathbf r}\mathbf e|}}{1+\mathbf r\cdot\mathbf b}>1
 \label{S:scale}
\end{equation}
for some $\mathbf r$. The criterion has a simple meaning. A filter of the trusted party that boosts with the velocity $\mathbf r$ turns $T$ into $T'=(\mathbf a\mathbf r^{\mathsf T}+TL_{\mathbf r})/(1+\mathbf r\cdot\mathbf b)$, and $c(\mathbf r)=\mathcal N_{\rm p}(T')$. If
\begin{equation}
 Q=TT^{\mathsf T}-\mathbf a\mathbf a^{\mathsf T}\ge0 ,
 \label{S:qmatrix}
\end{equation}
the criterion is exact: The untrusted party can steer by projective measurements only if Eq.~\eqref{S:scale} holds for some $\mathbf r$. If $T$ has the rank two or three after a filter of the trusted party has set $\mathbf b=0$, this is contained in Theorem~S21 of Ref.~\cite{ens}. An equivalent criterion is given in Ref.~\cite{spectral}. We give a direct proof that includes the limiting cases, because we need its hidden states.

If the state of the trusted party is pure, $\rho$ is a product and nothing is to be shown. Otherwise a filter of the trusted party sets $\mathbf b=0$ and multiplies $Q$ by a positive factor. With $\gamma=\gamma_{\mathbf r}$ put $\mathbf d=\gamma(\mathbf a+T\mathbf r)$ and $C=\gamma(\mathbf a\mathbf r^{\mathsf T}+TL_{\mathbf r})$. Then $CC^{\mathsf T}=Q+\mathbf d\mathbf d^{\mathsf T}$, and Eq.~\eqref{S:scale} becomes
\begin{equation}
 c(\mathbf r)=\frac2\gamma\,\overline{|C^{\mathsf T}\mathbf e|}=2\,\overline{\sqrt{(1-|\mathbf r|^2)\,\mathbf e^{\mathsf T}Q\mathbf e+[\mathbf e\cdot(\mathbf a+T\mathbf r)]^2}} .
 \label{S:contactform}
\end{equation}
We may assume $Q>0$. Otherwise let $c\le1$ and first depolarize the qubit of the untrusted party, so that $(\mathbf a,T)$ becomes $(\eta\mathbf a,\eta T)$ with $0<\eta<1$. This gives $c\le\eta$ and a state of full rank. Write $T=(TT^{\mathsf T})^{1/2}O$ with an orthogonal matrix $O$ and replace $\eta T$ by $\eta(TT^{\mathsf T}+\epsilon\id)^{1/2}O$. For small $\epsilon>0$ this is still a state, $c<1$ still holds because $c$ is uniformly continuous, and $Q$ has become $\eta^2(Q+\epsilon\id)>0$. The models for these states have a limit for $\epsilon\to0$ and then $\eta\to1$. For $Q>0$ the radial derivative of $c$ tends to $-\infty$ at $|\mathbf r|=1$, because the mean of $\mathbf e^{\mathsf T}Q\mathbf e/|\mathbf e\cdot(\mathbf a+T\mathbf r)|$ diverges there, and $c$ takes its maximum at an interior point $\mathbf r$. Label hidden states by unit vectors $\mathbf x$ with uniform probability. Give them the Bloch vector $C^{\mathsf T}\mathbf x/|C^{\mathsf T}\mathbf x|$ and the weight $2(|C^{\mathsf T}\mathbf x|+\mathbf d\cdot\mathbf x)$, which is nonnegative because $CC^{\mathsf T}\ge\mathbf d\mathbf d^{\mathsf T}$. For the measurement along $\mathbf m$ they report the sign of $\mathbf m\cdot\mathbf x$. Describe an operator $\frac12(u_0\id+\mathbf u\cdot\boldsymbol\sigma)$ by the four-vector $(u_0,\mathbf u)$. By parity and $\overline{\operatorname{sgn}(\mathbf m\cdot\mathbf x)\,\mathbf x}=\mathbf m/2$ the two outcomes differ by $(\mathbf d\cdot\mathbf m,C^{\mathsf T}\mathbf m)$. The sum of the outcomes is $c(\mathbf r)\gamma\,(1,\mathbf r)$, where the vector part follows from the stationarity of Eq.~\eqref{S:contactform}: A small boost $\mathbf h$ of the trusted party changes $C$ by $\mathbf d\,\mathbf h^{\mathsf T}$ and $\gamma$ by $\gamma\,\mathbf r\cdot\mathbf h$, so that at the maximum $2\,\overline{(\mathbf d\cdot\mathbf x)\,C^{\mathsf T}\mathbf x/|C^{\mathsf T}\mathbf x|}=c(\mathbf r)\gamma\,\mathbf r$. The state itself has the difference $(\mathbf a\cdot\mathbf m,T^{\mathsf T}\mathbf m)$ and the sum $(1,0)$. A boost with the velocity $\mathbf r$, which is a filter on the trusted side, turns them into $(\mathbf d\cdot\mathbf m,C^{\mathsf T}\mathbf m)$ and $\gamma(1,\mathbf r)$. If $c(\mathbf r)\le1$, the ensemble together with the positive operator $[1-c(\mathbf r)]\gamma\,(1,\mathbf r)$, which answers at random, is a model. \hfill$\square$

\emph{Proof of Theorem 2(c).---}If $\bar s>\frac12$, then $c(0)=2\bar s>1$ for $\chi$, and $0\in\mathcal S$. The filters $A^{-1}$ and $B^{-1}$ therefore enable both parties. Let now $\bar s\le\frac12$, that is, $\mathcal N_{\rm p}(\Sigma)\le1$. We show that $\mathcal S$ is empty. By (F1) it suffices to consider the state that the filter $\boldsymbol\alpha$ on the untrusted side produces from $\chi$. Up to a positive factor its matrix $Q$ is the spatial block of $\Lambda\diag(-1,s_1^2,s_2^2,s_3^2)\Lambda$ with the Lorentz boost $\Lambda$ of the velocity $\boldsymbol\alpha$. This block is positive semidefinite if and only if
\begin{equation}
 |\boldsymbol\alpha\cdot\mathbf v|\le|\Sigma\mathbf v|\qquad\text{for all vectors }\mathbf v,
 \label{S:ellipsoid}
\end{equation}
that is, if $\boldsymbol\alpha$ lies in the closed ellipsoid with the semiaxes $|s_i|$. The criterion \eqref{S:scale} is then exact. But $c(\mathbf r)$ is the value of $\mathcal N_{\rm p}$ for a state that filters produce from $\chi$, and Proposition~S2 gives $c(\mathbf r)\le1$ for every $\mathbf r$. No vector of the ellipsoid lies in $\mathcal S$.

Bloch components may be reflected. On the side of the trusted party a reflection maps models to models, and on the side of the untrusted party it relabels the measurements. The reflected operator $\chi$ need not be a state, but every effect of one party still leaves the other one with a positive operator, and the proofs need no more than this. Hence $\mathcal S$ depends only on the numbers $|s_i|$, and with $\boldsymbol\beta$ it contains all vectors with the components $\pm\beta_i$. We may take $s_i\ge0$. For a vector $\boldsymbol\beta$ outside the ellipsoid consider
\begin{equation}
 \boldsymbol\beta_\varrho=\Sigma\mathbf q_\varrho,\qquad
 \mathbf q_\varrho=\varrho\,(\varrho^2-1+\Sigma^2)^{-1/2}\boldsymbol\beta,\qquad \varrho>1 .
 \label{S:curve}
\end{equation}
The length of $\mathbf q_\varrho$ decreases from more than one at $\varrho\to1$ to $|\boldsymbol\beta|<1$ at $\varrho\to\infty$. Let it be one at $\varrho=\varrho_*$. Then $\boldsymbol\beta_*:=\boldsymbol\beta_{\varrho_*}$ lies on the surface of the ellipsoid. Let $q_i$ be the components of $\mathbf q_{\varrho_*}$. From $\beta_i^2=q_i^2-(1-s_i^2)q_i^2/\varrho_*^2$ one finds $1-|\boldsymbol\beta|^2=(1-|\boldsymbol\beta_*|^2)/\varrho_*^2$, that is, $\gamma_{\boldsymbol\beta}=\varrho_*\gamma_{\boldsymbol\beta_*}$. The vector $\Sigma(\gamma_{\boldsymbol\beta}\boldsymbol\beta-\gamma_{\boldsymbol\beta_*}\boldsymbol\beta_*)$ has the components $\gamma_{\boldsymbol\beta_*}q_i\,[s_i(\varrho_*^2-1+s_i^2)^{1/2}-s_i^2]$. The bracket lies between $0$ and $\varrho_*-1$, because $(\varrho_*-1+s_i^2)^2-s_i^2(\varrho_*^2-1+s_i^2)=(\varrho_*-1)^2(1-s_i^2)$. The length of this vector is therefore at most $(\varrho_*-1)\gamma_{\boldsymbol\beta_*}=\gamma_{\boldsymbol\beta}-\gamma_{\boldsymbol\beta_*}$. By Eq.~\eqref{S:left} this means
\begin{equation}
 \chi_{\boldsymbol\beta}\ge\chi_{\boldsymbol\beta_*} .
 \label{S:entry}
\end{equation}
Since $\boldsymbol\beta_*\notin\mathcal S$, Eq.~\eqref{S:order} gives $\boldsymbol\beta\notin\mathcal S$. If some $s_i$ vanishes, so does this component of $\boldsymbol\beta_\varrho$, and nothing else changes. \hfill$\square$

\emph{A curve that relates the two directions.---}If all $s_i$ are positive, the vectors \eqref{S:curve} form a curve from $\boldsymbol\beta$ to $\Sigma\boldsymbol\beta$. This is always the case if $\mathcal S$ is not empty: Because of $\chi\ge0$ a vanishing $s_i$ would imply $\sum_i|s_i|\le1$, and $\chi$ would be separable. Along the curve no component grows in modulus. It therefore enters the ellipsoid once, or starts there, and then remains inside.

\textbf{Proposition S3 (The curve).} \emph{Let $\mathcal S$ be the set for projective measurements, let all $s_i$ be positive, and let $\boldsymbol\beta\in\mathcal S$. Then $\mathcal S$ contains all points of the curve \eqref{S:curve} that lie in the ellipsoid \eqref{S:ellipsoid}, and also its end point $\Sigma\boldsymbol\beta$.}

\emph{Proof.} If $\boldsymbol\beta$ lies outside the ellipsoid, the point of entry $\boldsymbol\beta_*$ is in $\mathcal S$ by Eqs.~\eqref{S:entry} and \eqref{S:order}. It remains to follow the curve inside, where the criterion \eqref{S:scale} is exact. For $\mathbf u\in\mathbb R^3$ put $u_0=(1+|\mathbf u|^2)^{1/2}$ and $E_{\mathbf u}=\id+\mathbf u\mathbf u^{\mathsf T}/(1+u_0)$. The symmetric boost $B_{\mathbf u}$ that maps $e_0$ to $(u_0,\mathbf u)$ has the spatial block $E_{\mathbf u}$. With $\mathbf p=\gamma_{\boldsymbol\beta_\varrho}\boldsymbol\beta_\varrho$ let $G=B_{\mathbf p}\Delta B_{\mathbf u}$ describe the state behind the filter $\boldsymbol\beta_\varrho$ of the untrusted party, which has the left index, and a filter $\mathbf u$ of the trusted party. We use $G_s$, $\mathbf x$, $\mathbf y$ and $\varphi=\mathcal N_{\rm p}(G_s)-G_{00}$ as in the proof of Proposition~S2. Then $\boldsymbol\beta_\varrho\in\mathcal S$ if and only if $\varphi_*(\varrho)=\max_{\mathbf u}\varphi$ is positive. For $|\mathbf u|\to\infty$ the ratio $\varphi/G_{00}$ tends to $|\mathbf a'|-1$, where $\mathbf a'$ is the Bloch vector that a pure outcome of the trusted party leaves to the untrusted one. Since $|s_i|<1$, this limit is negative and bounded away from zero on the whole curve and its end point. All maxima therefore lie in a bounded region, $\varphi_*$ is continuous, and by Danskin's theorem its one-sided derivatives are rates of change of $\varphi$ at a maximum. We show that at every maximum the rate of change along the curve is nonnegative.

Let $G_s=\sum_jk_j\mathbf e_j\mathbf f_j^{\mathsf T}$ be a singular value decomposition at a maximum. The norm $\mathcal N_{\rm p}$ is differentiable away from zero. By rotation invariance its gradient at $G_s$ has the form $M=\sum_j\mu_j\mathbf e_j\mathbf f_j^{\mathsf T}$ with $0\le\mu_j\le1$. An infinitesimal boost $\boldsymbol\epsilon$ of the trusted party changes $\varphi$ by $\boldsymbol\epsilon\cdot(M^{\mathsf T}\mathbf x-\mathbf y)$. Hence $\mathbf y=M^{\mathsf T}\mathbf x$, and an infinitesimal boost $\boldsymbol\epsilon$ of the untrusted party changes $\varphi$ by $-\boldsymbol\epsilon\cdot(\mathbf x-M\mathbf y)=-\boldsymbol\epsilon\cdot(\id-MM^{\mathsf T})\mathbf x$. Equation~\eqref{S:curve} gives
\begin{equation}
 \frac{d\boldsymbol\beta_\varrho}{d\ln\varrho}=-\Theta\boldsymbol\beta_\varrho,\qquad
 \Theta=(\id-\Sigma^2)(\varrho^2-1+\Sigma^2)^{-1} .
 \label{S:generator}
\end{equation}
Up to a rotation, which does not change $\varphi$, this is the boost $\boldsymbol\epsilon=-E_{\mathbf p}\Theta\mathbf p\,d\ln\varrho$.

To evaluate it consider $G\mathsf gG^{\mathsf T}=B_{\mathbf p}\diag(1,-\Sigma^2)B_{\mathbf p}$. This matrix has a positive first element and the spatial block $-Q$, where $Q=G_sG_s^{\mathsf T}-\mathbf x\mathbf x^{\mathsf T}\ge0$ in the ellipsoid. The rest of its first column is $\mathbf z=G_{00}\mathbf x-G_s\mathbf y=(G_{00}-G_sM^{\mathsf T})\mathbf x$. Since $B_{\mathbf p}\mathsf gB_{\mathbf p}=\mathsf g$, we have $G\mathsf gG^{\mathsf T}+(\varrho^2-1)\,\mathsf g=B_{\mathbf p}\diag(\varrho^2,1-\varrho^2-\Sigma^2)B_{\mathbf p}$. The first columns of the inverses of both sides show that
\[
 E_{\mathbf p}\bigl[(\varrho^2-1+\Sigma^2)^{-1}-\varrho^{-2}\bigr]\mathbf p=\frac{E_{\mathbf p}\Theta\mathbf p}{\varrho^2}
\]
is a positive multiple of $(Q+\varrho^2-1)^{-1}\mathbf z$. The rate $d\varphi_*/d\ln\varrho$ is therefore a positive multiple of $\mathbf x^{\mathsf T}(\id-MM^{\mathsf T})(Q+\varrho^2-1)^{-1}\mathbf z$. Let $R=(G_sG_s^{\mathsf T}+\varrho^2-1)^{-1}$. Because $Q+\varrho^2-1=R^{-1}-\mathbf x\mathbf x^{\mathsf T}$ is positive definite, $\mathbf x^{\mathsf T}R\mathbf x<1$ and
\begin{equation}
 \mathbf x^{\mathsf T}(\id-MM^{\mathsf T})(Q+\varrho^2-1)^{-1}\mathbf z=\mathbf x^{\mathsf T}(\id-MM^{\mathsf T})R\mathbf z+\frac{\bigl[\mathbf x^{\mathsf T}(\id-MM^{\mathsf T})R\mathbf x\bigr]\bigl[\mathbf x^{\mathsf T}R\mathbf z\bigr]}{1-\mathbf x^{\mathsf T}R\mathbf x} .
 \label{S:rate}
\end{equation}
The matrices $\id-MM^{\mathsf T}$, $R$ and $G_{00}-G_sM^{\mathsf T}$ are diagonal in the basis $\mathbf e_j$ and positive semidefinite, the last one because $k_j\le G_{00}$. With $\mathbf z=(G_{00}-G_sM^{\mathsf T})\mathbf x$ no term of Eq.~\eqref{S:rate} is negative. Hence $\varphi_*$ does not decrease, and by continuity it is also positive at the end point. \hfill$\square$

\emph{Proof of Theorem 2(a).---}Let $\rho_A=\id/2$ and suppose that Bob can steer. Then $\rho$ is entangled. If it has an impossible coincidence, this has no classical explanation, and both parties can steer by the projective test \eqref{S:witness}. Otherwise $\rho$ has the form \eqref{S:normal}. Alice's local state is proportional to $A[\id+(\Sigma\boldsymbol\beta)\cdot\boldsymbol\sigma]A^\dagger$. It is maximally mixed only if $A^\dagger A\propto[\id+(\Sigma\boldsymbol\beta)\cdot\boldsymbol\sigma]^{-1}\propto\id-(\Sigma\boldsymbol\beta)\cdot\boldsymbol\sigma$, that is, $\boldsymbol\alpha=-\Sigma\boldsymbol\beta$. Since $\boldsymbol\beta\in\mathcal S$, Proposition~S3 gives $\Sigma\boldsymbol\beta\in\mathcal S$. The signs of the components do not matter, so that also $\boldsymbol\alpha\in\mathcal S$, and Alice can steer as well. One-way steering can therefore only lead from Alice to Bob. \hfill$\square$

\emph{Proof of Theorem 2(b).---}Let $\rho$ be a one-way X state. By Theorem~1 it has no impossible coincidence, so that its four diagonal elements are positive. Diagonal filters then make both local states maximally mixed, and diagonal unitaries make the other elements real. Thus $A$ and $B$ are diagonal, and $\boldsymbol\alpha$ and $\boldsymbol\beta$ lie on the third axis. We show that $\mathcal S$ contains with $(0,0,\beta)$, $\beta>0$, all shorter vectors on this axis. We take $s_3\ge0$. If $\beta>s_3$, this holds down to the length $s_3$, because by Eq.~\eqref{S:ray} steering that is lost at some length $\ge s_3$ does not return at a larger one. If $\beta\le s_3$, the curve \eqref{S:curve} covers the lengths from $\beta$ to $s_3\beta$. Repeated use of Proposition~S3 covers all lengths above zero, and $0\in\mathcal S$ by Theorem~2(c). If Alice can steer and Bob cannot, then $|\boldsymbol\alpha|<|\boldsymbol\beta|$. On the axis $h$ increases with the length, so that $h(\boldsymbol\alpha)<h(\boldsymbol\beta)$ and $\det\rho_B<\det\rho_A$ by Eq.~\eqref{S:localpurity}. \hfill$\square$

\emph{Examples.---}In Fig.~2(a) of the Letter $s_i=-0.7$, and each party can steer by projective measurements if and only if its own amplitude, $t_A$ or $t_B$, exceeds a critical value. At this value the filter vector lies outside the ellipsoid \eqref{S:ellipsoid}, where the criterion \eqref{S:scale} need not be exact. But the state is invariant under $U\otimes U$ with $U=\diag(1,e^{i\varphi})$, so that the hidden ensemble can be averaged over $\varphi$. It is then given by weights $H(dx)$ on the states $\ket{x,\varphi}=\cos x\ket0+e^{i\varphi}\sin x\ket1$ with uniform $\varphi$. The operators that it can supply to an outcome form a convex set. Comparing support functions, one finds that Bob cannot steer by projective measurements if and only if
\begin{equation}
 \int H(dx)\int_0^{2\pi}\frac{d\varphi}{2\pi}\,[\langle x,\varphi|R|x,\varphi\rangle]_+\ \ge\ \Tr\bigl[\Tr_A[(R\otimes\id)\rho]\bigr]_+
 \label{S:lp}
\end{equation}
for some $H$ with the sum $\rho_A$ and every real symmetric $2\times2$ matrix $R$. A shift of $\varphi$ makes every Hermitian $R$ real. Linear programs in which matrices $R$ and hidden states are generated on demand bracket the critical amplitude numerically between $0.2663$ and $0.2670$ (script \texttt{werner\_filter.py}).

The first published one-way state of two qubits, $w\pr{\psi^-}+\frac{1-w}5\bigl(2\pr0\otimes\frac\id2+3\,\frac\id2\otimes\pr1\bigr)$ with the singlet $\ket{\psi^-}$ \cite{bowles14}, is an X state, and Bob's local state is the purer one. In agreement with Theorem~2(b) its one-way steering points from Alice to Bob.

\emph{Exceptions to the purity rule.---}Outside X states the rule can fail if the purities are nearly equal. For small $\epsilon>0$ consider the operator
\begin{equation}
 \rho=\tfrac14\bigl\{\id\otimes\id+\epsilon(\sigma_1\otimes\id+\id\otimes\sigma_1)+w\bigl[(1+\epsilon)\sigma_1\otimes\sigma_3-\sigma_2\otimes\sigma_2-(1-\epsilon)\sigma_3\otimes\sigma_1\bigr]\bigr\}.
 \label{S:opposite}
\end{equation}
It is a state for all $w\ge0$ up to a value that exceeds $\frac12$. Both local states are $(\id+\epsilon\sigma_1)/2$. If the parties are exchanged, both local states and the spectrum remain the same. Within this range of $w$ we show that Alice can steer exactly for $w>w_A(\epsilon)$ and Bob exactly for $w>w_B(\epsilon)$ with
\begin{equation}
 w_B-w_A=\tfrac1{15}\epsilon^3+O(\epsilon^5),
 \label{S:cubic}
\end{equation}
for projective measurements and up to three outcomes. For $w_A<w\le w_B$ the state is thus one-way from Alice to Bob, and the exchanged state is one-way in the opposite direction.

For the proof let $T=\diag(l_1,l_2,l_3)$ with $l_i\ne0$ and let $\mathbf a$ and $\mathbf b$ be small. The matrix \eqref{S:qmatrix} is then positive, and the criterion \eqref{S:scale} is exact. Put $\bar l=\overline{|T\mathbf e|}$ and $g_i=\overline{e_i^2/|T\mathbf e|}$. An expansion to second order in $\mathbf a$, $\mathbf b$ and $\mathbf r$ gives
\[
 c(\mathbf r)=2\bar l-2\sum_i(\bar l\,b_i-l_ig_ia_i)r_i-\sum_i(\bar l-l_i^2g_i)r_i^2+\dots,\qquad
 \max_{\mathbf r}c=2\bar l+\sum_i\frac{(\bar l\,b_i-l_ig_ia_i)^2}{\bar l-l_i^2g_i}+\dots,
\]
where the omitted terms are of fourth order. For the other direction exchange $\mathbf a$ and $\mathbf b$. To the same order the maximum for the party with the Bloch vector $\mathbf a$ minus that for the other one is
\begin{equation}
 \sum_iW_i(b_i^2-a_i^2),\qquad W_i=\frac{\bar l^{\,2}-l_i^2g_i^2}{\bar l-l_i^2g_i}.
 \label{S:weak}
\end{equation}
After a rotation of Bob's qubit the state \eqref{S:opposite} has $\mathbf a=\epsilon\mathbf e_1$, $\mathbf b=\epsilon\mathbf e_3$ and $T=-w\diag(1+\epsilon,1,1-\epsilon)$. At $w=\frac12$ the averages $\overline{e_i^2e_j^2}=(1+2\delta_{ij})/15$ give $W_i=\frac5{12}-\frac\epsilon{15}(1,0,-1)_i+O(\epsilon^2)$. The maximum for Alice therefore exceeds that for Bob by $\epsilon^2(W_3-W_1)=\frac2{15}\epsilon^3$ to leading order. Both are $2w+O(\epsilon^2)$, so that the thresholds differ by half this amount. They are analytic functions of $\epsilon$ near zero. Indeed for $\epsilon=0$ and $w>0$ the function $c$ has its only maximum, $2w$, at $\mathbf r=0$, where its second derivative $-\frac43w\,\id$ is negative definite, and the implicit function theorem applies first to the maximum and then to the threshold. An exchange of the parties followed by a common rotation amounts to $\epsilon\to-\epsilon$. The difference is thus odd in $\epsilon$, which gives Eq.~\eqref{S:cubic}. At $w=0$ the state is separable, and the states with a model in a given direction form a closed convex set. Each threshold therefore separates the two regimes. \hfill$\square$

For $\epsilon=0.1$ one finds $w_A\simeq0.493388$ and $w_B\simeq0.493454$. For $w_A<w<w_B$ small changes of the state preserve the direction. Alice's local state can thus also be made slightly purer than Bob's. An example, again after a rotation of Bob's qubit, is the state with $\mathbf a=0.1004\,\mathbf e_1$, $\mathbf b=0.0996\,\mathbf e_3$ and $T=-0.49342\,\diag(1.1,1,0.9)$. Its one-way steering points to Bob, although $\Tr\rho_A^2-\Tr\rho_B^2=\frac1{12500}$. The script \texttt{opposite\_directions.py} proves in fractions that this operator is a state and that the numerator of $c(\mathbf r)$ in Eq.~\eqref{S:scale} exceeds the denominator by more than $4\times10^{-5}$ at $\mathbf r=(-0.1174,0,-0.1411)$ if Alice is the untrusted party. If Bob is, the numerator is smaller by more than $2.4\times10^{-5}$ for all $\mathbf r$. Since then $Q>0$, he cannot steer by projective measurements, and by Proposition~S4 neither by POVMs with three outcomes.

\emph{Measurements in a plane.---}Do the hidden states behind Eq.~\eqref{S:contactform} also explain POVMs? Let $\mathbf b=0$ and $Q>0$ as above, and let $\mathbf r$ maximize $c$. As a four-vector the hidden state with the label $\mathbf x$, a uniformly distributed unit vector, is
\begin{equation}
 P(\mathbf x)=2\bigl(1+\kappa(\mathbf x)\bigr)\bigl(|C^{\mathsf T}\mathbf x|,C^{\mathsf T}\mathbf x\bigr),\qquad \kappa(\mathbf x)=\frac{\mathbf d\cdot\mathbf x}{|C^{\mathsf T}\mathbf x|},
 \label{S:pool}
\end{equation}
where $|\kappa|\le1$ because $CC^{\mathsf T}\ge\mathbf d\mathbf d^{\mathsf T}$, and $P(\mathbf x)=0$ if $C^{\mathsf T}\mathbf x=0$. We extend $P$ to all vectors by $P(u\mathbf x)=uP(\mathbf x)$ for $u>0$. Let $\bar P$ be the mean of $P(\mathbf x)$, and put $Y(\mathbf m)=(\mathbf d\cdot\mathbf m,C^{\mathsf T}\mathbf m)$ and $\Phi_{\mathbf r}=\gamma(1,\mathbf r)$. The boost with the velocity $\mathbf r$ turns the state of the trusted party into $\Phi_{\mathbf r}$, so that an effect $w(\id+\mathbf m\cdot\boldsymbol\sigma)$ of the untrusted party leaves the operator $w[\Phi_{\mathbf r}+Y(\mathbf m)]$. As shown above, $\bar P=c(\mathbf r)\Phi_{\mathbf r}$. Hence
\[
 w\,[\Phi_{\mathbf r}+Y(\mathbf m)]=w\,[\bar P+Y(\mathbf m)]+w\,[1-c(\mathbf r)]\,\Phi_{\mathbf r} .
\]
If $c(\mathbf r)\le1$, the operator $[1-c(\mathbf r)]\Phi_{\mathbf r}$ is positive. It supplies the last term if it answers at random, with the weights of the outcomes as probabilities. The ensemble thus leads to a model for the POVM with the effects $w_i(\id+\mathbf m_i\cdot\boldsymbol\sigma)$ if there are response probabilities $p_i(\mathbf x)\ge0$ with
\begin{equation}
 \sum_ip_i(\mathbf x)=1,\qquad\overline{p_iP}=w_i\bigl[\bar P+Y(\mathbf m_i)\bigr].
 \label{S:explain}
\end{equation}
In this case we say that the ensemble explains the POVM. For a projective measurement the two hemispheres $\pm\mathbf m\cdot\mathbf x>0$ do this, as shown above. The matrix $C$ and the vector $\mathbf d$, which we call the bias, describe the ensemble.

\textbf{Proposition S4 (Measurements in a plane).} \emph{Let $C$ be a real $3\times3$ matrix and $\mathbf d$ a vector with $CC^{\mathsf T}\ge\mathbf d\mathbf d^{\mathsf T}$. Then the ensemble \eqref{S:pool} explains, in the sense of Eq.~\eqref{S:explain}, every POVM whose vectors $\mathbf m_i$ lie in a plane, and in particular every POVM with at most three outcomes.}

The proof follows after two lemmas.

\textbf{Lemma S1 (The sphere as a mixture of planes).} \emph{Let $\mathbf e$ be a unit vector, let $\boldsymbol\zeta$ run over the plane orthogonal to $\mathbf e$ with the probability density $\frac3{2\pi}(1+|\boldsymbol\zeta|^2)^{-5/2}$, and put $\Pi_{\boldsymbol\zeta}\mathbf x=\mathbf x-(\mathbf e\cdot\mathbf x)\mathbf e+(\boldsymbol\zeta\cdot\mathbf x)\mathbf e$. Let $f$ be a continuous function on $\mathbb R^3$ with $f(u\mathbf x)=uf(\mathbf x)$ for all $u>0$. Then the mean of $f(\mathbf x)$ over the unit sphere equals the mean of $f(\Pi_{\boldsymbol\zeta}\mathbf x)$ over the unit sphere and over $\boldsymbol\zeta$.}

\emph{Proof.} For a standard Gaussian vector $\mathbf g$ the expectation of $f(\mathbf g)$ is $\mathbb E|\mathbf g|$ times the mean of $f$ over the sphere, and the same holds for $f\circ\Pi_{\boldsymbol\zeta}$. Write $\mathbf g=r\mathbf n+s\mathbf e$ with a unit vector $\mathbf n\perp\mathbf e$ at the angle $\phi$, $r\ge0$ and real $s$. Then $f(\mathbf g)=rf(\mathbf n+u\mathbf e)$ with $u=s/r$, and the substitution $s=ur$ gives
\[
 \mathbb Ef(\mathbf g)=\frac1{(2\pi)^{3/2}}\int_0^{2\pi}\!\!d\phi\int du\,f(\mathbf n+u\mathbf e)\int_0^\infty r^3e^{-r^2(1+u^2)/2}dr=\Bigl(\frac2\pi\Bigr)^{1/2}\Bigl\langle\int\frac{f(\mathbf n+u\mathbf e)}{(1+u^2)^2}\,du\Bigr\rangle ,
\]
where $\langle\cdot\rangle$ is the mean over $\phi$. Since $\boldsymbol\zeta\perp\mathbf e$, also $f(\Pi_{\boldsymbol\zeta}\mathbf g)=rf(\mathbf n+(\boldsymbol\zeta\cdot\mathbf n)\mathbf e)$. The component $\boldsymbol\zeta\cdot\mathbf n$ has the density $\frac2\pi(1+u^2)^{-2}$, and $\mathbb Er=(\pi/2)^{1/2}$. This gives the same value. \hfill$\square$

\textbf{Lemma S2 (Singular ensembles).} \emph{If $CC^{\mathsf T}\ge\mathbf d\mathbf d^{\mathsf T}$ and the rank of $C$ is at most two, the ensemble \eqref{S:pool} explains every POVM.}

That POVMs and projective measurements have the same threshold in this case is also Theorem~S23 of Ref.~\cite{ens}. The following self-contained proof shares one step with the proof given there: The outcome whose affine function is smallest at the origin is answered on an arc that is not longer than a half circle.

\emph{Proof.} Lower ranks follow as limits. Let therefore $C$ have rank two, and let $\mathbf k$ span the kernel of $C^{\mathsf T}$. Since $CC^{\mathsf T}\ge\mathbf d\mathbf d^{\mathsf T}$, also $\mathbf d\cdot\mathbf k=0$. Hence $P(\mathbf x)$ and $Y(\mathbf m)$ depend only on the components of $\mathbf x$ and $\mathbf m$ orthogonal to $\mathbf k$. The mean length of this component of $\mathbf x$ is $\frac\pi4$. The mean over the sphere of a function of degree one in the component is therefore $\frac\pi4$ times its mean over the unit circle $\mathbf n\perp\mathbf k$. On this circle the Bloch vectors of the hidden states $P(\mathbf n)$ run once around a great circle of the Bloch sphere. A POVM acts through the projections of its vectors, which form a POVM in a plane with vectors of length at most one. Such a POVM arises by mixing and by merging outcomes from POVMs in the plane with unit vectors and at most three outcomes, because $w(\id+\mathbf m\cdot\boldsymbol\sigma)$ is the sum of $\frac w2(1\pm|\mathbf m|)(\id\pm\hat{\mathbf m}\cdot\boldsymbol\sigma)$ with $\hat{\mathbf m}=\mathbf m/|\mathbf m|$, or with any unit vector $\hat{\mathbf m}$ of the plane if $\mathbf m=0$. With two outcomes it is projective. Let it therefore have three outcomes with weights $w_i>0$ and unit vectors $\mathbf m_i$. We may assume $|\kappa|<1$, because otherwise the vector $\mathbf d$ can be shortened slightly, and the models have a limit. Suppose that the largest visibility $\eta$ for which the ensemble prepares $w_i[\bar P+\eta Y(\mathbf m_i)]$ is $\eta_*<1$.

Two geometric facts enter. The four-vectors $P(\mathbf n)$ span a space $E$ of three dimensions, which also contains $\bar P$ and all $Y(\mathbf m)$. Boundaries and interiors refer to this space. First, let $\mathcal K\subset E$ be the cone of the vectors $u[\bar P+Y(\mathbf m)]$ with $u\ge0$ and $|\mathbf m|\le1$ in the plane. Its boundary consists of those with $|\mathbf m|=1$. For $|\mathbf m|=1$ the vector $\bar P+Y(\mathbf m)$ is twice the sum of the hidden states with $\mathbf m\cdot\mathbf n>0$, which are null vectors of different directions. Every nonzero vector of $\mathcal K$ is therefore timelike. Second, for an arc $\mathcal A$ of the circle let $P_{\mathcal A}=\overline{1_{\mathcal A}P}$ be the sum of its hidden states, which is $\frac\pi4$ times the mean of $1_{\mathcal A}P$ over the circle. If $\mathcal A$ is shorter than a half circle, then $P_{\mathcal A}\notin\mathcal K$. Indeed, suppose first that $P_{\mathcal A}$ lies on the boundary, $P_{\mathcal A}=u[\bar P+Y(\mathbf m)]$ with $|\mathbf m|=1$. The half circle $\mathcal A'$ with $\mathbf m\cdot\mathbf n>0$ has $P_{\mathcal A'}=\frac12[\bar P+Y(\mathbf m)]$, so that $f=1_{\mathcal A}/u-2\cdot1_{\mathcal A'}$ obeys $\overline{fP}=0$. In terms of the angle $\varphi$ of the Bloch vector, which depends monotonically on $\mathbf n$, the hidden states are $P=p(\varphi)(1,\cos\varphi,\sin\varphi)$ with $p>0$. The products of $fp$ with $1$, $\cos\varphi$ and $\sin\varphi$ thus have the mean zero over the uniformly distributed $\mathbf n$. Hence $fp$ must change its sign at least four times, since otherwise its product with some function $u_0+u_1\cos(\varphi-\varphi_0)$ of the same signs would have a nonzero mean. But $f$ is a difference of two weighted indicators of arcs, which changes its sign at most twice. Hence $P_{\mathcal A}$ never lies on the boundary of $\mathcal K$. For very short arcs the direction of $P_{\mathcal A}$ is close to that of a null vector, so that $P_{\mathcal A}$ lies outside the closed cone $\mathcal K$. The arcs shorter than a half circle form a connected family, and $P_{\mathcal A}$ depends continuously on $\mathcal A$, so that $P_{\mathcal A}\notin\mathcal K$ for all of them.

Responses with the probabilities $p_i$ prepare the vectors $\overline{p_iP}\in E$ with the sum $\bar P$. The lists of vectors that arise in this way form a compact convex set. In the affine space of all lists of vectors in $E$ with the sum $\bar P$ the list $w_i\bar P$ is an interior point of this set. Indeed the matrix $\overline{PP^{\mathsf T}}$ is positive definite on $E$. With its inverse $M$ the responses $w_i+P^{\mathsf T}M\Delta_i$ prepare $w_i\bar P+\Delta_i$ for all small $\Delta_i\in E$ with $\sum_i\Delta_i=0$. The targets with the visibility $\eta_*$ thus form a boundary point. A supporting hyperplane in this affine space provides four-vectors $G_i\in E$, not all equal, such that $\overline{\max_j\langle G_j,P\rangle}=\sum_iw_i\langle G_i,\bar P+\eta_*Y(\mathbf m_i)\rangle$, where $\langle\cdot,\cdot\rangle$ is the Euclidean product, and optimal responses answer $i$ only where $\langle G_i,P\rangle$ is largest. Put $Z(\mathbf n)=|C^{\mathsf T}\mathbf n|-\mathbf d\cdot\mathbf n$, which is positive because of $|\kappa|<1$, and $\mathbf X=\mathbf n/Z(\mathbf n)$. For $G=(g_0,\mathbf g)$ one finds that $\langle G,P(\mathbf n)\rangle$ is a positive multiple of $g_0+(C\mathbf g+g_0\mathbf d)\cdot\mathbf X$, with a factor that does not depend on $G$. The labels thus compare affine functions $f_i$ of $\mathbf X$. If two of them have the same gradient, either one of the labels never answers, which is impossible because its target is not zero, or the functions coincide, and we merge the labels. At least two labels are left, because the $G_i\in E$ are not all equal. Up to sets of measure zero the hidden states in the cell $\{f_i=\max_jf_j\}$ therefore answer $i$, and their sum is the target $w_i[\bar P+\eta_*Y(\mathbf m_i)]$, or the sum of two merged targets. Since $\eta_*<1$, it lies in the interior of $\mathcal K$.

Among the labels that are left let 1 be the one whose function is smallest at the origin. For every other label $j$ write $f_1-f_j=\mathbf a_j\cdot\mathbf X-c_j$ with $\mathbf a_j\ne0$ and $c_j\ge0$. The cell of the label 1 consists of the unit vectors with $\mathbf a_j\cdot\mathbf n\ge c_jZ(\mathbf n)$ for all these $j$. Since $Z$ is a convex function of degree one, all vectors of the plane with this property form a convex cone, and this cone lies in a half plane. The cell is therefore an arc that is not longer than a half circle. If it is a half circle, the sum of its hidden states lies on the boundary of $\mathcal K$. If it is shorter, the sum does not belong to $\mathcal K$ by the second fact. Both contradict that this sum lies in the interior. Hence $\eta_*\ge1$. \hfill$\square$

\emph{Proof of Proposition S4.} Let $\mathbf e$ be orthogonal to the plane of the vectors $\mathbf m_i$. For every $\boldsymbol\zeta$ the four-vectors $P(\Pi_{\boldsymbol\zeta}\mathbf x)$ form the ensemble \eqref{S:pool} for $C_{\boldsymbol\zeta}=\Pi_{\boldsymbol\zeta}^{\mathsf T}C$ and $\mathbf d_{\boldsymbol\zeta}=\Pi_{\boldsymbol\zeta}^{\mathsf T}\mathbf d$, which obey $C_{\boldsymbol\zeta}C_{\boldsymbol\zeta}^{\mathsf T}\ge\mathbf d_{\boldsymbol\zeta}\mathbf d_{\boldsymbol\zeta}^{\mathsf T}$. The rank of $C_{\boldsymbol\zeta}$ is at most two, and $Y(\Pi_{\boldsymbol\zeta}\mathbf m)$ takes the place of $Y(\mathbf m)$. By Lemma~S2 this ensemble explains the POVM. With the mean $\bar P_{\boldsymbol\zeta}$ of its hidden states and with arbitrary four-vectors $G_i$ therefore
\[
 \sum_iw_i\,\langle G_i,\bar P_{\boldsymbol\zeta}+Y(\Pi_{\boldsymbol\zeta}\mathbf m_i)\rangle\ \le\ \overline{\max_i\,\langle G_i,P(\Pi_{\boldsymbol\zeta}\mathbf x)\rangle} .
\]
We average both sides over $\boldsymbol\zeta$. By Lemma~S1 the mean of $\bar P_{\boldsymbol\zeta}$ is $\bar P$, and the right side becomes the mean of $\max_i\langle G_i,P(\mathbf x)\rangle$. The mean of $\Pi_{\boldsymbol\zeta}\mathbf m_i=\mathbf m_i+(\boldsymbol\zeta\cdot\mathbf m_i)\mathbf e$ is $\mathbf m_i$. The inequality thus holds with $\bar P$, $Y(\mathbf m_i)$ and $P(\mathbf x)$ for all $G_i$. By the duality of linear programming this means that the ensemble \eqref{S:pool} explains the POVM. \hfill$\square$

\emph{Three outcomes.---}Let $\mathcal S$ belong to projective measurements, and let $\mathcal S_3\supseteq\mathcal S$ be the corresponding set for POVMs with at most three outcomes. Three vectors with $\sum_iw_i\mathbf m_i=0$ lie in a plane. Conversely every POVM in a plane arises from such POVMs by mixing and merging, as in the proof of Lemma~S2. The set $\mathcal S_3$ thus also belongs to all POVMs in a plane. In the ellipsoid \eqref{S:ellipsoid} the criterion \eqref{S:scale} is exact, and Proposition~S4 extends its models to these POVMs, so that $\mathcal S_3$ and $\mathcal S$ agree there. Proposition~S1 keeps the number of outcomes, so that Eqs.~\eqref{S:order} and \eqref{S:ray} hold for $\mathcal S_3$. Theorem~2(c) follows: If $\mathcal N_{\rm p}(\Sigma)\le1$, no vector of the ellipsoid lies in $\mathcal S_3$, and Eqs.~\eqref{S:entry} and \eqref{S:order} cover all other vectors. If $\boldsymbol\beta\in\mathcal S_3$ lies outside the ellipsoid, the same equations put the point of entry $\boldsymbol\beta_*$ into $\mathcal S_3$ and thus into $\mathcal S$, and the proof of Proposition~S3 leads from there to $\Sigma\boldsymbol\beta\in\mathcal S$. Inside the ellipsoid this holds directly. With maximally mixed $\rho_A$ this gives Theorem~2(a): If Bob can steer by POVMs with at most three outcomes, Alice can steer even by projective measurements. For Theorem~2(b), Eq.~\eqref{S:ray} for $\mathcal S_3$ and the agreement on the ellipsoid show that $\mathcal S_3$ contains with a vector on the axis all shorter ones, and the rest of the proof is unchanged. \hfill$\square$

If no filter enables a party, no LOCC protocol on single pairs does, also for a given number of outcomes [Lemma~S6(c)]. In the case $\bar s\le\frac12$ of Theorem~2(c) no such protocol therefore enables steering with up to three outcomes.

\section*{III. Theorem 2: all POVMs}\label{S:proofpovm}
Does the ensemble \eqref{S:pool} also explain the POVMs whose vectors span the space? For singular $C$ it does by Lemma~S2. We reduce the question for invertible $C$ to an inequality. We prove that the answer is yes for all $C$ and $\mathbf d$ if $5\%$ of the answers are random, and without this restriction if the ensemble has an axis and is at most $20$ times longer than wide. Then we show what this means for Theorem~2 (Corollaries~S1 to~S3).

\emph{Reduction to an inequality.---}Let $C$ be invertible, and put $\mu=\frac12(1+\kappa)$, $Z=|C^{\mathsf T}\mathbf x|-\mathbf d\cdot\mathbf x$, $L=\overline{\mu Z}$ and $\mathbf c=\overline{\mu\mathbf x}=\frac12\overline{\kappa\mathbf x}$. Since $\mu\mathbf x$ and $\mu Z$ are linear functions of $P(\mathbf x)$, the conditions \eqref{S:explain} read $\overline{p_i\mu Z}=w_iL$ and $\overline{p_i\mu\mathbf x}=w_i(\mathbf c+\frac14\mathbf m_i)$. By the duality of linear programming the ensemble explains all POVMs if and only if
\begin{equation}
 \overline{\max_i\,u_iG_{\mathbf m_i}(\mathbf x)}\ \ge0,\qquad
 G_{\mathbf m}(\mathbf x)=\mu\,\bigl[\mathbf m\cdot\mathbf x-g(\mathbf m)Z\bigr],\qquad
 g(\mathbf m)=\frac1L\Bigl(\mathbf c\cdot\mathbf m+\frac14\Bigr),
 \label{S:povm}
\end{equation}
for all $u_i\ge0$ and all unit vectors $\mathbf m_i$ whose convex hull contains the origin.

To see this let the outcomes have the scores $b_i\mu Z+\mathbf r_i\cdot\mu\mathbf x$ with any numbers $b_i$ and vectors $\mathbf r_i$, and put $z_i=b_iL+\mathbf r_i\cdot\mathbf c$. The means that the responses produce form a compact convex set. It contains the targets of all POVMs if and only if for no choice of the scores a POVM has a larger mean score than the best responses. The latter reach the mean of $\max_i(b_i\mu Z+\mathbf r_i\cdot\mu\mathbf x)$. By the minimax theorem the POVMs reach
\[
 \max\sum_iw_i\bigl(z_i+\tfrac14\mathbf r_i\cdot\mathbf m_i\bigr)=\min_{\mathbf s}\max_i\bigl(z_i+\tfrac14|\mathbf r_i-\mathbf s|\bigr) .
\]
We may subtract the same combination of $\mu Z$ and $\mu\mathbf x$ from all scores, because this changes both numbers by the same amount. Let this minimum therefore be zero and lie at $\mathbf s=0$. If an outcome with $z_i+\frac14|\mathbf r_i|=0$ has $\mathbf r_i=0$, its score vanishes, and the best responses reach at least zero. Otherwise the outcomes with $z_i+\frac14|\mathbf r_i|=0$ have unit vectors $\mathbf m_i=\mathbf r_i/|\mathbf r_i|$ whose convex hull contains the origin, and their scores are $u_iG_{\mathbf m_i}$ with $u_i=|\mathbf r_i|$. The other outcomes can only raise the maximum. Equation~\eqref{S:povm} is thus sufficient. It is also necessary, because a POVM with the vectors $\mathbf m_i$ gives these scores the mean zero. \hfill$\square$

Numerical evidence for generic ensembles led to the conjecture that POVMs give no advantage for the steering of two qubits \cite{nguyen}. For the ensembles that we need it reads as follows.

\textbf{Conjecture S1.} \emph{If $CC^{\mathsf T}\ge\mathbf d\mathbf d^{\mathsf T}$, the ensemble \eqref{S:pool} explains every POVM. For invertible $C$ this means that the inequality \eqref{S:povm} holds.}

Theorem~2 would then hold for all POVMs, by the argument given above for three outcomes. For $\mathbf d=0$, the case of Bell-diagonal states, models for all POVMs were first known up to a loss \cite{bdpovm}. By now the conjecture is a theorem in this case \cite{unital,ens}, and Theorem~S24 of Ref.~\cite{ens} proves it for vectors $\mathbf d$ below a bound that depends on the shape of $C$. It also holds for singular $C$ (Lemma~S2) and for ensembles with an axis if they are not too elongated (Lemma~S5). In the other cases numerical searches support it. We minimized the left side of Eq.~\eqref{S:povm} under the condition $\sum_iu_i=1$ from $2000$ random starting points, over POVMs with three or four outcomes, over $C=\diag(c_1,c_2,c_3)$ with $0<c_j<1$, and over all $\mathbf d$ that Conjecture~S1 allows. This form of $C$ is no restriction, because rotations and a common factor of $C$ and $\mathbf d$ do not matter. The smallest value was $-1.5\times10^{-5}$, and with a finer quadrature the value at this point is positive (program \texttt{povm\_inequality.c}, whose output gives the point and all values). Linear programs with discretized ensembles found no POVM with four outcomes that needs a lower visibility than projective measurements (script \texttt{coplanar\_povm.py}).

\textbf{Lemma S3 (Any ensemble, visibility 0.95).} \emph{Let $CC^{\mathsf T}\ge\mathbf d\mathbf d^{\mathsf T}$ and $\eta=0.95$. For every POVM with the effects $w_i(\id+\mathbf m_i\cdot\boldsymbol\sigma)$ there are response probabilities with which the ensemble \eqref{S:pool} prepares the operators $w_i[\bar P+\eta\,Y(\mathbf m_i)]$.}

The visibility $\eta$ is that of the measurement. The POVM with the vectors $\eta\,\mathbf m_i$ arises from the one with the vectors $\mathbf m_i$ if $5\%$ of the answers are given at random with the probabilities $w_i$. White noise of the weight $5\%$ on the measured qubit has the same effect if it acts directly before the measurement, that is, after all filters. If all weights of the ensemble are divided by $\eta$, it prepares $w_i[\bar P/\eta+Y(\mathbf m_i)]$.

The proof has two steps. Responses that do not depend on $C$ and $\mathbf d$ serve a family of symmetric tetrahedra with a visibility $\eta_0>0.9597$. Then we show that a POVM is either served by measurements in a plane or close to this family.

\emph{Symmetric tetrahedra.} Let $\mathbf s_1,\dots,\mathbf s_4$ be the vectors $(\pm1,\pm1,\pm1)$ whose components have the product one. Their sum vanishes, and $\frac14\sum_i\mathbf s_i\mathbf s_i^{\mathsf T}=\id$. For an orthogonal matrix $O$ and a unit vector $\mathbf q$ with components $q_j\ge0$ put $\mathbf n_i=O\,\diag(\mathbf q)\,\mathbf s_i$. We claim that the ensemble prepares $\frac14[\bar P+\eta_0Y(\mathbf n_i)]$ for $i=1,\dots,4$ with
\begin{equation}
 \eta_0=\frac{\sqrt6}\pi\arccos\tfrac13\simeq0.95978 .
 \label{S:tetra}
\end{equation}
Let $\mathbf f(\mathbf x)$ be an odd function with $\sum_j|f_j|\le1$. Then $p_i=\frac14(1+\mathbf s_i\cdot\mathbf f)$ are response probabilities. Because of $P(\mathbf x)-P(-\mathbf x)=4Y(\mathbf x)$ they prepare $\frac14[\bar P+2Y(\overline{\mathbf x\mathbf f^{\mathsf T}}\mathbf s_i)]$. The even part of $P$, which contains the bias, contributes the same to all outcomes. We thus need $\overline{\mathbf x\mathbf f^{\mathsf T}}=\frac12\eta_0O\,\diag(\mathbf q)$. Rotations of $\mathbf x$ reduce this to $O=\id$. If $\mathbf f$ is averaged over the changes of sign of one component of $\mathbf x$ together with the same component of $\mathbf f$, only the diagonal elements of the matrix remain. The diagonals that occur form a compact convex set, and the largest value of $\sum_ja_j\overline{x_jf_j}$ is
\[
 \mathcal M(\mathbf a)=\overline{\max_j|a_jx_j|} .
\]
By separation it suffices that $\mathcal M(\mathbf a)\ge\frac12\eta_0|\mathbf a|$ for all $\mathbf a$. Let all $a_j$ be positive, and let $\mathcal D$ be the part of the sphere with $a_1x_1\ge a_2|x_2|$ and $a_1x_1\ge a_3|x_3|$. Then $\partial\mathcal M/\partial a_1$ is $\frac1{2\pi}$ times the integral of $x_1$ over $\mathcal D$. The spherical Laplacian of $x_1$ is $-2x_1$. The divergence theorem therefore turns the integral into a sum over the four sides of $\mathcal D$, which lie on the great circles $a_1x_1=\pm a_2x_2$ and $a_1x_1=\pm a_3x_3$. A side contributes half its length times the first component of its normal, which points into $\mathcal D$. This gives
\begin{equation}
 \frac\pi{a_1}\frac{\partial\mathcal M}{\partial a_1}=\Lambda_{12}+\Lambda_{13},\qquad
 \Lambda_{jk}=\frac1{\sqrt{a_j^2+a_k^2}}\arctan\frac{a_ja_k}{a_l\sqrt{a_j^2+a_k^2}}=\int_0^1\frac{a_1a_2a_3\,dr}{a_l^2(a_j^2+a_k^2)+a_j^2a_k^2r^2} ,
 \label{S:sides}
\end{equation}
where $l$ is the third index. If $a_1\ge a_2$, the last integral shows that $\Lambda_{13}\ge\Lambda_{23}$. As a function of the squares, $\mathcal M$ thus does not grow if a larger $a_j^2$ is lowered and a smaller one is raised by the same amount. At a given length of $\mathbf a$ it is smallest for $a_1=a_2=a_3$. Homogeneity and Eq.~\eqref{S:sides} give $\mathcal M(1,1,1)=\frac{3\sqrt2}\pi\arctan\frac1{\sqrt2}$, and because of $2\arctan\frac1{\sqrt2}=\arccos\frac13$ this equals $\frac12\eta_0\sqrt3$. By continuity the bound also holds if some $a_j$ vanish.

\emph{General POVMs.} Let $\eta=\frac{19}{20}$. The lists $(w_i,\mathbf v_i)$ with $\sum_iw_i=1$ and $\sum_i\mathbf v_i=0$ for which the ensemble prepares $w_i\bar P+Y(\mathbf v_i)$ form a closed convex set. If it did not contain all lists $(w_i,\eta w_i\mathbf m_i)$, there would be numbers $a_i$ and vectors $\mathbf r_i$ for which $\sum_i(a_iw_i+\mathbf r_i\cdot\mathbf v_i)$ is smaller on the whole set than its largest value for POVMs with the visibility $\eta$. As above this value is $\min_{\mathbf s}\max_i(a_i+\eta|\mathbf r_i-\mathbf s|)$, and we may assume that it vanishes and that the minimum lies at $\mathbf s=0$. We show that the set reaches the value zero as well. This is clear if an outcome with the largest value has $\mathbf r_i=0$, because this outcome alone reaches zero. Otherwise the outcomes with the largest value have $\mathbf r_i=u_i\mathbf m_i$ and $a_i=-\eta u_i$ with $u_i>0$ and unit vectors $\mathbf m_i$ whose convex hull contains the origin. If three of them suffice for this, the POVM lies in a plane. By Proposition~S4 the ensemble explains it, and random answers lower the visibility to $\eta$. Let therefore four outcomes with weights $w_i>0$ be needed.

If three of the four outcomes alone reached a nonnegative value in some POVM with visibility one, Proposition~S4 would settle the case again. Otherwise there is for every $k$ a vector $\mathbf z_k$ with $|u_i\mathbf m_i-\mathbf z_k|<\eta u_i$ for the three $i\ne k$. Squaring gives $\mathbf m_i\cdot\mathbf z_k>h|\mathbf z_k|$ with $h=\sqrt{1-\eta^2}\simeq0.3122$. The face of the tetrahedron opposite to $\mathbf m_k$ thus has a distance above $h$ from the origin, and the tetrahedron contains the ball of radius $h$ around it. Moreover the sum of the three inequalities with the weights $w_i$ and $\sum_iw_i\mathbf m_i=0$ give $w_k>h(1-w_k)$, so that all $w_k$ exceed $h/(1+h)>0.2379$. The POVM is therefore nearly symmetric.

Let $\mathbf m_i=V(\mathbf s_i-\mathbf b)$ be the affine map that takes the $\mathbf s_i$ to the $\mathbf m_i$. Then $\mathbf b=\sum_iw_i\mathbf s_i$, and its components have at most the modulus $1-4h/(1+h)<\epsilon=0.0483$. Put $G=V^{\mathsf T}V$, let $G_{\rm d}$ be the diagonal part of $G$, and put $\mathbf g=G\mathbf b$. The product of two components of $\mathbf s_i$ is the third one. The four equations $|\mathbf m_i|=1$ thus mean
\[
 \Tr G+\mathbf b\cdot G\mathbf b=1,\qquad(G_{23},G_{31},G_{12})=\mathbf g .
\]
The face opposite to $\mathbf m_i$ has the distance $(1+\mathbf s_i\cdot\mathbf b)/|(V^{-1})^{\mathsf T}\mathbf s_i|>h$ from the origin. The mean over $i$ of the squares gives $\Tr G^{-1}<(1+|\mathbf b|^2)/h^2<10.33$. Let $l$ be an eigenvalue of $G$. Since $\Tr G\le1$, the two other ones add up to at most $1-l$, and their inverses to at least $4/(1-l)$. Hence $1/l+4/(1-l)<10.33$ and $0.184<l<0.526$. The sum of their squares is largest for $0.526$, $0.290$ and $0.184$, and the Frobenius norm of $G$ is below $0.63$. Now $\mathbf g=G_{\rm d}\mathbf b+(G-G_{\rm d})\mathbf b$ gives $|\mathbf g|\le0.63\,\epsilon+2\epsilon|\mathbf g|$, so that $|\mathbf g|<0.034$.

Write $V=OG^{1/2}$ with an orthogonal matrix $O$ and take the vectors $\mathbf n_i$ of the first step with this $O$ and $q_j=(G_{jj}/\Tr G)^{1/2}$. The matrix $G-G_{\rm d}$ has the trace zero and the Frobenius norm $\sqrt2|\mathbf g|$, and thus an operator norm of at most $2|\mathbf g|/\sqrt3$. The square roots differ in operator norm by at most $1/(2\sqrt{0.184})$ times this. With $\mathbf b\cdot G\mathbf b\le\epsilon^2(\Tr G+2\sqrt3|\mathbf g|)$ and $|\mathbf s_i|=\sqrt3$ we obtain
\[
 \bigl|\mathbf m_i-(\Tr G)^{1/2}\mathbf n_i\bigr|\le\bigl|(G^{1/2}-G_{\rm d}^{1/2})\mathbf s_i\bigr|+\bigl|G^{1/2}\mathbf b\bigr|\le\frac{|\mathbf g|}{\sqrt{0.184}}+\epsilon\sqrt{1+2\sqrt3|\mathbf g|}<0.131 .
\]
The sine of the angle between $\mathbf m_i$ and $\mathbf n_i$ is therefore below $0.131$, and $\mathbf m_i\cdot\mathbf n_i>0.9913$. By the first step the set contains the list with $w_i=\frac14$ and $\mathbf v_i=\frac14\eta_0\mathbf n_i$. It gives the value $\frac14\sum_iu_i(\eta_0\,\mathbf m_i\cdot\mathbf n_i-\eta)>0$, because $0.9597\times0.9913>0.951$. \hfill$\square$

The script \texttt{visibility\_095.py} checks every number in this proof with fractions.

\emph{Theorem 2 with random answers.---}Theorem~2 also holds if both parties may use, besides the POVMs with at most three outcomes, all POVMs of which $5\%$ of the answers are random, that is, all POVMs with $|\mathbf m_i|\le\eta=0.95$. Let $\mathcal S_\eta$ be the set that decides about steering by all these measurements. In the ellipsoid \eqref{S:ellipsoid} it agrees with $\mathcal S$: If projective measurements show no steering, the ensemble that explains them also explains the others, by Proposition~S4 and Lemma~S3. By Proposition~S1 the relations \eqref{S:order} and \eqref{S:ray} hold for $\mathcal S_\eta$ as well. The argument given for three outcomes in Sec.~II uses nothing else.

\emph{Critical arcs.---}The next lemma replaces a statement about all POVMs by one about single arcs of great circles. Let $\mathbf p_{\mathbf m}$ be the unit vector in the direction of $\mathbf m+4\mathbf c$. We call an arc $\mathcal A$ of a great circle with a length $0<|\mathcal A|\le\pi$ \emph{critical} for the unit vector $\mathbf m$ if
\begin{equation}
 \int_{\mathcal A}\mathbf x\,G_{\mathbf m}(\mathbf x)\,ds=0 ,
 \label{S:critical}
\end{equation}
where $ds$ is the element of length. In a given plane these are two conditions for the two ends of the arc.

\textbf{Lemma S4 (Critical arcs).} \emph{Let $C$ be invertible and $CC^{\mathsf T}\ge\mathbf d\mathbf d^{\mathsf T}$. Suppose that for every unit vector $\mathbf m$ and every arc $\mathcal A$ that is critical for $\mathbf m$ and whose plane does not contain $\mathbf p_{\mathbf m}$ the integral of $G_{\mathbf m}$ over the spherical triangle with the corner $\mathbf p_{\mathbf m}$ and the opposite side $\mathcal A$ is not negative. Then the ensemble \eqref{S:pool} explains every POVM.}

\emph{Proof.} Since $|\kappa|\le1$, with equality only on a set of measure zero, $|\mathbf c|<\frac14$. For a convex cone $\mathcal K$ let $\mathbf U=\overline{1_{\mathcal K}\mu\mathbf x}$ and $w=\overline{1_{\mathcal K}\mu Z}/L$. Let $\Gamma(\mathbf U)$ be the smallest $u\ge0$ for which $\mathbf U$ lies in the ball with the center $u\mathbf c$ and the radius $u/4$, and put $\Delta(\mathcal K)=\Gamma(\mathbf U)-w$. For half spaces $\Delta$ vanishes, because $\{\mathbf m\cdot\mathbf x\ge0\}$ has $w=\frac12$ and $\mathbf U=\frac12(\mathbf c+\frac14\mathbf m)$.

Suppose that the ensemble does not explain some POVM, and let $\eta_*<1$ be the largest visibility for which it prepares $w_i[\bar P+\eta_*Y(\mathbf m_i)]$. As in the proof of Lemma~S2 optimal responses compare affine functions $f_i$ of $\mathbf X=\mathbf x/Z$, where directions with $Z=0$ have measure zero. The four-vectors $P(\mathbf x)$ now span the whole space. After equal functions have been merged, at least two are left, and their gradients differ. Let $f_1$ have the smallest value at the origin. Its cell consists of the directions $\mathbf x$ with $\mathbf a_j\cdot\mathbf x>c_jZ$ for all $j\ne1$, where $f_1-f_j=\mathbf a_j\cdot\mathbf X-c_j$ and $c_j\ge0$. Since $Z$ is a convex function, this is an open convex cone $\mathcal K$. It does not contain the origin, and its hidden states prepare a target $w[\bar P+\eta_*Y(\mathbf m_*)]$ with $w>0$ and $|\mathbf m_*|\le1$. Hence $\mathbf U=w(\mathbf c+\frac14\eta_*\mathbf m_*)$ and $\Delta(\mathcal K)<0$. The same is true for a cone with finitely many faces that approximates $\mathcal K$ from inside.

The intersections of the same number of closed half spaces $\mathbf n_j\cdot\mathbf x\ge0$ form a compact family, on which $\Delta$ is continuous, with the value zero for cones without interior points. Therefore $\Delta$ has a minimum $\Delta(\mathcal K_0)<0$ in this family, and $\mathcal K_0$ has interior points. We drop the half spaces that do not contribute a face. At least two are left, and the faces cut the sphere in arcs $\mathcal A_j$ of length at most $\pi$. The vector $\mathbf U_0$ of $\mathcal K_0$ obeys $\mathbf n_j\cdot\mathbf U_0>0$ for all $j$, so that its direction $\mathbf p$ lies in the interior of $\mathcal K_0$. The point $\mathbf U_0/\Gamma(\mathbf U_0)$ has the form $\mathbf c+\frac14\mathbf m$ with a unit vector $\mathbf m$. Hence $\mathbf p=\mathbf p_{\mathbf m}$, and the gradient of $\Gamma$ at $\mathbf U_0$ is $\mathbf m/(\mathbf c\cdot\mathbf m+\frac14)$. If $\mathbf n_j$ changes by a small vector $\boldsymbol\epsilon\perp\mathbf n_j$, then $\Delta(\mathcal K_0)$ changes in first order by
\[
 \frac1{4\pi(\mathbf c\cdot\mathbf m+\frac14)}\int_{\mathcal A_j}(\boldsymbol\epsilon\cdot\mathbf x)\,G_{\mathbf m}(\mathbf x)\,ds .
\]
At the minimum this vanishes for all $\boldsymbol\epsilon$. All arcs $\mathcal A_j$ are thus critical for $\mathbf m$. Because $\Gamma$ is homogeneous, $\Delta(\mathcal K_0)=\overline{1_{\mathcal K_0}G_{\mathbf m}}/(\mathbf c\cdot\mathbf m+\frac14)$. The triangles with the corner $\mathbf p$ and the opposite sides $\mathcal A_j$ fill $\mathcal K_0$, and none of them makes a negative contribution. This contradicts $\Delta(\mathcal K_0)<0$. \hfill$\square$

\textbf{Lemma S5 (Ensembles with an axis).} \emph{Let $C=c_\perp\diag(1,1,\tau)$ and $\mathbf d=\delta C\mathbf e_3$ with $c_\perp>0$, $0<\tau\le20$ and $|\delta|\le1$. Then the ensemble \eqref{S:pool} explains every POVM.}

\emph{Proof by computer.} For given $\mathbf x$ the hidden states for different $\delta$ have the same Bloch vector, and their weights are linear in $\delta$. The ensemble for $\delta$ is therefore a mixture of those for $\delta=\pm1$, whose models can be mixed. By reflection it suffices to treat $\delta=1$.

The program \texttt{critical\_arcs.cpp} starts from the arcs. Rotations about the third axis and reflections bring the plane of an arc to the form $\mathbf x(\varphi)=(\cos\varphi,\ \cos\iota\sin\varphi,\ \sin\iota\sin\varphi)$ with $0\le\iota\le\frac\pi2$. With the two ends of the arc and with $\tau$ this gives four variables. They leave at most two possible vectors $\mathbf m$. Let $\mathbf n$ be a unit normal of the plane of the arc, and let $\mathbf v$ be the component of $\mathbf m/g(\mathbf m)$ in this plane. Equation~\eqref{S:critical} is then a linear system for its two components,
\begin{equation}
 \int_{\mathcal A}\mu\,\mathbf x\,(\mathbf x\cdot\mathbf v)\,ds=\int_{\mathcal A}\mu\,\mathbf x\,Z\,ds ,
 \label{S:arcsystem}
\end{equation}
with a positive matrix. Since $|\mathbf m|=1$, the vector $\mathbf m/g(\mathbf m)=\mathbf v+\zeta\,\mathbf n$ obeys
\begin{equation}
 |\mathbf v+\zeta\,\mathbf n|=4\,[L-\mathbf c\cdot(\mathbf v+\zeta\,\mathbf n)] ,
 \label{S:arcnormal}
\end{equation}
which leads to a quadratic equation for $\zeta$. An arc is thus critical for at most two vectors $\mathbf m$, and there can be two. For $C=\id$, $\mathbf d=\mathbf e_3$ and a half circle in the plane orthogonal to $\mathbf n=\mathbf e_3$, for instance, they belong to $\zeta\simeq0.0858$ and $\zeta\simeq-3.2858$. We extend $G_{\mathbf m}$ to all vectors by $G_{\mathbf m}(\mathbf q)=|\mathbf q|\,G_{\mathbf m}(\mathbf q/|\mathbf q|)$ and $G_{\mathbf m}(0)=0$. With $\mathbf q=(1-r)\,\mathbf p_{\mathbf m}+r\,\mathbf x$ the integral of $G_{\mathbf m}$ over the triangle is
\begin{equation}
 |\mathbf n\cdot\mathbf p_{\mathbf m}|\,|\mathcal A|\,\mathcal J,\qquad
 \mathcal J=\frac1{|\mathcal A|}\int_{\mathcal A}ds\int_0^1dr\;\frac{r\,G_{\mathbf m}(\mathbf q)}{|\mathbf q|^4} .
 \label{S:triangle}
\end{equation}
The program divides the range of the four variables into boxes. For each box it computes $\mathbf v$, the two values of $\zeta$, the corner $\mathbf p_{\mathbf m}$ and $\mathcal J$ as polynomials of second or third degree in the four variables, together with a bound for the remainder. Gauss rules evaluate the integrals. Their errors are bounded with interval Taylor coefficients of the integrands. All rounding errors are included. The values of $\exp$, $\sin$, $\cos$ and $\tan$ in this program and in the second one below come from tables and short series with proven error bounds (file \texttt{elementary.h}). We thus assume only that the processor rounds the basic operations and square roots correctly. A box is divided until for both values of $\zeta$ either $\mathcal J>0$ or Eq.~\eqref{S:arcnormal} has no solution. As long as $|\mathbf q|$ might vanish in a box, it counts as undecided. The limits $|\mathcal A|\to0$ and $\mathbf n\cdot\mathbf p_{\mathbf m}\to0$, in which the integral over the triangle vanishes, are included. For short arcs the matrix in Eq.~\eqref{S:arcsystem} degenerates, and the program uses another enclosure of $\mathbf v$. By Eq.~\eqref{S:arcsystem} the function $\mathbf x\cdot\mathbf v-Z$, multiplied by the weight $\mu$, which is positive almost everywhere, is orthogonal to all linear functions of $\mathbf x$ on the arc. Unless it vanishes on the whole arc, it thus changes its sign at least twice, because some linear function is positive between the ends of the arc, and for every single point there another one changes its sign on the arc only at this point. In both cases it has two zeros, and the mean value theorem gives a second linear equation for $\mathbf v$. The system of both equations stays regular for $|\mathcal A|\to0$. For $0.1\le\tau\le20$ this needed $3.2\times10^6$ boxes. No box remained undecided.

The second program, \texttt{axial\_povm.cpp}, starts from the vectors $\mathbf m$ and proves the lemma for $0<\tau\le2.8$ in a different way. Rotations about the third axis bring $\mathbf m$ to the form $(\sin\gamma,0,\cos\gamma)$, and a reflection of the second axis allows $n_2\ge0$. The four variables are now $\tau$, $\gamma$ and the direction of $\mathbf n$. The square bracket $\tilde G_{\mathbf m}(\mathbf x)=\mathbf m\cdot\mathbf x-g(\mathbf m)Z$ in $G_{\mathbf m}=\mu\,\tilde G_{\mathbf m}$ is a concave function of degree one, and it is not positive at both ends of a diameter. On every great circle the points with $\tilde G_{\mathbf m}>0$ thus form one arc of length at most $\pi$ or none. The factor $\mu$ is positive except at the point $-\mathbf e_3$, where it vanishes. This single point contributes nothing to the integrals, and everywhere else $G_{\mathbf m}$ has the sign of $\tilde G_{\mathbf m}$. A critical arc contains the whole arc with $\tilde G_{\mathbf m}>0$ and ends outside of it. Otherwise $\tilde G_{\mathbf m}$ would change its sign at most once on $\mathcal A$, and $(\mathbf q\cdot\mathbf x)G_{\mathbf m}$ would not change its sign for some vector $\mathbf q$ in the plane, in contradiction to Eq.~\eqref{S:critical}. The program divides the circle into $36$ to $160$ cells and encloses $\tilde G_{\mathbf m}$ and $G_{\mathbf m}$ on all cells, the integrals of $G_{\mathbf m}$ and $\mathbf x\,G_{\mathbf m}$ over all cells, and the integrals of $G_{\mathbf m}$ over the triangles between $\mathbf p_{\mathbf m}$ and the cells. The sign of $\tilde G_{\mathbf m}$ decides which pairs of cells may contain the ends of a critical arc. For each of them the program shows one of two things. Either the component of the integral \eqref{S:critical} along one of twelve directions in the plane, which are $15^\circ$ apart, is not zero, so that no critical arc ends there. Or the integral over the triangle is positive. Shapes with $\tau\le0.015$ are treated at once, with intervals for $g(\mathbf m)$ and $\mathbf p_{\mathbf m}$ that cover all of them. Let $c_\perp=1$, $x_\perp=(x_1^2+x_2^2)^{1/2}$ and $\tilde G^0_{\mathbf m}=\mathbf m\cdot\mathbf x-g(\mathbf m)\,x_\perp$. Then $|\tilde G_{\mathbf m}-\tilde G^0_{\mathbf m}|\le2g(\mathbf m)\,\tau|x_3|$, whereas $G_{\mathbf m}$ differs from $\frac12\tilde G^0_{\mathbf m}$ by at most $\frac12\bigl(|m_1|\,\tau|x_3|+|m_3x_3|\min\{1,\tau|x_3|/x_\perp\}\bigr)+0.151\,g(\mathbf m)\,\tau|x_3|$. The minimum is one for $x_\perp=0$. The program calculates with $\tilde G^0_{\mathbf m}$. It adds the first bound to the enclosures of $\tilde G_{\mathbf m}$, and the second one, with the weight of the respective integral, to those of $G_{\mathbf m}$ and of all integrals. A pair of cells also remains undecided as long as $|\mathbf q|$ might vanish. The proof took $6.6$ million boxes, and again no box remained undecided. Together the two programs cover all $\tau\le20$. They share only the elementary functions and interval operations, and both prove the range $0.1\le\tau\le2.8$. The script \texttt{interval\_proof.py} checks from their output that the intervals leave no gap. \hfill$\square$

Numerically the method ends at $\tau\simeq27.4$, which corresponds to $|s_3|\simeq0.964$. For larger $\tau$ there are critical arcs with a negative integral, although we found no POVM that these ensembles fail to explain.

\emph{States with one coherence.---}Consider the X states with only one coherence, say $\langle01|\rho|10\rangle$. They do not change under $e^{i\varphi\sigma_3}\otimes e^{i\varphi\sigma_3}$. One photon that two parties share is of this kind, also with losses and background counts. So is, up to local unitaries, a Bell pair after the noise on one qubit that is considered below.

If the coherence vanishes, the state is separable. Otherwise $\rho_{01}$ and $\rho_{10}$ are positive, where $\rho_{00}$, $\rho_{01}$, $\rho_{10}$ and $\rho_{11}$ are the diagonal elements. If then $\rho_{00}$ or $\rho_{11}$ vanishes, $\ket{00}$ or $\ket{11}$ is an impossible coincidence without a classical explanation, and by Theorem~1 both parties can steer. Parts~(a) and~(b) of Theorem~2 restrict only one-way states and thus hold here for all POVMs.

There remain the states with four positive diagonal elements. They have the form \eqref{S:normal} with $|s_1|=|s_2|$ and with $\boldsymbol\alpha$ and $\boldsymbol\beta$ on the third axis. In terms of the matrix elements
\begin{equation}
 |s_3|=\frac{\bigl|\sqrt{\rho_{01}\rho_{10}}-\sqrt{\rho_{00}\rho_{11}}\bigr|}{\sqrt{\rho_{01}\rho_{10}}+\sqrt{\rho_{00}\rho_{11}}},\qquad
 |s_1|=\frac{|\langle01|\rho|10\rangle|}{\sqrt{\rho_{01}\rho_{10}}+\sqrt{\rho_{00}\rho_{11}}} .
 \label{S:coherence}
\end{equation}

\textbf{Corollary S1 (One coherence).} \emph{Consider X states with only one coherence and the numbers $|s_1|$ and $|s_3|$ of Eq.~\eqref{S:coherence}. Parts~(a) and~(b) of Theorem~2 hold for all POVMs if $|s_3|\le0.95$, if $|s_1|\ge0.39$, or if a diagonal element of the state vanishes. If $|s_3|\le0.95$ and the filter vector of a party is not longer than $|s_3|$, this party can steer by POVMs only if it can steer by projective measurements.}

\emph{Proof.} The third case was treated above. Let the four diagonal elements be positive. We first assume $|s_3|\le0.95$. As in the proof of Theorem~2(c) the signs of the $s_i$ and of the components of $\boldsymbol\alpha$ and $\boldsymbol\beta$ do not matter. We take $s_1,s_3\ge0$. Let the untrusted party filter with the vector $(0,0,\beta)$, where $0\le\beta\le s_3$, and let the trusted party apply a filter with the vector $(0,0,r)$, which does not matter. An effect that is proportional to $\id+\mathbf m\cdot\boldsymbol\sigma$ behind the filter then leaves the trusted party, up to a common factor, with the four-vector
\begin{equation}
 \bigl(1+\beta s_3r+(\beta+s_3r)m_3,\ c_\perp m_1,\ c_\perp m_2,\ r+\beta s_3+(s_3+\beta r)m_3\bigr),\qquad c_\perp=s_1\sqrt{(1-r^2)(1-\beta^2)} .
 \label{S:axialstate}
\end{equation}
This is $\Phi+Y(\mathbf m)$ with $\Phi=(1+\beta s_3r,0,0,r+\beta s_3)$, $C=\diag(c_\perp,c_\perp,s_3+\beta r)$ and $\mathbf d=(\beta+s_3r)\,\mathbf e_3$. The condition $|\mathbf d|\le s_3+\beta r$ holds because $(s_3-\beta)(1-r)\ge0$ and $(s_3+\beta)(1+r)\ge0$. For $s_1=0$ the state is diagonal and separable. For $s_3=0$ only $\beta=0$ remains, $C$ is singular, and Lemma~S2 applies. Let now $s_1,s_3>0$. Put $\tau=(s_3+\beta r)/c_\perp$, $\epsilon=\tau^{-2}$ and
\begin{equation}
 I_0=\int_0^1\!\sqrt{\epsilon+(1-\epsilon)u^2}\,du=\frac{1+\epsilon\Lambda}2,\qquad
 I_2=\int_0^1\!\frac{u^2\,du}{\sqrt{\epsilon+(1-\epsilon)u^2}}=\frac{1-\epsilon\Lambda}{2(1-\epsilon)},\qquad
 \Lambda=\frac{\operatorname{artanh}\sqrt{1-\epsilon}}{\sqrt{1-\epsilon}} ,
 \label{S:shape}
\end{equation}
where $\Lambda=\arcsin\sqrt{1-1/\epsilon}/\sqrt{\epsilon-1}$ for $\epsilon>1$, and $\Lambda=I_0=1$ and $I_2=\frac13$ for $\epsilon=1$. The hidden states have the sum $\bar P=2\bigl((s_3+\beta r)\,I_0,\,0,\,0,\,(\beta+s_3r)\,I_2\bigr)$. It equals $\Phi$ if and only if
\begin{equation}
 r=\beta\,\frac{2I_2-s_3}{1-2I_2s_3},\qquad
 \beta^2=\frac{(1-2I_0s_3)(1-2I_2s_3)}{(2I_0-s_3)(2I_2-s_3)},\qquad
 s_1^2=\frac{(1-2I_2s_3)(2I_2-s_3)}{2\tau^2(I_0-I_2)(4I_0I_2-1)} .
 \label{S:axialthreshold}
\end{equation}
The case $2I_2=s_3$ does not occur. It would mean $r=0$ and $2I_0s_3=1$, thus $4I_0I_2=1$, whereas the Cauchy--Schwarz inequality for $\int_0^1u\,du=\frac12$ gives $4I_0I_2>1$. The first two equations give $s_3+\beta r=(1-s_3^2)/(2I_0-s_3)$ as well as $1-r^2=2(I_0-I_2)(1-s_3^2)/[(2I_0-s_3)(1-2I_2s_3)]$ and $1-\beta^2=(4I_0I_2-1)(1-s_3^2)/[(2I_0-s_3)(2I_2-s_3)]$. The third one then follows from $\tau c_\perp=s_3+\beta r$.

Fix $\beta<s_3$, and suppose that projective measurements do not show steering for some value $s_1=s$. The function $c$ of Eq.~\eqref{S:scale} is then at most one for all $\mathbf r=(0,0,r)$. For fixed $|r|<1$ it grows with $s_1$ without bound, and for $r=\pm1$ it is $|\beta\pm s_3|/(1\pm\beta s_3)<1$. For some $s_1\ge s$ its largest value on the axis is therefore one, and the maximum lies at $|r|<1$. The operator $\chi$ with this $s_1$ need not be a state. We therefore verify $\bar P=\Phi$ directly. On the axis $c$ is the quotient of $c_1=2(s_3+\beta r)I_0$ and $c_2=1+\beta s_3r$. From $c_1=2\int_0^1[(s_3+\beta r)^2u^2+c_\perp^2(1-u^2)]^{1/2}du$ one finds
\[
 (1-r^2)\,\frac{dc_1}{dr}+r\,c_1=2(\beta+s_3r)\,I_2,\qquad(1-r^2)\,\frac{dc_2}{dr}+r\,c_2=r+\beta s_3 .
\]
At the maximum $c=1$ the functions $c_1$ and $c_2$ agree, and so do their derivatives. Hence also the right sides agree, that is, $\bar P=\Phi$. For this $s_1$ Eq.~\eqref{S:axialthreshold} thus holds with some $\tau$. We need a bound on $\tau$. A short calculation gives
\begin{equation}
 (1-2I_0s_3)(1-2I_2s_3)-s_3^2(2I_0-s_3)(2I_2-s_3)=(1-s_3^2)\bigl[1+s_3^2-2(I_0+I_2)\,s_3\bigr] .
 \label{S:factor}
\end{equation}
Here $2I_0\ge1>s_3$ and $2I_2\le1$. If $2I_2<s_3$, then $2(I_0+I_2)>(2I_2)^{-1}+2I_2>s_3^{-1}+s_3$, because $u+u^{-1}$ decreases for $u<1$. The right side of Eq.~\eqref{S:factor} is then negative, and both the numerator and the denominator of $\beta^2$ are negative. This means $\beta>s_3$, which we excluded. Therefore $2I_2>s_3$, and $\beta\le s_3$ is equivalent to
\begin{equation}
 2(I_0+I_2)\ge s_3+\frac1{s_3} .
 \label{S:shapebound}
\end{equation}
The left side decreases with $\tau$, since $\frac{d}{d\epsilon}(I_0+I_2)=\frac12\int_0^1\epsilon\,(1-u^2)^2[\epsilon+(1-\epsilon)u^2]^{-3/2}du>0$. At $\tau=20$, that is $\epsilon=\frac1{400}$, Eq.~\eqref{S:shape} gives $2(I_0+I_2)=2+\epsilon-\epsilon^2(\Lambda-1)/(1-\epsilon)<2.0025$ because of $\Lambda>1$. But $s_3+1/s_3>2.0026$ for $s_3\le0.95$. We thus have $\tau<20$, and by Lemma~S5 the ensemble explains all POVMs at the value $s_1$. A rotation of one party by $\pi$ about the third axis gives a model for $-s_1$, and a mixture of both one for $s$. For $\beta<s_3$ POVMs therefore show steering only if projective measurements do. For $\beta=s_3$ replace $s$ by $\lambda s$ with $0<\lambda<1$. The largest value of $c$ on the axis is then below one, and it stays there if $\beta$ is slightly lowered. The models for these states survive the limits $\beta\to s_3$ and $\lambda\to1$.

Let $\mathcal S_{\rm all}$ be the set that decides about steering by all POVMs. We show that it contains with $(0,0,\beta)$ all shorter vectors on the axis. For $\beta\le s_3$ this follows from the same statement for $\mathcal S$ in the proof of Theorem~2(b), because both sets agree there. For $\beta>s_3$ Eq.~\eqref{S:ray}, which holds for all POVMs, shows that $\mathcal S_{\rm all}$ contains the vectors on the axis with lengths between $s_3$ and $\beta$, in particular $s_3$ itself, and then also all shorter ones. The proofs of Theorem~2(a) and~(b) use nothing else. In Theorem~2(a) $\boldsymbol\alpha$ is $\boldsymbol\beta$ shortened by the factor $s_3$, up to the sign. Both parts thus hold for all POVMs if $|s_3|\le0.95$.

Let now $s_3\ge0.95$ and $s_1\ge0.39$. We show that $(0,0,s_3)$ lies in $\mathcal S$. Then $\mathcal S$, and with it $\mathcal S_{\rm all}$, contains all shorter vectors on the axis by the proof of Theorem~2(b), and Eq.~\eqref{S:ray} settles the longer ones as before. For $\beta=s_3$ and $r=\frac23$ Eq.~\eqref{S:scale} gives
\[
 \bigl(1+\tfrac23s_3^2\bigr)\,c=2\int_0^1\sqrt{z^2u^2+c_\perp^2(1-u^2)}\,du=z+\frac{c_\perp^2}z\,\frac{\operatorname{artanh}k}k,\qquad z=\tfrac53s_3,\quad c_\perp^2=\tfrac59s_1^2(1-s_3^2),\quad k^2=1-\frac{c_\perp^2}{z^2} .
\]
Because of $1+\frac23s_3^2-z=(1-s_3)(1-\frac23s_3)$ the condition $c>1$ is equivalent to
\[
 s_1^2\,\frac{1+s_3}{s_3\,(3-2s_3)}\,\frac{\operatorname{artanh}k}k>1 .
\]
Since $c$ increases with $s_1$, it suffices to consider $s_1=0.39$. For $s_3\ge0.95$ the fraction in the middle increases with $s_3$, and so do $k$ and $\operatorname{artanh}k/k$. At $s_3=0.95$ the left side exceeds $1.0096$. Hence $c>1$. \hfill$\square$

For states with one coherence Eq.~\eqref{S:axialthreshold} gives all thresholds of projective measurements in the ellipsoid \eqref{S:ellipsoid} in closed form, with $\tau$ as a parameter and with $s_1$ and $s_3$ in place of $|s_1|=|s_2|$ and $|s_3|$. It solves the condition for the maximum of $c$, which Eqs.~(S207)--(S210) of Ref.~\cite{ens} leave as an integral. Only solutions with $0\le\beta\le s_3<1$, $|r|<1$ and $2s_1\le1+s_3$ count. Otherwise the filter vector lies outside the ellipsoid, or $\chi$ is not a state for any choice of the signs. Each of these solutions is a threshold: Because of $\bar P=\Phi$ there is a model for all projective measurements, by mixing with the one for $-s_1$ also for all smaller $s_1$, whereas $c(\mathbf r)=1$ grows with $s_1$, so that every larger $s_1$ enables steering. For $s_3\le0.95$ the thresholds are also those of all POVMs.

\emph{Noise on a Bell pair.---}Let one qubit of a Bell pair suffer any sequence of amplitude damping at any temperature, depolarization, and dephasing, where damping and dephasing refer to the same energy basis. One of the three conditions of Corollary~S1 then holds if dephasing is the only noise or if it leaves at least $42\%$ of the coherence amplitude. If a diagonal element vanishes, as in the first case, nothing remains to be shown. Otherwise let $d$, $p$ and $\eta$ in $[0,1]$ be the products of the factors by which the steps of damping reduce the deviations of the populations from equilibrium, those of depolarization the Bloch vector, and those of dephasing the coherence amplitude. The sequence multiplies the third Bloch component by $k=pd$ and shifts it by a number $u$, and it multiplies the two others by $\eta p\sqrt d$. A step of damping with the factor $d_i$ shifts by at most $1-d_i$, and later steps multiply this shift by their factors, so that $|u|\le1-d$. With $h=\frac12\{[(1+k)^2-u^2]^{1/2}+[(1-k)^2-u^2]^{1/2}\}>0$ Eq.~\eqref{S:coherence} gives $|s_3|=k/h^2$ and $|s_1|=\eta p\sqrt d/h$. Since $h$ never increases with $k$ or $|u|$, it is at least $\sqrt d$, its value for $k=d$ and $|u|=1-d$. Hence $|s_1|\ge\eta\,|s_3|$, and $0.42\times0.95>0.39$.

\textbf{Corollary S2 (Werner states).} \emph{Let the parties apply invertible filters to a Werner state. One-way steering with the resulting state, by projective measurements or by all POVMs, can only point to the qubit whose local state is purer. For $w>\frac12$ both parties can steer without a filter, but}
\begin{equation}
 \text{\emph{for Werner states with $w\le\tfrac12$ neither party can steer by any POVMs behind any filter.}}
 \label{S:wernerhalf}
\end{equation}

\emph{Proof.} For $w>\frac12$ the mean length $\bar s=w$ exceeds $\frac12$, and by the proof of Theorem~2(c) both parties can steer without a filter. For $w=1$ no filter changes this. Let $w<1$. Every axis is a principal one, and we may take $s_1=s_2=s_3=w$. Whether a party can steer then depends only on the length of its own filter vector. The purities of the two local states also depend on the angle between the two vectors, but by Eq.~\eqref{S:localpurity} the party with the longer vector always has the purer local state. For the first statement it suffices, as in the proof of Theorem~2(b), that $\mathcal S$ and $\mathcal S_{\rm all}$ contain with a vector all shorter ones. This was shown for $\mathcal S$ in that proof and for $\mathcal S_{\rm all}$ in the proof of Corollary~S1. For $w\le\frac12$ the set $\mathcal S$ is empty by Theorem~2(c). Then $\mathcal S_{\rm all}$ contains no vector with $\beta\le w$ and by Eq.~\eqref{S:ray} also no longer one. \hfill$\square$

By Eq.~\eqref{S:wernerhalf} Werner states with $w\le\frac12$ also have local hidden-variable models for all POVMs of both parties behind all filters.

\emph{Werner states without a computer.---}Equation~\eqref{S:wernerhalf} also has a proof by hand. By mixing with white noise it suffices to consider $w=\frac12$. The untrusted party filters with the vector $(0,0,\beta)$, $\beta=\tanh\theta\ge0$. We use Eq.~\eqref{S:axialstate} for $s_1=s_3=\frac12$ and look for hidden states with a sum $\Omega\le\Phi$ that prepare $w_i[\Omega+Y(\mathbf m_i)]$ for every POVM. The rest $\Phi-\Omega$ then answers at random.

For $0\le\beta\le\frac13$ put $r=\frac14\beta$, so that $c_\perp=\frac12[(1-\beta^2)(1-\frac1{16}\beta^2)]^{1/2}$. One part of the hidden states has the sum $(2c_\perp,0,0,\frac34\beta)$ and prepares the operators that belong to $C=c_\perp\id$ and $\mathbf d=\frac98\beta\,\mathbf e_3$. For projective measurements the ensemble \eqref{S:pool} does this, since its sum is $(2c_\perp,\frac23\mathbf d)$. For all POVMs Theorem~S24 of Ref.~\cite{ens} provides such hidden states if $|\mathbf d|\le\frac45c_\perp$. This holds for $\beta\le\frac13$, because $|\mathbf d|^2/c_\perp^2$ increases with $\beta$ and equals $\frac{729}{1144}<\frac{16}{25}$ at $\beta=\frac13$. The theorem refers to a maximally mixed trusted state and to the vector $\mathbf r$ that then maximizes $c(\mathbf r)$ in Eq.~\eqref{S:scale}. Here the sum $(2c_\perp,\frac23\mathbf d)$ of the hidden states is proportional to $(1,\mathbf r)$ with $\mathbf r=\mathbf d/(3c_\perp)$. A filter of the trusted party that boosts with the velocity $-\mathbf r$ makes it proportional to $\id$ and thus leads to the case of the theorem. That the opposite boost restores the sum $(1,\mathbf r)$ is the condition that $c$ is stationary at $\mathbf r$, and by Theorem~S21 of the same reference it has only one solution. The filter is undone afterwards. The other part consists of $\ket0$ and $\ket1$ with equal weights and the total weight $\frac12+\frac14\beta^2-c_\perp$. They answer $i$ with the probabilities $w_i(1+m_{i3})$ and $w_i(1-m_{i3})$. Both parts together prepare the vectors $Y(\mathbf m_i)$ of Eq.~\eqref{S:axialstate} and have the sum $\Omega=(\frac12+\frac14\beta^2+c_\perp,0,0,\frac34\beta)$. It does not exceed $\Phi=(1+\frac18\beta^2,0,0,\frac34\beta)$, because $(1-\frac14\beta^2)^2\ge(1-\beta^2)(1-\frac1{16}\beta^2)$. At $\beta=\frac13$ it is below $0.988\,\Phi$.

For $\beta=\frac12$ put $r=\frac5{19}$. Then $C=\frac{12}{19}\diag(\frac{\sqrt7}4,\frac{\sqrt7}4,1)$ and $\mathbf d=\frac{12}{19}\,\mathbf e_3$. By Eq.~\eqref{S:shape} the ensemble \eqref{S:pool} has the sum $\bar P=\frac{12}{19}\bigl(1+u,0,0,\frac{16}9(1-u)\bigr)$ with $u=\frac7{24}\ln7$, which is below $0.935\,\Phi$ with $\Phi=\frac1{76}(81,0,0,39)$. By Lemma~S3 it prepares $w_i[\Omega+Y(\mathbf m_i)]$ with $\Omega=\bar P/0.95<0.985\,\Phi$ if all weights are divided by $0.95$.

The facts~(2) and~(3) of Sec.~IV hold here with $\sigma_i$ in place of $J_i$ and $w$ in place of $v$. The filters with $\beta=\frac13$ and $\beta=\frac12$ differ by $\Delta=\frac12\ln\frac32$ in $\theta$, and $1/\cosh\frac\Delta2>0.994$. By fact~(2) their models cover all filters in between, and by fact~(3) the one for $\beta=\frac12=w$ covers all stronger filters. \hfill$\square$

\textbf{Corollary S3 (No filter helps).} \emph{Let $\rho$ be a two-qubit state of the form \eqref{S:normal} with $\bar s\le0.467$. Then neither party can steer by any POVMs behind any filter.}

\emph{Proof.} We mix operators $\chi$ that are not states. For $|s_i|<1$ the operator \eqref{S:normal} is positive on all product vectors, even if it has a negative eigenvalue. Every effect of one party, also behind a filter, then leaves a positive operator to the other one. The set $\mathcal S$ is thus defined, and all statements that we use hold for these operators as well, because their proofs need only $|s_i|<1$ and the positivity of what is left to the trusted party. In the limit after Eq.~\eqref{S:contactform} strict positivity on product vectors, which small changes preserve, takes the place of full rank.

(1) If one of the numbers $s_i$ vanishes, Theorem~2(c) holds for all POVMs. Let $s_3=0$. By Eq.~\eqref{S:left} the component of an effect along the third axis then has no influence on the trusted party. Let a POVM $M_i$ follow a filter $F$ with the vector $\boldsymbol\beta$, and drop this component from the operators $F^\dagger M_iF$. The remaining operators are positive and lie in the span of $\id$, $\sigma_1$ and $\sigma_2$. So does their sum $G$, whose vector is the projection of $\boldsymbol\beta$ onto the plane of the first two axes. They thus belong to a POVM in this plane that follows the filter $G^{1/2}$, and Sec.~II applies. For $s_3=0$ the number $2\bar s$ is a quarter of the circumference of the ellipse with the semiaxes $|s_1|$ and $|s_2|$.

(2) The points $(s_1,s_2,s_3)$ for which $\mathcal S_{\rm all}$ is empty form a convex set. If a filter acts on the untrusted side of a mixture of two operators $\chi$, the mixture of the two filtered operators results, and models can be mixed. The set does not change under permutations and changes of sign.

(3) By~(1) and Eq.~\eqref{S:wernerhalf} this convex set contains all points with $\bar s\le\frac12$ and one vanishing $s_i$, and the points $(\pm\frac12,\pm\frac12,\pm\frac12)$. Let $\mathbf p_k=a_k(1,\frac k3,0)$ with $a_k=0.999$, $0.8978$, $0.7562$ and $0.6365$ for $k=0,\dots,3$ be points of the first kind, let $\mathbf p_1'$ be $\mathbf p_1$ with the last two components exchanged, and let $\mathbf h=(\frac12,\frac12,\frac12)$. The four triangles
\[
 \mathbf p_0\mathbf p_1\mathbf p_1',\qquad\mathbf h\,\mathbf p_1\mathbf p_1',\qquad\mathbf h\,\mathbf p_1\mathbf p_2,\qquad\mathbf h\,\mathbf p_2\mathbf p_3
\]
form, together with their images under the symmetries, a closed surface around the origin. Indeed, in the coordinates $s_2/s_1$ and $s_3/s_1$ they and the images of the last two under exchange of these coordinates tile the unit square. All points of the surface belong to the convex set. As a function of the point $\mathbf s=(s_1,s_2,s_3)$ the mean length $\bar s$ is convex and homogeneous. For every point $\mathbf q$ with positive components it therefore obeys $\bar s(\mathbf s)\ge\mathbf s\cdot\nabla\bar s(\mathbf q)$ with
\[
 \frac{\partial\bar s}{\partial s_j}(\mathbf q)=\frac{q_j}2\int_0^\infty\frac{du}{(1+q_j^2u^2)\prod_k(1+q_k^2u^2)^{1/2}} .
\]
On a triangle the right side of the inequality is smallest at a corner. With $\mathbf q=(1,0.08,0.08)$, $(1,0.3731,0.3731)$, $(1,0.655,0.329)$ and $(1,0.886,0.37)$ the four triangles have $\bar s>0.475$, $0.4673$, $0.4689$ and $0.4758$. The script \texttt{constant\_0467.py} proves these bounds and $\bar s(\mathbf p_k)\le\frac12$ with Riemann sums in integers. The segment from the origin to a point with $\bar s\le0.467$ thus does not reach the surface, and the point belongs to the convex set. \hfill$\square$

\section*{IV. Theorem 3: reversal and intrinsic direction}\label{S:proofreversal}
\emph{A duality.---}Let Alice hold a qubit and Bob $n$ levels. If she measures along the unit vector $\mathbf m$, her two outcomes leave him with $\frac12[\rho_B\pm Y(\mathbf m)]$, where $Y(\mathbf e)=\Tr_A[(\mathbf e\cdot\boldsymbol\sigma\otimes\id)\rho]$.

\textbf{Proposition S5 (Duality).} \emph{Let Alice hold a qubit and Bob a system of any finite dimension. Exactly one of the following two conditions is fulfilled.}

\emph{(i) There are Hermitian operators $X(\mathbf e)$ on Bob's space, measurable in the unit vector $\mathbf e$, with $X(\mathbf e)\ge\pm Y(\mathbf e)$ for all $\mathbf e$ and $2\,\overline{X(\mathbf e)}\le\rho_B$.}

\emph{(ii) There is an operator $K>0$ on Bob's space with $2\,\overline{\|K^{1/2}Y(\mathbf e)K^{1/2}\|_1}>\Tr(K\rho_B)$.}

\emph{If (i) is fulfilled, Alice cannot steer by projective measurements. If (ii) is fulfilled, Bob can steer behind the filter $K^{1/2}$ by projective measurements with two outcomes.}

\emph{Proof.} Let (i) hold. The hidden states are the positive operators $X(\mathbf e)+Y(\mathbf e)$ and $X(\mathbf e)-Y(\mathbf e)$ with uniformly distributed $\mathbf e$. For the measurement along $\mathbf m$ the first ones report the sign of $\mathbf m\cdot\mathbf e$ and the second ones the opposite sign. The two outcomes then differ by $2\,\overline{\operatorname{sgn}(\mathbf m\cdot\mathbf e)\,Y(\mathbf e)}=Y(\mathbf m)$, because $Y$ is linear and $\overline{\operatorname{sgn}(\mathbf m\cdot\mathbf e)\,\mathbf e}=\frac12\mathbf m$. The positive operator $\rho_B-2\,\overline{X(\mathbf e)}$ answers at random, and the sum of the outcomes is $\rho_B$.

Let (ii) hold. Behind the filter Bob measures the sign $B(\mathbf e)$ of $K^{1/2}Y(\mathbf e)K^{1/2}$, with the value one on its kernel, whenever Alice measures $\mathbf e\cdot\boldsymbol\sigma$. The mean correlation is
\begin{equation}
 \overline{\langle\mathbf e\cdot\boldsymbol\sigma\otimes B(\mathbf e)\rangle}=\frac{\overline{\|K^{1/2}Y(\mathbf e)K^{1/2}\|_1}}{\Tr(K\rho_B)}>\frac12 .
 \label{S:correlation}
\end{equation}
A hidden state of Alice with the Bloch vector $\mathbf n$ contributes at most $\overline{|\mathbf n\cdot\mathbf e|}=\frac12|\mathbf n|\le\frac12$. Hence Bob can steer. Finitely many directions suffice, because finite averages approximate both sides uniformly.

The conditions exclude each other. If $X'\ge\pm Y'$, then $\Tr X'\ge\|Y'\|_1$, as one sees in an eigenbasis of $Y'$. With (i) this gives $2\,\overline{\|K^{1/2}YK^{1/2}\|_1}\le2\,\overline{\Tr(KX)}\le\Tr(K\rho_B)$ for every $K\ge0$. Suppose now that (i) does not hold. Let $\mathcal C$ be the convex set of all operators $2\,\overline{X(\mathbf e)}+G$ with $X(\mathbf e)\ge\pm Y(\mathbf e)$ and $G\ge0$. All of them are positive, because $X(\mathbf e)\ge0$. The set is closed. Indeed for a convergent sequence the positive operator measures $X_n(\mathbf e)\,d\mathbf e$ and the operators $G_n$ are bounded, so that both converge along a subsequence, the measures weakly. The density of the limit obeys the same inequalities for almost all $\mathbf e$, and for the others it can be replaced by $|Y(\mathbf e)|$. Its singular part is positive, and twice this part can be added to $G$. A hyperplane thus separates $\rho_B$ from $\mathcal C$. There is a Hermitian $K$ with $\Tr(K\rho_B)<\inf_{X\in\mathcal C}\Tr(KX)$. Since $G$ is arbitrary, $K\ge0$. A small multiple of $\id$ can be added to $K$, because all elements of $\mathcal C$ are positive. With $X(\mathbf e)=K^{-1/2}|K^{1/2}Y(\mathbf e)K^{1/2}|K^{-1/2}$ the inequality becomes (ii). \hfill$\square$

The proposition does not say that Bob cannot steer if~(i) is fulfilled. For the state $\rho_v$ below, for instance, (i) holds for $v\le\frac34$, although Bob can steer for $v>\frac23$ (Lemma~S7).

\emph{Proof of Theorem 3(a).---}If Alice can steer by projective measurements, (i) is impossible, and (ii) provides Bob's filter $K^{1/2}$. Suppose that only she could steer before. Then every impossible coincidence has a classical explanation, because by Theorem~1 Bob could otherwise steer as well, even by projective measurements. Invertible filters do not change this. By Theorem~1 an invertible filter of Alice thus switches off her steering for all POVMs, and it does not affect the steering by Bob. The direction is then reversed. \hfill$\square$

Invertible filters of Alice do not affect Bob's steering. His filter therefore also exists if she can steer by projective measurements only behind some filter. It also exists if she can steer by POVMs with the effects $w_i(\id+0.81\,\mathbf m_i\cdot\boldsymbol\sigma)$, $|\mathbf m_i|\le1$, because they are mixtures of projective measurements with relabeled outcomes \cite{oszmaniec}. Whether it exists if she can steer only by other POVMs is open.

\emph{States with which a party can never steer.---}Let both parties have any finite dimensions $m,n\ge2$, and let $\mathcal V$ be the set of all states with which Alice cannot steer by any POVMs behind any filter.

\textbf{Lemma S6 (States with which Alice can never steer).} \emph{(a) The set $\mathcal V$ is convex. (b) It contains all separable states. If $\rho$ lies in $\mathcal V$ and $0<\nu<1$, then $(1-\nu)\rho+\nu\id/(mn)$ is an interior point of $\mathcal V$. (c) The set is closed under LOCC on single pairs: If such a protocol acts on a state in $\mathcal V$ before the settings are chosen, its output lies in the set $\mathcal V$ of the output dimensions, also if only the runs with certain records are kept, whose total probability is not zero. (d) No state in $\mathcal V$ violates a Bell inequality, not even after LOCC on single pairs. Parts~(a) to~(c) also hold if Alice is restricted to POVMs with at most a given number of outcomes.}

\emph{Proof.} (a) If two states are mixed, Bob's conditional states behind every filter, without normalization, are mixed with the same weights, and so are the hidden states of the two models.

(b) Separable states have an LHS model behind every filter. The set $\mathcal V$ thus contains a ball around the maximally mixed state. Since it is convex, the second statement follows.

(c) A filter that Alice applies to the output can be regarded as the last step of the protocol. It therefore suffices to show that she cannot steer with the output itself. Let the runs with certain records be kept. Refine the records until each of them belongs to one product operator $A\otimes B$, which may lead to spaces of other dimensions and contains the local ancillas and their measurement. Let $E_i$ be the effects of a later measurement of Alice, put $G=A^\dagger A$, and let $A=UG^{1/2}$ be the polar decomposition. Then $A^\dagger E_iA=G^{1/2}E_i'G^{1/2}$ with $E_i'=U^\dagger E_iU$. The $E_i'$ are the effects of a measurement with the same number of outcomes on her original levels if the projector on the kernel of $G$ is added to one of them. She thus does nothing that the filter $G^{1/2}$ and a measurement on the original levels could not do. If $G$ is singular, replace it by $G+\epsilon\id$. The filtered states have LHS models for all $\epsilon>0$ and therefore also in the limit, unless the record never occurs. The operator $B$ of the trusted party acts on the hidden states and preserves every model. The output of the protocol is a mixture of such states, with or without the record as a classical label, and lies in $\mathcal V$. In particular a state in $\mathcal V$ remains there if both systems are embedded in larger ones. The number of rounds does not matter, and only the product form of the refined records was used. The statement therefore holds for all separable operations, which include the limits of LOCC protocols \cite{locc}.

(d) An LHS model for all POVMs of Alice is also a local hidden-variable model for all POVMs of both parties, because the hidden states of Bob fix the probabilities of his results. With~(c) this proves the statement. \hfill$\square$

\emph{LOCC and filters compared.---}To enable a party, LOCC on single pairs is not more powerful than one filter. To switch steering off, it is more powerful than invertible filters.

\textbf{Corollary S4 (LOCC on single pairs).} \emph{(a) If some LOCC protocol on single pairs enables Alice to steer, even if only for some records, an invertible filter of Alice alone enables her as well. (b) Every state with which Alice can steer can be turned by LOCC on single pairs, and with certainty, into a state with which only she can steer. Every two-way steerable state can thus be made one-way in either direction.}

\emph{Proof.} (a) By Lemma~S6(c) the state does not lie in $\mathcal V$. Alice can thus steer behind some filter and, because steering is an open property, also behind an invertible one close to it.

(b) Common random numbers allow the parties to replace both systems by random levels with a small probability $\nu$. This adds white noise of the weight $\nu$. For small $\nu$ Alice can still steer, because steering is an open property. The new state has full rank, so that it has no impossible coincidence. By Theorem~1 an invertible filter of Bob removes his steering for all POVMs, and it does not affect hers. If the filter fails, the parties can prepare a product state instead. The output then consists of the pair and the record of success or failure, and the protocol always succeeds. With this output Bob still cannot steer, because models can be mixed and can contain the record. Alice still can, because a projection of Bob on the record of success cannot create her steering. For the last statement exchange the parties. \hfill$\square$

Part~(b) also follows from earlier results on noise and loss \cite{unlimited,critical}.

\emph{The rows of Fig.~1.---}The steering by each party depends on the state up to filters and on the filter of this party only. By Theorem~1 a party that can steer behind every invertible filter needs an unexplained impossible coincidence, and then the other party can do so as well (first row). Otherwise each party can steer behind some filters or behind none. This gives the other four rows, and in every row the parties can produce exactly the patterns that are shown. For measurements with two outcomes `only Alice' requires $m\ge3$ and `only Bob' requires $n\ge3$ by Theorem~3(a). By Theorem~3(b) these rows then exist, also for general measurements. The other rows exist in all dimensions. For the first one mix the state $(\ket{12}-\ket{21})/\sqrt2$ with a little of a product state in which neither party finds the level 1 and which has full rank on all other levels. The local states then have full rank, and $\ket{11}$ remains an impossible coincidence without explanation. For the second row take a pure entangled state with a little white noise. For the last one add a little white noise to a Werner state of the first two levels of both systems with $\frac13<w\le\frac12$. By Eq.~\eqref{S:wernerhalf} and Lemma~S6(a) and~(b) this row is realized for all POVMs.

In the shaded rows the direction is intrinsic, because by Lemma~S6(c) LOCC on single pairs enables no party that filters do not enable.

\emph{A qubit and a spin 1.---}Let $J_1,J_2,J_3$ be the spin matrices of a spin 1 and
\begin{equation}
 \rho_v=\tfrac16\Bigl(\id-v\sum_i\sigma_i\otimes J_i\Bigr),\qquad 0\le v\le1 .
 \label{S:spinone}
\end{equation}
The sum has the eigenvalues $1$ (fourfold) and $-2$ (twofold), so that $\rho_v\ge0$. Both local states are maximally mixed. The partial transposition of Alice's qubit reverses the sign of the sum up to a local unitary. The state is thus entangled if and only if $v>\frac12$ \cite{schliemann}. The optimal symmetric cloning machine maps the state $\varphi$ of a qubit to $\frac23P_s(\varphi\otimes\id)P_s$ on two qubits, where $P_s$ projects on their symmetric subspace \cite{gisinmassar}. This subspace is a spin 1 with $P_s(\sigma_i\otimes\id)P_s=J_i$, and the machine maps the second qubit of a singlet to the state $\rho_1$. White noise lowers $v$. The channel that leads from the singlet to $\rho_v$ produces copies of the mean fidelity $\frac12+\frac v3$. The fidelity $0.82$ of Ref.~\cite{fasel} thus corresponds to $v\simeq0.96$.

\textbf{Lemma S7 (The noisy cloner).} \emph{Let the parties hold the state \eqref{S:spinone}. (a) Without a filter Bob can steer by measurements with two outcomes if and only if $v>\frac23$. (b) Without a filter Alice can steer by projective measurements if and only if $v>\frac34$. For $v\ge0.7059$ she can steer by them behind a suitable invertible filter. (c) Behind no filter can she steer by projective measurements if $v\le0.702$, or by any POVMs if $v\le0.69$.}

The direction is thus intrinsic for $\frac23<v\le0.69$ and, if Alice is restricted to measurements with two outcomes, for $\frac23<v\le0.702$. On a qubit such measurements are mixtures of projective ones by~(F2), and by Lemma~S6(c) LOCC does not help them. Projective measurements on larger systems, to which LOCC may lead, are not covered for $v>0.69$, because they can act on the qubit like POVMs with more outcomes.

\emph{Proof of (a).---}Bob tests whether $\mathbf m\cdot\mathbf J$ has the value $-1$. This happens with probability $\frac13$ and leaves Alice with the Bloch vector $v\mathbf m$. In an LHS model let a hidden state with the Bloch vector $\mathbf n$ report this outcome with the probability $p(\mathbf m)$. The mean over all directions $\mathbf m$ of $p(\mathbf m)(\mathbf n\cdot\mathbf m-\frac13)$ is at most that of $[\mathbf n\cdot\mathbf m-\frac13]_+$. For $|\mathbf n|>\frac13$ this is $(|\mathbf n|-\frac13)^2/(4|\mathbf n|)\le\frac19$, and for shorter vectors it vanishes. The state gives $\frac13(v-\frac13)$, and this is more than $\frac19$ for $v>\frac23$.

This threshold is exact for all measurements of Bob with two outcomes. An effect $E$ with $\Tr E=3p$ leaves Alice with $\frac12(p\,\id+\mathbf r\cdot\boldsymbol\sigma)$, where $|\mathbf r|\le v\min\{p,\frac13,1-p\}$. For $v\le\frac23$ this is at most $p(1-p)$. Hidden states with uniformly distributed Bloch vectors can supply it. Those in a cap with the share $p$ of the sphere contribute a vector of the length $p(1-p)$, and a mixture of this response with the constant response $p$ gives every shorter vector.

\emph{A test with ten directions.---}The next test uses all three results of spin measurements, not only the answer to a yes-or-no question. In every round one of the ten axes $\pm\mathbf m_k$ through the vertices of a dodecahedron is drawn uniformly. Bob measures $\mathbf m\cdot\mathbf J$ for this axis, and Alice measures $\mathbf m\cdot\boldsymbol\sigma$. With his result $i\in\{-1,0,1\}$ and her result $j=\pm1$ the score $G=-ij-\kappa|i|$ has the mean $\frac23(v-\kappa)$. In an LHS model we may assume that every hidden state fixes Bob's answers $\epsilon_k\in\{-1,0,1\}$ for all ten axes. If its Bloch vector is $\mathbf n$, its mean score is $-\frac1{10}\bigl(\mathbf n\cdot\sum_k\epsilon_k\mathbf m_k+\kappa\sum_k|\epsilon_k|\bigr)$. LHS models thus reach at most the largest of the numbers $\frac1{10}(M_s-s\kappa)$, where $M_s$ is the largest length of $\sum_k\epsilon_k\mathbf m_k$ for strings with $s$ nonzero $\epsilon_k$. An enumeration of all $3^{10}$ strings gives $3M_5^2=25+10\sqrt5$ and $3M_7^2=33+14\sqrt5$. For $\kappa=\kappa_*=\frac12(M_7-M_5)\simeq0.3282604$ the number $M_s-s\kappa_*$ has the same value for $s=5$ and $s=7$ and is smaller by more than $0.02$ for all other $s$. The test thus shows steering for all $v>v_{10}$ with
\[
 v_{10}=\kappa_*+\tfrac3{20}(M_5-5\kappa_*)=\tfrac1{40}(M_5+5M_7)\simeq0.67806 .
\]
No other test with these ten settings does better, because at $v_{10}$ they have an LHS model. Its hidden states belong to the $12$ strings with $s=5$ and the $60$ strings with $s=7$ that reach $M_s$. Each has the weight $\frac1{72}$, the Bloch vector $-\sum_k\epsilon_k\mathbf m_k/M_s$ and the answers $\epsilon_k$.

For a statistical test we fix the numbers $\kappa_0=0.32826$ and $G_0=0.2332$. With $\kappa=\kappa_0$ the mean score of LHS models does not exceed $G_0$. The null hypothesis allows for memory: Whatever happened in the earlier rounds, the present round has an LHS model, whose ensemble and responses may depend on the past. Its axis is drawn independently of the past and of the hidden state, and Bob reports his result before he can learn that of Alice. All rounds count, also those with $i=0$. Multiply the factors $1+\frac1{80}(G-G_0)$ of successive rounds, and claim steering as soon as the product reaches $20$, but stop after $102\,000$ rounds at the latest. Under the null hypothesis the mean of each factor, given the past, is at most one. The product is then a nonnegative supermartingale, and by Ville's inequality it ever reaches $20$ with a probability of at most $5\%$.

Let now the pairs be independent and in the state $\rho_{0.69}$. The scores $1-\kappa_0$, $-1-\kappa_0$ and $0$ have the probabilities $\frac{169}{300}$, $\frac{31}{300}$ and $\frac13$. Consider the product of all $102\,000$ factors, even if the test has already made its claim. It depends only on how often each score occurs, and the sum over the trinomial distribution of these numbers shows that it is below $20$ with a probability below $4.8\%$. It is always below $20$ if the test makes no claim. The test thus finds the steering with a probability above $95.2\%$. By Wald's identity it uses on average fewer than $43\,100$ pairs, because the mean logarithm of a factor exceeds $6.970\times10^{-5}$ and the product ends below $20.11$. The script \texttt{few\_settings.py} checks all these statements in exact arithmetic. The test shows only that Bob can steer, not that Alice cannot.

\emph{Proof of (b): without a filter.---}Here $Y(\mathbf e)=-\frac v3\,\mathbf e\cdot\mathbf J$, and $|\mathbf e\cdot\mathbf J|=(\mathbf e\cdot\mathbf J)^2$ has the average $\frac23\id$. With $X=|Y|$ condition~(i) of Proposition~S5 is fulfilled for $v\le\frac34$. For $v>\frac34$ she can steer. With the observables $\mathbf e\cdot\mathbf J$ of Bob the state gives a mean correlation of modulus $\frac v3\Tr(\mathbf e\cdot\mathbf J)^2=\frac{2v}3$, and hidden states of Bob give at most $\frac12$.

At $v=\frac34$ itself all projective measurements of Alice have a common model, but one additional POVM with three outcomes rules it out \cite{twoconstructive} (script \texttt{three\_outcomes\_spin.py}). Alice's POVMs can thus be stronger than her projective measurements, and part~(c) treats them separately.

\emph{Proof of (b): behind a filter.---}Let $v<1$. If Bob projects on his levels with $J_3=1$ and $J_3=0$, two qubits are left. With $u=\sqrt{1-v^2}$ their normal form \eqref{S:normal} has $|s_3|=v/(1+u)$ and $|s_1|=|s_2|=v/\sqrt{1+u}$. Alice's filter $\diag(1,t_A)$ with $t_A=[(1-v)/(1+v)]^{1/4}$ and Bob's filter $\diag(1,\sqrt u)$ lead to it. By Theorem~2(c) she can steer these two qubits, and thus also the spin, if
\begin{equation}
 v\,\Bigl[\frac1{1+u}+\frac{\arctan\sqrt u}{\sqrt u}\Bigr]>1 .
 \label{S:spinthreshold}
\end{equation}
The left side increases with $v$, because $\arctan\sqrt u/\sqrt u$ and $1/(1+u)$ decrease with $u$. It equals one at $v\simeq0.705896$, where $t_A\simeq0.644$, and the condition holds for all $v\ge0.70590$. For $v>\frac34$ she needs no filter. The curve in Fig.~2(b) of the Letter was found numerically. The script \texttt{alice\_threshold.py} optimizes a linear steering test of Alice for each of her filters by cutting planes. The smallest threshold is $0.706$, with an uncertainty of about $0.001$. It is proved only that it lies between $0.702$ [part~(c)] and $0.70590$.

\emph{Proof of (c): from all filters to finitely many.---}Behind Alice's filter $\diag(e^{-\theta},1)$ with $\theta\ge0$, up to a common factor, Bob holds $\Phi_\theta=\cosh\theta+v\sinh\theta\,J_3$, and an effect $w(\id-\mathbf m\cdot\boldsymbol\sigma)$ of Alice with $|\mathbf m|\le1$ leaves him with $w[\Phi_\theta+Y_\theta(\mathbf m)]$, where
\begin{equation}
 Y_\theta(\mathbf m)=m_3(\sinh\theta+v\cosh\theta\,J_3)+v(m_1J_1+m_2J_2) .
 \label{S:boosted}
\end{equation}
Let $c(\theta)$ be a number for which some ensemble of hidden states with the sum $\Omega\le c(\theta)\Phi_\theta$ prepares the operators $w_i[\Omega+Y_\theta(\mathbf m_i)]$ for every POVM, or for every projective measurement if only these are considered. If $c(\theta)\le1$, Alice cannot steer, because $\Phi_\theta-\Omega\ge0$ can answer $i$ with the probability $w_i$. The three facts of the End Matter extend such models to all filters. We add the inequalities that they need.

(1) \emph{Smaller $v$.} For $v'<v$ the state $\rho_{v'}$ is a mixture of $\rho_v$ and $\id/6$, so that a model for $\rho_v$ gives one for $\rho_{v'}$.

(2) \emph{Filters in between.} Let $\theta_1<\theta<\theta_2$ and $\Delta=\theta_2-\theta_1$. If $c(\theta_1)$ and $c(\theta_2)$ are at most $1/\cosh\frac\Delta2$, Alice cannot steer at $\theta$. In Eq.~(12) of the End Matter $W=\cosh(\theta-\frac{\theta_1+\theta_2}2)/\cosh\frac\Delta2$ lies between $1/\cosh\frac\Delta2$ and one. The weights $w_i$ and the vectors $\mathbf f_i$ describe another POVM, because $|\mathbf f_i|\le1$ and $\sum_iw_i\mathbf f_i=0$. If the $\mathbf m_i$ belong to a projective measurement, it is a mixture of a projective measurement and a random answer. The models for $\theta_1$ and $\theta_2$ explain it in either case. With the weights $W_j/W$ their hidden states add up to at most $\sum_j(W_j/W)\,c(\theta_j)\Phi_{\theta_j}\le\Phi_\theta$.

(3) \emph{Strong filters.} If $\tanh\theta_0\ge v$ and $c(\theta_0)\le1$, Alice cannot steer at any $\theta>\theta_0$. This follows from Proposition~S1, because $\Phi_\theta\ge\Phi_{\theta_0}$ means $\tanh\frac{\theta+\theta_0}2\ge v$.

\emph{Proof of (c): all POVMs.---}We show for $v=0.69$ that Alice cannot steer by any POVMs behind any filter. We use the four filters with
\[
 \tanh\tfrac\theta2=0,\quad\tfrac{141}{1000},\quad\tfrac{276}{1000},\quad\tfrac{401}{1000} .
\]
For neighbors $\tanh\frac\Delta2$ is at most $0.141$, so that $1/\cosh\frac\Delta2>0.99$. The last filter has $\tanh\theta\simeq0.6909>v$. It therefore suffices to find ensembles with $c(\theta)=0.99$ for these four filters. The trusted filter $\diag(1,\sqrt2,1)$ of Bob removes the square roots from the matrices $J_i$. After multiplication by $\cosh^{-2}\frac\theta2$ the matrix elements of $\Phi_\theta$, and for every rational vector $\mathbf m$ also those of $Y_\theta(\mathbf m)$, then have rational real and imaginary parts. The rest of the proof uses only such vectors and is a finite computation with integers.

(4) \emph{Finitely many directions.} Let $\mathbf d_j$ be finitely many vectors whose convex hull contains the unit ball. If $|\mathbf m|\le1$, then $\mathbf m=\sum_jq_j\mathbf d_j$ with $q_j\ge0$ and $\sum_jq_j=1$, and by linearity $\Omega+Y_\theta(\mathbf m)=\sum_jq_j[\Omega+Y_\theta(\mathbf d_j)]$. For a POVM with the coefficients $q_{ij}$ put $\pi_j=\sum_iw_iq_{ij}$. These weights belong to the polytope
\begin{equation}
 \Bigl\{\pi_j\ge0,\ \sum_j\pi_j=1,\ \sum_j\pi_j\mathbf d_j=0\Bigr\} .
 \label{S:polytope}
\end{equation}
Suppose that response probabilities $p_j(\lambda)$ prepare the operators $\pi_j[\Omega+Y_\theta(\mathbf d_j)]$. If $\pi_j=0$, then $p_j$ vanishes for all hidden states of nonzero weight. The probabilities $\sum_jp_j(\lambda)w_iq_{ij}/\pi_j$, where these $j$ are omitted, thus add up to one and prepare $w_i[\Omega+Y_\theta(\mathbf m_i)]$.

(5) \emph{Finitely many POVMs.} If suitable probabilities exist for two elements of the polytope, they exist for their mixtures. Only the extreme points thus matter. They have two, three or four nonzero weights, which belong to opposite directions, to three directions in a plane, or to four directions that span the space, with the origin in the relative interior of the convex hull. We take $250$ vectors $\mathbf d_j$ that are proportional to integer vectors and slightly longer than one, $|\mathbf d_j|\simeq1.011$. The list is invariant under rotations by $90^\circ$ about the third axis and under the reflection of the second axis. Their convex hull has $484$ faces, $472$ triangles and $12$ quadrilaterals. Integer determinants find them among the planes through three of the vectors, and the distance of each face from the origin exceeds one (script \texttt{povm\_exact\_\allowbreak faces.py}). The convex hull therefore contains the unit ball. The numbers of extreme points with two, three and four directions are $1$, $700$ and $20\,235\,518$. Integer determinants find them, so that no numerical tolerance enters. A separate program, \texttt{povm\_exact\_count.c}, confirms the numbers.

(6) \emph{Hidden states.} The ensembles for the four filters consist of $640$, $1440$, $1312$ and $768$ vectors $(x_1+iy_1,\,x_2,\,x_3+iy_3)$ with integer components. Linear programs provided them before they were rounded. We write $H_\lambda=\pr{h_\lambda}$ for these vectors $h_\lambda$, which are not normalized. Up to a common unit their sum $\Omega$ obeys $\Omega\le0.99\,\Phi_\theta$. The ensembles are invariant under $\diag(-i,1,i)$ and under complex conjugation, which on Alice's side are the two symmetries of the directions. This leaves $1$, $182$ and $2\,531\,696$ classes of extreme points with two, three and four directions. One representative of each class is treated.

(7) \emph{Response probabilities.} For an extreme point with the weights $\pi_j$ let the hidden state $\lambda$ answer $j$ with a probability close to
\[
 p_j(\lambda)=\frac{\pi_j\,e^{\Tr(Z_jH_\lambda)/\Tr H_\lambda}}{\sum_i\pi_i\,e^{\Tr(Z_iH_\lambda)/\Tr H_\lambda}}
\]
with Hermitian matrices $Z_j$. Newton's method proposes the $Z_j$ in floating-point numbers. We round the probabilities to multiples of $2^{-50}$ that add up to one. The exact check in step~(8) does not depend on how they were found.

(8) \emph{Exact correction.} Set aside the share $\zeta=10^{-4}$ of every hidden state as a reserve. The other shares prepare $(1-\zeta)\sum_\lambda p_j(\lambda)H_\lambda$. Let
\[
 R_j=\pi_j\bigl[(1-\zeta)\Omega+Y_\theta(\mathbf d_j)\bigr]-(1-\zeta)\sum_\lambda p_j(\lambda)H_\lambda ,\qquad\sum_jR_j=0 .
\]
The reserve has to supply $\zeta\pi_j\Omega+R_j$. Let it answer $j$ with the probability $\pi_j+\Tr(X_jH_\lambda)/\Tr H_\lambda$, which gives $\zeta\pi_j\Omega+\zeta\,\mathcal G(X_j)$ with the positive linear map $\mathcal G(X)=\sum_\lambda\Tr(XH_\lambda)H_\lambda/\Tr H_\lambda$. The choice $X_j=\mathcal G^{-1}(R_j)/\zeta$ is exact. The probabilities add up to one because $\sum_jX_j=0$. Let $\|X\|_2=(\Tr X^2)^{1/2}$, and let $g_0>0$ be a lower bound on the eigenvalues of $\mathcal G$ with respect to the scalar product $\Tr XY$. Then $|\Tr(X_jH_\lambda)|/\Tr H_\lambda\le\|X_j\|_2\le\|R_j\|_2/(\zeta g_0)$, so that the probabilities are nonnegative if $\|R_j\|_2\le\zeta g_0\pi_j$.

The program \texttt{povm\_exact.c} checks this inequality for all classes and all four filters in 128-bit integers. In place of $\|R_j\|_2$ it uses an upper bound, $\frac32$ times the sum of the moduli of nine numbers: the three diagonal elements of $R_j$ and the real and imaginary parts of the three elements above the diagonal. The inequality always holds, and for the four filters this bound reaches at most $17\%$, $15\%$, $15\%$ and $19\%$ of the right side. The program accepts only input for which all integers stay below $2^{126}$. In a complete run that would have detected an overflow the largest one was below $2^{114}$. The script \texttt{povm\_exact.py} checks in fractions that the four filters suffice, that the unit ball lies in the convex hull, that the lists have the stated symmetry, that $\Omega\le0.99\,\Phi_\theta$, and, by an exact decomposition of a $9\times9$ matrix, that $\mathcal G\ge g_0$. Together with (1) to (3) this proves that Alice cannot steer with $\rho_v$ by any POVMs behind any filter if $v\le0.69$. The file \texttt{povm\_exact.json} contains all directions and ensembles.

\emph{Proof of (c): projective measurements up to $v=0.702$.---}If hidden states prepare $\frac12[\Omega+Y_\theta(\mathbf d)]$ for the direction $\mathbf d$, the opposite answers serve the direction $-\mathbf d$. Hence it suffices to explain every $\mathbf d_j$ alone, and step~(5) is not needed. This allows for many more directions and for better ensembles. We use the six filters
\[
 \tanh\tfrac\theta2=0,\quad\tfrac18,\quad\tfrac{39}{200},\quad\tfrac{257}{1000},\quad\tfrac{67}{200},\quad\tfrac{411}{1000}
\]
with ensembles of $1472$ to $1728$ hidden states that have integer components and $c(\theta)\le0.9405$, $0.9874$, $0.9972$, $0.9962$, $0.9818$ and $0.9633$. The values of $1/\cosh\frac\Delta2$ for the five steps between the filters are at least $0.9921$, $0.9974$, $0.9978$, $0.9963$ and $0.9961$. They exceed the values of $c$ on both sides. The last filter has $\tanh\theta\simeq0.7032>v$. The vectors $\mathbf d_j$, again slightly longer than one, form rings with $96$ azimuths at $24$ polar angles per hemisphere, together with the two poles. The convex hull of a ring contains a disc, and the hull of all discs contains the unit ball. This leaves $313$ directions up to symmetry. The response probabilities have the form of step~(7) for two outcomes and are corrected as in step~(8). The script \texttt{intrinsic\_projective.py} checks all these statements with integers and fractions in half a minute.

White noise of the weight $\nu$ multiplies $v$ by $1-\nu$. At $v=0.69$ Bob can thus steer for $\nu<\frac7{207}\simeq3.38\%$ and at $v=0.702$ for $\nu<\frac{53}{1053}\simeq5.03\%$, if he may choose all directions.

\emph{Two pairs.---}The next lemma turns two pairs into two qubits with which only Alice can steer. If both parameters are at most $0.69$, this reverses a direction that is intrinsic for each single pair.

\textbf{Lemma S8 (Two pairs of the noisy cloner).} \emph{There is an LOCC protocol, completed before the settings are chosen, with the following property for all $u$ and $v$ with $\frac23<u,v\le\frac1{\sqrt2}$: It turns two independent pairs in the states $\rho_u$ and $\rho_v$ with certainty into two qubits with which Alice can steer by projective measurements, while Bob cannot steer by any POVMs.}

\emph{Proof.} Let $\ket+$, $\ket0$ and $\ket-$ be Bob's levels with $J_3=1$, $0$ and $-1$, and let $P$ project on the states of his two spins in which exactly one of them is in the level $\ket0$. The state $\rho_v$ does not change if the same rotation acts on its qubit and on its spin. For $j=1,2,3$ let the rotation that takes the axis $j$ to the third one act as $U_j$ on a qubit and as $V_j$ on a spin 1. Bob first applies the measurement with the nine operators $\frac12P(V_j\otimes V_k)$. It is complete, because $\sum_jV_j^\dagger\pr0V_j=\sum_j(\id-J_j^2)=\id$. He tells Alice the result $(j,k)$, and she applies $U_j\otimes U_k$. Every result has the probability $\frac19$ and leaves the same state, which is proportional to $(\id\otimes P)(\rho_u\otimes\rho_v)(\id\otimes P)$.

Now Alice projects her two qubits on the span of $\ket{\uparrow\uparrow}$ and $\ket{\downarrow\downarrow}$ or on that of $\ket{\uparrow\downarrow}$ and $\ket{\downarrow\uparrow}$, and she tells Bob the result. In the second case he exchanges the levels $\ket+$ and $\ket-$ of his second spin. Then he projects on the span of $\ket{+0}$ and $\ket{0-}$ or on that of $\ket{0+}$ and $\ket{-0}$, which together make up the range of $P$. Each party maps its two vectors, in the order given, to the basis states of one qubit. The elements of $\rho_u\otimes\rho_v$ between product states are products of elements of $\rho_u$ and $\rho_v$. They show that all four combinations of results are equally likely, and that Bob's first result leaves the state $\chi+\frac18(v-u)\,\sigma_3\otimes\id$ and his second one $\chi-\frac18(v-u)\,\sigma_3\otimes\id$, whatever Alice has found. Here $\chi$ is the Bell-diagonal state of Eq.~\eqref{S:normal} with $s_1=s_2=uv$ and $s_3=-\frac12(u+v)$. Bob forgets his result, so that $\chi$ remains. Since $|\Sigma\mathbf e|\ge\sum_i|s_i|e_i^2$ for every unit vector $\mathbf e$, the mean length obeys $\bar s\ge\frac16(4uv+u+v)>\frac{14}{27}$. By Theorem~2(c) and its proof both parties can steer with $\chi$.

It remains to switch off Bob's steering. His filter $F=\diag(1,\frac17)$, whose vector has the length $\beta=\frac{24}{25}$, does this for all these $u$ and $v$. Put $x=uv$, $y=\frac7{25}x$ and $z=\frac12(u+v)$. Behind $F$ the effects $w_i(\id+\mathbf m_i\cdot\boldsymbol\sigma)$ of a POVM leave Alice, up to a common factor, with $a_i\id+\mathbf r_i\cdot\boldsymbol\sigma$, where $a_i=w_i(1+\beta m_{i3})$ and $\mathbf r_i=w_i(ym_{i1},ym_{i2},-z(\beta+m_{i3}))$. Since $\beta^2+(\frac7{25})^2=1$, the vector $(\frac7{25}m_{i1},\frac7{25}m_{i2},\beta+m_{i3})$ is at most $1+\beta m_{i3}$ long. With $2x^2+z^2\le1$ this gives $\sum_j|r_{ij}|\le a_i$. It also gives $\sum_i|r_{i3}|\le z$, so that $\sum_i|r_{ij}|\le h_j$ with $(h_1,h_2,h_3)=(y,y,1-2y)$, because $2y+z<1$. Both $\sum_ia_i$ and $\sum_jh_j$ are one. The numbers $|r_{ij}|$ can therefore be raised to numbers $h_{ij}$ with $\sum_jh_{ij}=a_i$ and $\sum_ih_{ij}=h_j$, for instance by the product of what the row $i$ and the column $j$ lack, divided by the total that is missing, which is positive because of $2y+z<1$. The six projectors $\frac12(\id\pm\sigma_j)$ with the weights $h_{ij}\pm r_{ij}\ge0$ add up to $a_i\id+\mathbf r_i\cdot\boldsymbol\sigma$. Their total weights $h_j\pm\sum_ir_{ij}$ are the same for all POVMs, because $\sum_i\mathbf r_i=(0,0,-\beta z)$. They are thus the hidden states of a model, and Bob cannot steer by any POVMs behind $F$, whereas Alice still can. He can apply $F$ with certainty, because $\chi$ does not change under $\sigma_1\otimes\sigma_1$: The operators $\frac7{\sqrt{50}}F$ and $\frac7{\sqrt{50}}F\sigma_1$ describe a measurement, and after the second result Alice applies $\sigma_1$. \hfill$\square$

\emph{Proof of Theorem 3(b): single pairs.---}Let the dimensions be $m\ge2$ and $n\ge3$. Embedded in these spaces, $\rho_v$ with $\frac23<v<0.69$ still lies in $\mathcal V$, and Bob can steer with it. After mixing with a little white noise it is by Lemma~S6(b) an interior point of $\mathcal V$, and Bob can still steer. All states in a neighborhood have both properties, and by Lemma~S6(c) LOCC on single pairs does not lead out of $\mathcal V$. If only an intrinsic direction is required, and not its reversal by two pairs, Theorem~4(b) gives open sets for $m\ge3$ without the help of a computer, but one of Bob's measurements then has three outcomes.

\emph{Proof of Theorem 3(b): two pairs.---}Let two independent pairs be in any two states of this neighborhood. The parties project their systems on the levels that $\rho_v$ occupies. If all projections succeed, they apply to each pair a random rotation of the qubit and the spin together, drawn independently for each pair, and forget it. This leaves states $\rho_u$ and $\rho_{u'}$ with $u$ and $u'$ close to $v$, and the protocol of Lemma~S8 follows. Otherwise they prepare two qubits in a product state. The output is thus a mixture of the state from Lemma~S8 and of a product state. Bob cannot steer with it, because models can be mixed. If the white noise is weak and the neighborhood small, the output is close to the state from Lemma~S8 for two pairs $\rho_v$. Alice can then steer, because steering is an open property. \hfill$\square$

\textbf{Corollary S5 (Noise on one of two $d$-level systems).} \emph{For every $d\ge3$ there is a channel on Bob's half of a maximally entangled pair of $d$-level systems after which Bob can steer by measurements with two outcomes, while Alice cannot by any POVMs, even after any LOCC on single pairs.}

\emph{Proof.} Consider the state
\begin{equation}
 \rho=\frac2d\,\rho_v+\frac1d\sum_{j=3}^d\pr j\otimes\sigma ,
 \label{S:dlevels}
\end{equation}
where $\rho_v$ with $\frac23<v\le0.69$ occupies Alice's levels $1,2$ and Bob's levels $1,2,3$, and $\sigma$ is any state of Bob. As a mixture of states in $\mathcal V$ it lies in $\mathcal V$. The projector on Alice's levels $1,2$ restores $\rho_v$, and a filter of Alice cannot create steering by Bob, so that he can steer. Because $\rho_A=\id/d$, a channel on Bob's half of a maximally entangled pair produces $\rho$. \hfill$\square$

\section*{V. Theorem 4: bound entangled states}\label{S:proofppt}
\emph{Proof of Theorem 4(a).---}Let some impossible coincidence $\ket{a,b}$ have no classical explanation, so that $c=\langle e,b|\rho|a,f\rangle\ne0$ with unit vectors $e\perp a$ and $f\perp b$. Let Alice project on the span of $a,e$ and Bob on that of $b,f$. For the partial transpose $\sigma^\Gamma$ of the projected operator $\sigma$ on Bob's side and the complex conjugate vectors $b^*$ and $f^*$ one finds
\[
 \langle a,b^*|\sigma^\Gamma|a,b^*\rangle=\langle a,b|\rho|a,b\rangle=0,\qquad
 \langle e,f^*|\sigma^\Gamma|a,b^*\rangle=\langle e,b|\rho|a,f\rangle=c .
\]
It has the principal minor $-|c|^2$ and is not positive, as was noted in Ref.~\cite{boundary}. With nonzero probability the projections thus leave an entangled state of two qubits, from which singlets can be distilled \cite{distill}. The state $\rho$ is then not bound entangled. With Theorem~1 it follows that for every bound entangled state, whether its partial transpose is positive or not, each party has an invertible filter behind which it cannot steer by any POVMs. The filter does not affect the steering by the other party. If both parties can steer, they can thus keep the direction of their choice.

The state remains bound entangled behind every invertible filter $A\otimes B$. It is entangled, because the inverse filter $A^{-1}\otimes B^{-1}$, which restores $\rho$, maps separable states to separable ones. No singlets can be distilled from it either, because the parties could otherwise apply $A\otimes B$ to many pairs in the state $\rho$, keep those for which the filters succeed, and distill singlets from them. If the partial transpose of $\rho$ is positive, it remains so. \hfill$\square$

\emph{Loss on one side.---}Known results on noise and loss imply examples of bound entangled states that are one-way. The argument is as follows. The bound entangled state $\rho_{\rm VB}$ of V\'ertesi and Brunner \cite{vb} violates a Bell inequality (script \texttt{bound\_entanglement.py}, in exact arithmetic). Both parties can thus steer with it, and by Theorem~4(a) it belongs to the second row of Fig.~1. Let Alice's half of $\rho_{\rm VB}$ be replaced by a random level with the probability $1-u$, and let it then be lost with the probability $1-\eta$, where a fourth level reports the loss. We call the resulting state $\rho_{\rm L}$. Its partial transpose is positive. For $u<1$ and $0<\eta\le(1-u)^2$ the adjoint of this channel turns all POVMs of Alice into POVMs on the original levels that are jointly measurable \cite{unlimited}, so that she cannot steer. In particular, $\rho_{\rm L}$ violates no Bell inequality. Now let Alice project on her three original levels. For $u\ge0.9993$ the projected state violates the Bell inequality (same script), so that both parties can steer with it. When Bob steers, Alice's projection is a filter of the trusted party, which cannot create steering. Hence Bob can steer already with $\rho_{\rm L}$. This state is therefore entangled and, because its partial transpose is positive, bound entangled. For $0.9993\le u<1$ and $0<\eta\le(1-u)^2$ it is thus a one-way bound entangled state, whereas the projected state is two-way steerable. The direction of $\rho_{\rm L}$ is not intrinsic, because Alice can steer behind the projection, or behind an invertible filter close to it. For $u=\frac{1999}{2000}$ and $\eta=10^{-7}$ this is the state of Theorem~3 of Ref.~\cite{flagged} (Sec.~VI). For any given state of full rank a sufficiently strong loss alone also keeps the party that suffers it from steering \cite{critical}, which gives further examples if $\rho_{\rm VB}$ is first mixed with a little white noise.

\emph{A family of bound entangled states.---}Write $P_\psi=\pr\psi$ also for vectors that are not normalized, $P_j=\pr j$ and $\ket{j\pm k}=\ket j\pm\ket k$. For $t>0$ consider two qutrits, Alice's first, in the state
\begin{equation}
 \rho_{t,\varepsilon}=\frac1{6(1+t-\varepsilon)}\sum_{(j,k,l)}\bigl[(1+t-\varepsilon)\,P_j\otimes P_k+\ket j\!\langle l|\otimes P_k-t\,P_k\otimes\ket j\!\langle l|\bigr] ,
 \label{S:bestate}
\end{equation}
where $(j,k,l)$ runs over the six orders of $1,2,3$.

\textbf{Proposition S6 (A family of bound entangled states).} \emph{Let $t>0$ and $0<\varepsilon\le1+t-\sqrt{1+t+t^2}$.}

\emph{(a) Equation~\eqref{S:bestate} defines a state. It equals its partial transpose and is bound entangled. Whatever invertible filter Alice applies, Bob can steer her by two projective measurements, one with three and one with two outcomes.}

\emph{(b) For $t\le300$ let $\varepsilon_t$ be the height of the broken line that connects the points $(0,0)$, $(1,\frac1{15})$, $(2,\frac19)$, $(3,\frac2{15})$, $(5,\frac16)$, $(10,\frac15)$, $(30,\frac14)$, $(100,\frac{11}{40})$ and $(300,1-\frac1{\sqrt2}-\frac1{100})$, and for $t\ge300$ let $\varepsilon_t=1-\frac1{\sqrt2}-\frac3t$. If $\varepsilon\le\varepsilon_t$, Alice cannot steer Bob by any POVMs, whatever LOCC protocol the parties first apply to single pairs.}

\emph{(c) Let $\Psi(a)$ be the operator of Eq.~\eqref{S:beout}, and let $\delta_t$ be the largest $\varepsilon$ for which $\Psi(a)-t\,a_3^2P_{1-2}$ is positive semidefinite for all real vectors $a$. For $\varepsilon>\delta_t$ there is an invertible filter behind which Alice can steer Bob by two projective measurements, one with three and one with two outcomes. For all $t$ one has $\delta_t<1-\frac1{\sqrt2}-\frac3{8t+6+3\sqrt2}$.}

For every $t$ there is a largest $\varepsilon$ with an intrinsic direction, because the set of all states with which Alice can never steer is closed: By (F3) it is an intersection of closed sets, one for each finite set of POVMs behind an invertible filter. By the convexity shown below the direction is intrinsic for all smaller $\varepsilon>0$ as well. This border lies between $\varepsilon_t$ and $\delta_t$, so that only the range $\varepsilon_t<\varepsilon\le\delta_t$ remains undecided [Fig.~3(b) of the Letter]. For $t\ge300$ the border is smaller than $1-\frac1{\sqrt2}$ by more than $3/(8t+6+3\sqrt2)$ and by at most $3/t$. For part~(b) of the proposition we first treat all $t\ge10$ and $\varepsilon\le\frac1{10}$ by hand. This is enough for Theorem~4(b), for every number $N$ of pairs (Proposition~S7). For the other points a computer checks more matrix inequalities of the same kind in exact arithmetic.

\emph{Proof of (a).} All matrix elements are real. The partial transposition on Bob's side exchanges $\ket j\!\langle l|$ and $\ket l\!\langle j|$ in the third term, which does not change the sum. The six product states $\ket{jk}$ with $j\ne k$ form a ring. The second term connects two of them that differ in Alice's level, the third term two that differ in Bob's level, and around the ring the two kinds of steps alternate. A Fourier transform along the ring gives the eigenvalues $1+t-\varepsilon\pm|1-te^{i\varphi}|$ with $\varphi\in\{0,\pm\frac{2\pi}3\}$ of the sum in Eq.~\eqref{S:bestate} and three times the eigenvalue zero. The smallest eigenvalue on the ring is $1+t-\varepsilon-\sqrt{1+t+t^2}$.

Let $\ket\phi=(\ket1+\ket2+\ket3)/\sqrt3$. If Bob measures the levels and finds $j$, Alice's state is orthogonal to $\ket j$. Suppose that an LHS model exists. Almost every pure hidden state $x$ gives some result $j$ with a nonzero probability and therefore lacks the level $j$, so that $|\langle\phi|x\rangle|^2\le\frac23$. Every conditional state $\sigma$ of Alice then satisfies $\langle\phi|\sigma|\phi\rangle\le\frac23\Tr\sigma$. In a second measurement let Bob find $\phi$. This leaves Alice with
\[
 \sigma\propto P_{1+2}+P_{2+3}+P_{3+1}-2\varepsilon\,\id,\qquad \langle\phi|\sigma|\phi\rangle-\tfrac23\Tr\sigma\propto2\varepsilon>0 .
\]
Bob can thus steer. The state is entangled and has a positive partial transpose, and hence it is bound entangled. \hfill$\square$

\emph{Reduction to a few states.---}Let $R_{t,\varepsilon}$ be the sum in Eq.~\eqref{S:bestate}, which the Letter calls $R_\varepsilon$. With $\{j,k,l\}=\{1,2,3\}$ one finds
\begin{equation}
 R_{t,\varepsilon}=\sum_kP_{j+l}\otimes P_k+t\sum_jP_j\otimes P_{k-l}-\varepsilon\sum_{j\ne k}P_j\otimes P_k .
 \label{S:beparts}
\end{equation}
This is an affine function of $(t,\varepsilon)$. Let $\mathcal V$ be the set of Sec.~IV. The set of the points $(t,\varepsilon)$ with $t,\varepsilon\ge0$ for which $R_{t,\varepsilon}$ is positive and lies in $\mathcal V$ after normalization is therefore convex as well. It contains all points with $\varepsilon=0$, because the first two sums are separable. With $(t,\varepsilon)$ it contains $(t',\varepsilon)$ for all $t'>t$, because the second sum is separable. Since the curve $\varepsilon=\varepsilon_t$ is concave, it thus suffices to prove part~(b) at the corners with $1\le t\le100$ and on the curve for all $t\ge300$.

\emph{What Bob receives.---}Let Alice apply a filter $F$ and then a POVM with the effects $M_i$. On the unfiltered state these are the effects $E_i=F^\dagger M_iF$ with $\sum_iE_i=F^\dagger F$. Since the state is real and equal to its partial transpose, only the real parts of the $E_i$ enter. We write them as sums of matrices $aa^{\mathsf T}$ with real vectors $a=(a_1,a_2,a_3)$ and explain this finer list. The list obeys $\sum aa^{\mathsf T}=\mathcal F$ with $\mathcal F=\operatorname{Re}F^\dagger F$, which is the same for all POVMs behind $F$. The vector $a$ leaves Bob, up to a common factor, with
\begin{equation}
 \Psi(a)=\sum_k\omega_kP_k+t\sum_ja_j^2\,P_{k-l},\qquad \omega_k=(a_j+a_l)^2-\varepsilon(a_j^2+a_l^2) .
 \label{S:beout}
\end{equation}
We picture the three levels as the corners of a triangle and the states $\ket{k-l}$ as its edges. The weight $\omega_k$ of a corner can be negative only if $a_j$ and $a_l$ have opposite signs, which cannot hold for all three pairs. Edge states that are slightly tilted shift weight between the corners [Fig.~3(a) of the Letter].

\emph{Eight hidden states.---}Label the levels such that $\mathcal F_{33}$ is the smallest diagonal element of $\mathcal F$. Weight is shifted only between the corner 3 and the two others, in either direction. With two numbers $0<r_-<1<r_+$ the hidden states are
\begin{equation}
 \ket1,\quad\ket2,\quad\ket3,\quad\ket{1-2},\quad\sqrt r\,\ket k-\ket3/\sqrt r\qquad(k=1,2,\ r=r_-,r_+).
 \label{S:eight}
\end{equation}
Compared with $P_{k-3}$, the projector on the state with the tilt $r_-$ needs the weight $1-r_-$ less at the corner $k$ and $\frac1{r_-}-1$ more at the corner 3. The reverse is true for $r_+$. We replace the edge term $ta_2^2P_{1-3}$ in Eq.~\eqref{S:beout} by a mixture of the two tilted states with the same total weight. If this releases the weight $\zeta_1$ at the corner 1, the weights of the states with the tilts $r_-$ and $r_+$ are $(\zeta_1+\xi_+a_2^2)/(r_+-r_-)$ and $(\xi_-a_2^2-\zeta_1)/(r_+-r_-)$ with
\begin{equation}
 \xi_-=(1-r_-)\,t,\qquad\xi_+=(r_+-1)\,t ,
 \label{S:tilts}
\end{equation}
and they cost the weight $(\zeta_1+c_0a_2^2)/r_\times$ at the corner 3, where $r_\times=r_-r_+$ and $c_0=\xi_-\xi_+/t$. In the same way we replace $ta_1^2P_{2-3}$ and release the weight $\zeta_2$ at the corner 2. All weights are nonnegative if $(\zeta_1,\zeta_2)$ lies in the polygon $\mathcal Q(a)$ of the points with
\begin{equation}
\begin{gathered}
 \zeta_1\ge-\omega_1,\quad-\xi_+a_2^2\le\zeta_1\le\xi_-a_2^2,\qquad
 \zeta_2\ge-\omega_2,\quad-\xi_+a_1^2\le\zeta_2\le\xi_-a_1^2,\\
 \zeta_1+\zeta_2\le\ell,\qquad\ell=r_\times\omega_3-c_0\,(a_1^2+a_2^2) .
\end{gathered}
 \label{S:bepoly}
\end{equation}
An LHS model also requires that the total weight of each hidden state is the same for all POVMs behind $F$. The sums of the products $a_ka_l$ over the list are the elements of $\mathcal F$. It thus suffices that the sums of $\zeta_1$ and of $\zeta_2$ over the list have values that depend on $\mathcal F$ only. With three numbers $c_1$, $c_2$ and $c_3$ we prescribe
\begin{equation}
 \sum_a\zeta_1=\sum_au(a),\qquad\sum_a\zeta_2=\sum_au(\Pi a),\qquad
 u(a)=-c_1a_2^2-2c_2a_2a_3+c_3a_3^2,\qquad\Pi a=(a_2,a_1,a_3) .
 \label{S:betotals}
\end{equation}

\emph{The sums of the polygons.---}We have to choose a point in each $\mathcal Q(a)$ such that the sums of these points over the list are the ones of Eq.~\eqref{S:betotals}. The possible sums form again a convex polygon, the Minkowski sum of the $\mathcal Q(a)$. On a single polygon $\mathcal Q(a)$ the coordinates obey
\begin{equation}
\begin{gathered}
 \max\{-\omega_1,-\xi_+a_2^2\}\le\zeta_1\le\min\{\xi_-a_2^2,\ \ell+\omega_2,\ \ell+\xi_+a_1^2\},\\
 \max\{-\omega_2,-\xi_+a_1^2\}\le\zeta_2\le\min\{\xi_-a_1^2,\ \ell+\omega_1,\ \ell+\xi_+a_2^2\},\\
 \zeta_1+\zeta_2\le\min\{\ell,\ \xi_-(a_1^2+a_2^2)\} .
\end{gathered}
 \label{S:bemain}
\end{equation}
Each of these five bounds is attained, and each edge of $\mathcal Q(a)$ belongs to one of them. This also holds if $\mathcal Q(a)$ degenerates. The point with the smallest $\zeta_1$ and the smallest $\zeta_2$ always belongs to $\mathcal Q(a)$, so that $\mathcal Q(a)$ is then a point or a segment parallel to one of the axes. The edges of a Minkowski sum have the directions of the edges of its terms. The sum of the polygons therefore consists of all points that obey the five bounds summed over the list. That the sums \eqref{S:betotals} obey them can be seen from three quadratic forms, $u$ and
\[
 u_1(a)=u(a)+\kappa_1\,(a_2^2-a_3^2),\qquad u_2(a)=u(a)+u(\Pi a)+\kappa_2\,(a_1^2+a_2^2-2a_3^2)\qquad\text{with }\kappa_1,\kappa_2\ge0 .
\]
Here the choice of the corner 3 enters. Because of $\mathcal F_{33}\le \mathcal F_{22}$ and $\mathcal F_{33}\le \mathcal F_{11}$ we have $\sum_au_1\ge\sum_au$ and $\sum_au_2\ge\sum_a[u(a)+u(\Pi a)]$. It thus suffices that for every single $a$ the form $u$ lies above the two lower bounds for $\zeta_1$, that $u_1$ lies below the three upper bounds for $\zeta_1$, and that $u_2$ lies below the two bounds for $\zeta_1+\zeta_2$. The bounds for $\zeta_2$ then follow by an exchange of 1 and 2. With $g=1-\varepsilon$, $h=r_\times g-c_0$, $k_1=\kappa_1-c_3$ and $k_2=2(\kappa_2-c_3)$ the matrices of these seven differences are
\begin{equation}
\begin{gathered}
 u+\omega_1:\begin{pmatrix}g-c_1&1-c_2\\1-c_2&g+c_3\end{pmatrix},\qquad
 u+\xi_+a_2^2:\begin{pmatrix}\xi_+-c_1&-c_2\\-c_2&c_3\end{pmatrix},\qquad
 \xi_-a_2^2-u_1:\begin{pmatrix}\xi_-+c_1-\kappa_1&c_2\\c_2&k_1\end{pmatrix},\\
 \ell+\omega_2-u_1:\begin{pmatrix}h+g&r_\times&1\\r_\times&h+c_1-\kappa_1&c_2\\1&c_2&g+k_1\end{pmatrix},\qquad
 \ell+\xi_+a_1^2-u_1:\begin{pmatrix}h+\xi_+&r_\times&0\\r_\times&h+c_1-\kappa_1&c_2\\0&c_2&k_1\end{pmatrix},\\
 \ell-u_2:\begin{pmatrix}h+c_1-\kappa_2&r_\times&c_2\\r_\times&h+c_1-\kappa_2&c_2\\c_2&c_2&k_2\end{pmatrix},\qquad
 \xi_-(a_1^2+a_2^2)-u_2:\begin{pmatrix}\xi_-+c_1-\kappa_2&0&c_2\\0&\xi_-+c_1-\kappa_2&c_2\\c_2&c_2&k_2\end{pmatrix},
\end{gathered}
 \label{S:beforms}
\end{equation}
where the first three belong to the components $a_2,a_3$ and the other ones to $a_1,a_2,a_3$. The polygons are not empty if also the forms $\omega_1+\xi_-a_2^2$, $\ell+\xi_+(a_1^2+a_2^2)$, $\ell+\omega_1+\xi_+a_1^2$ and $\ell+\omega_1+\omega_2$ take no negative values. Their matrices are
\begin{equation}
 \begin{pmatrix}g+\xi_-&1\\1&g\end{pmatrix},\qquad
 \begin{pmatrix}h+\xi_+&r_\times\\r_\times&h+\xi_+\end{pmatrix},\qquad
 \begin{pmatrix}h+\xi_+&r_\times&0\\r_\times&h+g&1\\0&1&g\end{pmatrix},\qquad
 \begin{pmatrix}h+g&r_\times&1\\r_\times&h+g&1\\1&1&2g\end{pmatrix} .
 \label{S:beempty}
\end{equation}
The LHS model for all POVMs behind all filters thus exists if these eleven matrices are positive semidefinite. For all $t\ge10$ and $\varepsilon\le\frac1{10}$ this is the case with
\[
 r_-=1-\frac7{10t},\quad r_+=1+\frac7{5t},\quad c_1=0.47,\quad c_2=0.34,\quad c_3=0.13,\quad\kappa_1=0.47,\quad\kappa_2=0.26 .
\]
Indeed then $\xi_-=0.7$ and $\xi_+=1.4$, while $1\le r_\times\le1.0602$, $g\ge0.9$ and $h=r_\times g-0.98/t\ge0.9-0.35/t-0.882/t^2\ge0.85618$. The numbers $g$ and $h$ stand only on the diagonals, with positive signs, and may be replaced by these lower bounds. The matrices are then linear in $r_\times$, so that $r_\times=1$ and $r_\times=1.0602$ remain to be checked. In both cases all $28$ leading principal minors are positive, the smallest ones being $4.9\times10^{-3}$ and $1.9\times10^{-3}$. Eight hidden states thus suffice in this whole region. The script \texttt{bound\_entangled\_\allowbreak check.py} derives all forms from the density matrix and confirms this step in fractions.

\emph{Ten hidden states.---}A third tilt allows a larger $\varepsilon$, and two sets of hidden states share the task. Label the levels such that $\mathcal F_{33}\le \mathcal F_{22}\le \mathcal F_{11}$. The set A consists of $\ket1$, $\ket2$, $\ket3$, $\ket{1-2}$ and three tilted states $\sqrt r\,\ket k-\ket3/\sqrt r$ with $r=r_-,1,r_+$ on each of the edges $k=1,2$. The set B consists of $\ket1$, $\ket2$, $\ket3$, two states $\sqrt r\,\ket1-\ket k/\sqrt r$ on each of the edges $k=2,3$, and three states $\sqrt r\,\ket2-\ket3/\sqrt r$, one of them with $r=1$. We use the set A if $5\mathcal F_{33}\le3\mathcal F_{22}$ and otherwise the set B. The total weight of the states on each edge is given by Eq.~\eqref{S:beout}. In each set four weights $f=(f_1,\dots,f_4)$ of tilted states therefore determine all others. The ten weights are nonnegative if $f$ obeys linear inequalities
\begin{equation}
 \mathbf v_i\cdot f\le q_i(a)
 \label{S:beten}
\end{equation}
with fixed vectors $\mathbf v_i$ and with quadratic forms $q_i$. There are nine of them for the set A and ten for the set B, and four $q_i$ vanish. As before we prescribe the sum $f_{\rm tot}$ of $f$ over the list as a linear function of $\mathcal F$, and we have to show that $f_{\rm tot}$ is a sum of points of the polytopes \eqref{S:beten}. This is the case if and only if $\mathbf g\cdot f_{\rm tot}\le\sum_ah_a(\mathbf g)$ for all vectors $\mathbf g$, where $h_a(\mathbf g)$ is the largest value of $\mathbf g\cdot f$ on the polytope of $a$.

By the duality of linear programming $h_a(\mathbf g)$ is the smallest of the numbers $Q_y(a)=\sum_iy_iq_i(a)$, where $y$ runs over the finitely many vertices of the polyhedron given by $y_i\ge0$ and $\sum_iy_i\mathbf v_i=\mathbf g$. For every $a$ the function $h_a$ is linear on the normal cone of each corner of the polytope, and this cone is spanned by the vectors $\mathbf v_i$ of the inequalities that are sharp at the corner. Consider therefore all cones that are spanned by four of the vectors $\mathbf v_i$. Together they divide the space of the $\mathbf g$ into cells that do not depend on $a$, and on each cell all functions $h_a$ are linear. It therefore suffices to check the directions of the extreme rays of the cells. There are $19$ of them for the set A and, depending on the tilts, $25$ or $28$ for the set B. For each of them it is enough to find a symmetric matrix $G$ and numbers $\mu_r\ge0$ such that
\begin{equation}
 Q_y(a)\ge a^{\mathsf T}Ga\quad\text{for all vertices }y,\qquad
 a^{\mathsf T}Ga\ge\mathbf g\cdot f_0(a)+\sum_r\mu_r\,C_r(a)
 \label{S:becertify}
\end{equation}
for all real $a$. Here the quadratic forms $f_0(a)$ have the sum $f_{\rm tot}$, and the $C_r$ are the forms $\frac35a_1^2-a_3^2$ and $\frac35a_2^2-a_3^2$ for the set A and $a_1^2-a_2^2$, $a_2^2-a_3^2$ and $\frac53a_3^2-a_2^2$ for the set B, whose sums over the list are nonnegative in the respective case. By Farkas' lemma the polytopes are not empty if $\sum_iy_iq_i$ is nonnegative for the extreme rays of the cone given by $y_i\ge0$ and $\sum_iy_i\mathbf v_i=0$. Up to positive factors these are $13$ for the set A and $15$ for the set B.

We found the tilts, $f_0$, $G$ and $\mu_r$ with a semidefinite program and rounded them to fractions. They are listed in the file \texttt{bound\_entangled\_\allowbreak certificate.json} for the seven corners with $1\le t\le100$. In fractions the script \texttt{bound\_entangled\_\allowbreak certificate.py} determines the cells, their rays and the vertices $y$, and it checks that the $94$ matrices for the set A and the $139$ or $159$ matrices for the set B are positive semidefinite.

\emph{All $t\ge300$.---}Here we divide the filters differently. For $5\mathcal F_{33}\ge2\mathcal F_{22}$ the set B suffices, and $\frac52a_3^2-a_2^2$ takes the place of the last form $C_r$. The same file and the same script prove this for $t=300$ and $\varepsilon=0.2929$. A model for given $\mathcal F$ survives an increase of $t$ and a decrease of $\varepsilon$, because both only add separable states, whose hidden states have weights that depend on $\mathcal F$ alone. Since $0.2929>1-\frac1{\sqrt2}$, this settles these filters for all $t\ge300$ and $\varepsilon\le\varepsilon_t$.

For $5\mathcal F_{33}\le2\mathcal F_{22}$ the eight hidden states \eqref{S:eight} suffice. The forms $u_1$ and $u_2$ may then contain the differences $a_2^2-\frac52a_3^2$ and $a_1^2+a_2^2-5a_3^2$. In Eq.~\eqref{S:beforms} this replaces $k_1$ by $\frac52\kappa_1-c_3$ and $k_2$ by $2(\frac52\kappa_2-c_3)$. We take
\[
 r_-=1-\frac1{\sqrt2\,t},\quad r_+=\frac{10}9,\quad c_1=0.65,\quad c_2=0.8,\quad c_3=0.02,\quad\kappa_1=0.35,\quad\kappa_2=0.24 .
\]
Because $g$ and $h$ grow if $\varepsilon$ decreases, let $\varepsilon=\varepsilon_t$. Then $\xi_-=\frac1{\sqrt2}$, $\xi_+=\frac t9$, $g=\frac1{\sqrt2}+\frac3t$, $1.108\le r_\times\le\frac{10}9$ and $h>\frac1{\sqrt2}+\frac{2.76}t$. In nine of the eleven matrices we replace $g$, $h$ and $\xi_-$, which stand only on the diagonals with positive signs, by the lower bound $0.7071$, and likewise $\xi_+$ by $\frac{100}3$. These matrices are then linear in $r_\times$, and at both ends of its interval all $23$ leading principal minors are positive, the smallest one being $1.5\times10^{-3}$. The smallest eigenvalues of the two others, the first and the third matrix of Eq.~\eqref{S:beempty}, tend to zero for $t\to\infty$. For every finite $t\ge300$ both matrices are positive because of
\[
 g\,(g+\xi_-)>1\qquad\text{and}\qquad h+g-\frac1g>\frac{11.6}t>\frac{100}{9t}>\frac{r_\times^2}{h+\xi_+} .
\]
The script \texttt{bound\_entangled\_\allowbreak check.py} proves these inequalities for all $t\ge300$ with exact numbers of the form $x+y\sqrt2$. This completes the proof of part~(b) for filters. Lemma~S6(c) extends it to LOCC protocols. \hfill$\square$

\emph{Proof of (c): Alice can steer for $\varepsilon>\delta_t$.---}For $\varepsilon>\delta_t$ there is a real vector $a$ for which $\Psi(a)-ta_3^2P_{1-2}$ is not positive semidefinite. Since $\Psi(a)\ge0$, its component $a_3$ does not vanish, and we may take $a=s=(x,y,1)$. Let Alice apply the filter $F=\diag(1,1,t_A)$ with a small $t_A>0$ and use two projective measurements. The first one contains the projector on the unit vector $u_0\propto(t_Ax,t_Ay,1)$. On the unfiltered state this result belongs to the vector $a_0=Fu_0=\sqrt\eta\,s$ with $\eta=t_A^2/[1+t_A^2(x^2+y^2)]$. The two other unit vectors arise from the levels 1 and 2 by the smallest rotation that turns the level 3 into $u_0$. They belong to vectors $a_1$ and $a_2$ that differ from $(1,0,0)$ and $(0,1,0)$ only by terms of the order $t_A^2$. Let $\Pi$ again exchange the levels 1 and 2. The second measurement only asks for the mirror image of $u_0$: It consists of the projector on $\Pi u_0$ and its complement. Since $F$ and $\Pi$ commute, the result $\Pi u_0$ belongs to the vector $\Pi a_0$ and leaves Bob with $\Psi(\Pi a_0)=\Pi\Psi(a_0)\Pi$.

Suppose that there is an LHS model for the normalized filtered state. Let $H(d\lambda)$ be its ensemble multiplied by $2\,(1+t-\varepsilon)(2+t_A^2)$, so that the vector $a$ leaves Bob exactly with $\Psi(a)$. Let $p(i|\lambda)$ with $i=0,1,2$ be the responses for the first measurement and $p'(\lambda)$ the response for the result $\Pi u_0$ of the second one. The positive operators $G_i=\int p(i|\lambda)\,p'(\lambda)\,H(d\lambda)$ obey
\begin{equation}
 G_0+G_1+G_2=\Pi\Psi(a_0)\Pi,\qquad G_i\le\Psi(a_i)\quad(i=0,1,2) .
 \label{S:beupper}
\end{equation}
The result $a_1$ leaves almost no weight at Bob's level 1, $\langle1|\Psi(a_1)|1\rangle=O(t_A^4)$, and all elements of $\Psi(a_0)$ are of the order $t_A^2$. Hence $|\langle1|G_1|2\rangle|^2\le\langle1|\Psi(a_1)|1\rangle\langle2|\Pi\Psi(a_0)\Pi|2\rangle=O(t_A^6)$, and the same bound holds for $G_2$. Since $\langle1|\Psi(a_0)|2\rangle=-t\eta$, it follows that $\langle1|G_0|2\rangle=-t\eta+O(t_A^3)$. In words, hidden states that connect the levels 1 and 2 are of hardly any use for $a_1$ and $a_2$, so that $a_0$ and its mirror image need the same ones.

Let $\bar G$ be the real part of $\frac12(G_0+\Pi G_0\Pi)$. By Eq.~\eqref{S:beupper} we have $G_0\le\Pi\Psi(a_0)\Pi$ as well, so that $0\le\bar G\le\Psi(a_0)$. Since $\bar G$ commutes with $\Pi$, the state $\ket{1-2}$ is an eigenvector of $\bar G$ with the eigenvalue $\bar G_{11}-\bar G_{12}$, and $\bar G_{11}=\bar G_{22}\ge|\bar G_{12}|$. Therefore
\[
 \eta\,\Psi(s)=\Psi(a_0)\ \ge\ \bar G\ \ge\ \tfrac12(\bar G_{11}-\bar G_{12})\,P_{1-2}\ \ge\ [\,t\eta-O(t_A^3)]\,P_{1-2} .
\]
For $t_A\to0$ this contradicts the choice of $s$. For sufficiently small $t_A$ Alice can thus steer. \hfill$\square$

\emph{Proof of (c): the number $\delta_t$.---}The operator $\Psi(a)-ta_3^2P_{1-2}$ grows with $t$, so that $\delta_t$ does not decrease, and it becomes smaller if $\varepsilon$ grows. For $\varepsilon=1-\frac1{\sqrt2}-3/(8t+6+3\sqrt2)$, the vector $a=(-1,1+t,-1-\sqrt2\,t)$ and Bob's vector $b=(1+t+\frac1{\sqrt2},0,1+t)$ one finds
\[
 2\,(8t+6+3\sqrt2)\,\langle b|\Psi(a)-ta_3^2P_{1-2}|b\rangle=-t\,\bigl[(74-49\sqrt2)\,t^2+(82-51\sqrt2)\,t+30-17\sqrt2\,\bigr]<0 .
\]
Hence $\delta_t$ is smaller than this $\varepsilon$. The curve $\delta_t$ in Fig.~3(b) of the Letter was computed numerically. The script \texttt{bound\_entangled\_\allowbreak limit.py} confirms it with integers at eight values of $t$ up to errors of $10^{-8}$, for instance $\delta_2\simeq0.16617982$ and $\delta_{300}\simeq0.29164556$. \hfill$\square$

\emph{Several pairs.---}Let the parties process $N$ pairs jointly. The set $\mathcal V$ of Sec.~IV, defined for all systems of Alice and all systems of Bob, then contains the states of the $N$ pairs with which Alice cannot steer by any joint POVMs behind any joint filter. By Lemma~S6(c) no LOCC protocol on the $N$ pairs leads out of it. We call a positive operator separable if it is a sum of products of positive operators.

The next proposition extends an argument from the proof of Proposition~1 of Ref.~\cite{critical}, where the product of identical two-qubit states is expanded and each negative term is combined with the positive one of the next lower order.

\textbf{Proposition S7 (Several pairs).} \emph{(a) For $i=1,\dots,N$ let $S_i$ and $D_i$ be separable operators, and let $\delta_i>0$ be such that $S_i-\delta_iD_i$ is, up to normalization, a state with which Alice cannot steer by any POVMs behind any filter. Let the $i$-th of $N$ independent pairs be in the state that is proportional to $S_i-\varepsilon_iD_i$ with $\varepsilon_i\ge0$. If $\sum_i\varepsilon_i/\delta_i\le1$, Alice cannot steer by any joint POVMs on the $N$ pairs, whatever LOCC protocol the parties first apply to them.}

\emph{(b) Let $\varepsilon_t$ be the number of Proposition~S6(b). The conclusion of part~(a) holds for pairs in the states $\rho_{t_i,\varepsilon_i}$ of Eq.~\eqref{S:bestate} with $t_i,\varepsilon_i>0$ if $\sum_i\varepsilon_i/\varepsilon_{t_i}\le1$, for instance for $N$ pairs with $t=10$ and $\varepsilon=\frac1{10N}$. Bob can steer with every single one of these pairs.}

\emph{Proof.} For a set $\mathcal I$ of $|\mathcal I|$ pairs let $\varepsilon_{\mathcal I}$, $D_{\mathcal I}$ and $S_{\mathcal I}$ be the products of the numbers $\varepsilon_i$ and of the operators $D_i$ and $S_i$ of these pairs, all equal to one if $\mathcal I$ is empty, and let $\bar{\mathcal I}$ be the set of all other pairs. Then
\begin{equation}
 \bigotimes_{i=1}^N(S_i-\varepsilon_iD_i)=\sum_{\mathcal I}\varepsilon_{\mathcal I}D_{\mathcal I}\otimes\Bigl(S_{\bar{\mathcal I}}-\sum_{i\in\bar{\mathcal I}}\frac{\varepsilon_i}{|\mathcal I|+1}\,D_i\otimes S_{\bar{\mathcal I}\setminus i}\Bigr) ,
 \label{S:severalpairs}
\end{equation}
where $\mathcal I$ runs over all sets with an even number of pairs, and $\bar{\mathcal I}\setminus i$ is the set $\bar{\mathcal I}$ without the pair $i$. To see this multiply out both sides. The product with the factor $D$ for the pairs of a set $\mathcal I'$ and the factor $S$ for all others has the coefficient $(-1)^{|\mathcal I'|}\varepsilon_{\mathcal I'}$ on the left. If $|\mathcal I'|$ is even, it arises on the right only from $\mathcal I=\mathcal I'$. If $|\mathcal I'|$ is odd, it arises from $\mathcal I=\mathcal I'\setminus\{i\}$ for each of the $|\mathcal I'|$ pairs $i$ in $\mathcal I'$, every time with the coefficient $-\varepsilon_{\mathcal I'}/|\mathcal I'|$.

The bracket in Eq.~\eqref{S:severalpairs} is the mixture
\[
 \Bigl(1-\sum_{i\in\bar{\mathcal I}}\frac{\varepsilon_i/\delta_i}{|\mathcal I|+1}\Bigr)S_{\bar{\mathcal I}}+\sum_{i\in\bar{\mathcal I}}\frac{\varepsilon_i/\delta_i}{|\mathcal I|+1}\,(S_i-\delta_iD_i)\otimes S_{\bar{\mathcal I}\setminus i} ,
\]
in which no weight is negative because of $\sum_i\varepsilon_i/\delta_i\le1$. In every term at most the pair $i$ is entangled, and its state belongs to the set $\mathcal V$ for one pair. All other pairs are in a separable state, which the parties can prepare next to the pair $i$ by LOCC. By Lemma~S6(c) every nonzero term is thus proportional to a state in the set $\mathcal V$ for $N$ pairs. The normalized sum is a mixture of these states, whose weights are the traces of the terms divided by the total trace. By Lemma~S6(a) it lies in $\mathcal V$ as well. This proves (a). By Eq.~\eqref{S:beparts} the sum in Eq.~\eqref{S:bestate} has the form $S-\varepsilon D$ with the separable operators
\[
 S=\sum_kP_{j+l}\otimes P_k+t\sum_jP_j\otimes P_{k-l},\qquad D=\sum_{j\ne k}P_j\otimes P_k .
\]
With Proposition~S6(a) and~(b) this proves (b). \hfill$\square$

\emph{Proof of Theorem 4(b).---}Let $t=10$ and $\varepsilon=\frac1{10N}$. By Proposition~S7(a) with $\delta_i=\frac1{10}$ Alice cannot steer with $N$ pairs in the state $\rho_{t,\varepsilon}$, whatever LOCC protocol comes first. Since the point $(10,\frac1{10})$ was treated by hand, no computer is needed. Embed the state in $m\times n$ levels and mix it with white noise of a small weight $\nu$. The noisy state and its partial transpose are strictly positive, and Bob can still steer with it, because steering is an open property. All states in a neighborhood share these properties and are thus bound entangled. The state of $N$ noisy pairs is a mixture of the maximally mixed state, which has the weight $\nu^N$, and of states in which some pairs are in the state $\rho_{t,\varepsilon}$ and the others are maximally mixed. The latter belong to $\mathcal V$, because the parties can replace pairs by noise. By Lemma~S6(a) and~(b) the state of the $N$ pairs is therefore an interior point of $\mathcal V$. If all pairs are in states close to the noisy one, which need not be identical, the state of the $N$ pairs thus still belongs to $\mathcal V$. \hfill$\square$

\emph{How many pairs?---}To enable Alice with independent pairs in the state $\rho_{t,\varepsilon}$, a protocol has to process more than $\varepsilon_t/\varepsilon$ of them jointly. Whether one state can keep its direction for all $N$ is open. Such a state has to be bound entangled. LOCC on many pairs turns every other entangled state into states close to singlets \cite{hordistill}, with which both parties can steer, and many such pairs violate a Bell inequality even without LOCC \cite{barizien,zwc}. The party that cannot steer needs at least three levels, because with sufficiently many pairs in any entangled state a qubit can steer its partner \cite{multicopy}. This was known before if the partner is a qutrit, as for the noisy cloner \cite{superactivation}. Finally, no number of pairs may violate a Bell inequality. This excludes bound entangled states of which many pairs always win a game that no classical strategy always wins \cite{huff,petkovgame}, among them $\rho_{t,\varepsilon}$ with the largest $\varepsilon$, which has the rank four (Corollary~17 of Ref.~\cite{huff}).

\emph{The first examples are symmetric up to filters.---}At the largest $\varepsilon$ local filters turn $\rho_{t,\varepsilon}$ into a state that is symmetric under exchange of the parties. For $\kappa>\frac12$ let
\begin{equation}
 \rho^{\rm sym}_\kappa=\frac{3\pr{\Phi^+}+2(2\kappa-1)\pr{\psi^-}+2\pr{g_1}+2\pr{g_2}}{8\kappa+5}
 \label{S:besym}
\end{equation}
with $\ket{\Phi^+}=(\ket{11}+\ket{22}+\ket{33})/\sqrt3$, $\ket{\psi^-}=(\ket{12}-\ket{21})/\sqrt2$, $\ket{g_1}=[\sqrt\kappa(\ket{11}-\ket{22})-\ket{13}-\ket{31}]/\sqrt2$ and $\ket{g_2}=-[\sqrt\kappa(\ket{12}+\ket{21})+\ket{23}+\ket{32}]/\sqrt2$. Put $x=(1+t+\sqrt{1+t+t^2})^{1/2}$, $\kappa=(x-1/x)^2$ and $e_j=(\cos\frac{2\pi j}3,\sin\frac{2\pi j}3)$. Because of $t>0$ this means $x^2>2$ and $\kappa>\frac12$. The local filters $A:\ket j\to(e_j,\frac1{2x})$ of Alice and $B:\ket j\to(e_j,-\frac x2)$ of Bob turn $\rho_{t,\varepsilon}$ with $\varepsilon=1+t-\sqrt{1+t+t^2}$ into $\rho^{\rm sym}_\kappa$. In terms of $x$ one has $t=x^2(x^2-2)/(2x^2-1)$, $\varepsilon=t/x^2$ and
\[
 (A\otimes B)\,R_{t,\varepsilon}\,(A\otimes B)^{\mathsf T}=\frac{9x^2(8\kappa+5)}{8(2x^2-1)}\,\rho^{\rm sym}_\kappa .
\]
After multiplication by $x^2(2x^2-1)$ both sides are polynomials in $x$ of degree at most eight. The script \texttt{bound\_entangled\_symmetric.py} proves the equation by checking it in exact arithmetic at $40$ different values of $x$, and it also checks the next paragraph.

The first known steerable bound entangled states are of this kind. Reference~\cite{moroder} considers states with eigenvectors proportional to
\[
 \ket{12}+\ket{21},\quad\ket{33}+\ket{11}-\ket{22},\quad m_1\ket{31}+m_2\ket{13}+m_3(\ket{11}+\ket{22}),\quad m_1\ket{32}-m_2\ket{23}+m_3(\ket{21}-\ket{12})
\]
and eigenvalues in the ratio $2(2m_3^2-m_1m_2):3m_1m_2:1:1$, where $m_1^2+m_2^2+2m_3^2=1$. Let $m_1,m_2>0$, choose the sign of the basis vector $\ket3$ of both parties such that $m_3\ge0$, and put $\kappa=m_3^2/(m_1m_2)$. The first eigenvalue is positive for $\kappa>\frac12$. If Alice applies $\diag(1,1,\sqrt{m_2/m_1})$ and Bob $\diag(1,1,\sqrt{m_1/m_2})$, the first two vectors do not change, and the two other ones become $\sqrt{m_1m_2}$ times
\[
 \ket{31}+\ket{13}+\sqrt\kappa\,(\ket{11}+\ket{22}),\qquad\ket{32}-\ket{23}+\sqrt\kappa\,(\ket{21}-\ket{12}) .
\]
After changes of sign of some basis vectors this is the state $\rho^{\rm sym}_\kappa$. The steerable state of Ref.~\cite{moroder} has $(m_1,m_2)=(0.2162,0.4363)$ and $\kappa\simeq4.04$. The state $\rho_{\rm VB}$ belongs to the same family with $(m_1,m_2)=(\frac3{10},\frac1{60})$ and $\kappa=3275/36$, up to a rotation of Bob's first two levels by $90^\circ$ and signs of basis vectors. Up to filters both examples are thus symmetric. They are end points of the family \eqref{S:bestate}, whose other members have an intrinsic direction in the range of Proposition~S6(b).

\emph{A test with three probabilities.---}Let both parties measure the levels, and let $p_0$ be the probability that they find the same one. In a second setting let both test the state $\ket\phi$. Let $p_B$ be the probability that Bob finds it, and $p_{AB}$ the probability that both do. For $0<q\le\frac12$ all LHS models for Alice's qutrit obey
\begin{equation}
 3p_{AB}\le2\,(1+q)\,p_B+\frac{(1-2q)(1+q)}q\;p_0 .
 \label{S:threeprob}
\end{equation}
Indeed let a pure hidden state $x$ of unit norm answer $j$ with the probability $\pi_j$ in the first setting, and $\phi$ with the probability $\pi_\phi$ in the second one. With $z_j=|x_j|^2$ the Cauchy--Schwarz inequality and $2\sqrt{2z_j(1-z_j)}\le z_j/q+2q\,(1-z_j)$ give for every $j$
\[
 3|\langle\phi|x\rangle|^2\le\bigl[\sqrt{z_j}+\sqrt{2(1-z_j)}\,\bigr]^2=2-z_j+2\sqrt{2z_j(1-z_j)}\le2\,(1+q)+\frac{(1-2q)(1+q)}q\;z_j .
\]
Multiply by $\pi_\phi\,\pi_j$, sum over $j$, and average over the hidden states. The factor in front of $z_j$ is not negative and $\pi_\phi\le1$, so that the last term contributes at most $p_0$ times this factor.

For the states \eqref{S:bestate} one has $p_0=0$, $p_B=(1-\varepsilon)/[3(1+t-\varepsilon)]$ and $p_{AB}-\frac23p_B=\varepsilon/[9(1+t-\varepsilon)]$. White noise of the weight $\nu$ changes the three numbers to $\frac\nu3$, $(1-\nu)p_B+\frac\nu3$ and $(1-\nu)p_{AB}+\frac\nu9$. With $q=\varepsilon/[4(1-\varepsilon)]$ the inequality is violated for all weights $\nu<\varepsilon^2/[\varepsilon^2+8(1-\varepsilon)(1+t-\varepsilon)]$ (script \texttt{three\_probabilities.py}). At $t=5$ and $\varepsilon=\frac16$, where the direction is intrinsic, the test reads $10p_{AB}\le7p_B+63p_0$ and tolerates $\nu<\frac1{1401}\simeq7\times10^{-4}$. For every smaller weight the noisy state is bound entangled, because Bob can still steer and the partial transpose stays positive. Alice still cannot steer with it, because white noise is separable and models can be mixed. At $t=5$ and $\varepsilon=\frac1{6N}$, where the direction is intrinsic for LOCC on $N$ pairs, the critical weight is $1/(1728N^2-336N+9)>5.7\times10^{-4}/N^2$. The range $\varepsilon\le\frac16$ at $t=5$ rests on the computer proof of Proposition~S6(b).

\emph{The best test with these measurements of Bob.---}How much noise is tolerable if Bob keeps these two measurements, but Alice may use any others? An LHS model gives an upper bound. Let $c=1+t-\varepsilon$, $\mu=\frac23(1-\varepsilon)$ and $f=\mu/(c+1)$, and write the weight of the white noise as $\nu=3d/(2c+3d)$ with $d>0$. Bob's results leave Alice with
\[
 \sigma_{j|1}=\frac{1-\nu}{6c}\,\tilde\sigma_j,\qquad\sigma_{\phi|2}=\frac{1-\nu}{6c}\,\tilde\sigma_\phi ,
\]
where $\tilde\sigma_j$ has the eigenvalues $d$ for $\ket j$ and $c\pm1+d$ for $\ket{k\pm l}$, and $\tilde\sigma_\phi$ has the elements $\mu+d$ on the diagonal and $\frac13$ elsewhere. With $h=\frac16\varepsilon-\frac14fd$ let $\tilde X_j$ be the real symmetric matrix with the diagonal element $d(1-f)$ at the level $j$, the element $h$ between $j$ and each of the two other levels $k$ and $l$, and $\frac12(\mu+fd)$ at the four remaining places. The three matrices $\tilde X_j$ add up to $\tilde\sigma_\phi$, because $d(1-f)+\mu+fd=\mu+d$ and $\frac12(\mu+fd)+2h=\frac13$. In the basis $\ket j$, $\ket{k+l}/\sqrt2$, $\ket{k-l}/\sqrt2$ one finds
\[
 \tilde X_j=\begin{pmatrix}d\,(1-f)&\sqrt2\,h&0\\\sqrt2\,h&\mu+fd&0\\0&0&0\end{pmatrix},\qquad
 \tilde\sigma_j-\tilde X_j=\begin{pmatrix}fd&-\sqrt2\,h&0\\-\sqrt2\,h&(1-f)(c+1+d)&0\\0&0&c-1+d\end{pmatrix}.
\]
Since $\mu=f(c+1)$, the two upper left blocks have the same determinant. Both matrices are thus positive semidefinite if and only if
\[
 d\,(1-f)(\mu+fd)\ge2h^2 .
\]
In this case the hidden states that make up $\tilde X_j$ answer $j$ in the first setting and $\phi$ in the second one, and those that make up $\tilde\sigma_j-\tilde X_j$ answer $j$ and not $\phi$. With the numbers $A_1=\mu(1-f)+\frac16\varepsilon f$ and $A_2=f(1-\frac98f)$, which are positive because of $f<\frac13$, this condition reads $A_2d^2+A_1d\ge\frac1{18}\varepsilon^2$. It holds if $d$ is at least the positive number $d_*$ for which both sides are equal. The model thus exists for all weights $\nu\ge\nu_*$ with
\[
 \nu_*=\frac{3d_*}{2c+3d_*}=\frac{\varepsilon^2}{\varepsilon^2+6c\,\bigl[A_1+\sqrt{A_1^2+\frac29A_2\,\varepsilon^2}\,\bigr]} .
\]
With these two measurements of Bob no test, whatever Alice measures, tolerates a larger weight than $\nu_*$. Since $A_1>\mu(1-f)$, this weight is smaller than $\varepsilon^2/[\varepsilon^2+8(1-f)(1-\varepsilon)(1+t-\varepsilon)]$. The test with three probabilities thus reaches more than the share $1-f>\frac23$ of it. At $t=5$ and $\varepsilon=\frac1{6N}$ one has $\nu_*<8\times10^{-4}/N^2$ for every $N$.

The following test attains $\nu_*$. For $0<q\le\frac12$ and $0\le r<1$ let $u_j=\ket j-q\,\ket{k+l}$, $v_j=\ket j+r\,\ket{k+l}$ and
\[
 \lambda_1=\frac{(1-r)(1+2r)}{(q+r)(1-2qr)},\qquad
 \lambda_2=\frac{(1-2q)(1+q)}{(q+r)(1-2qr)},\qquad
 \lambda_3=\frac{2\,(1+q)(1-r)}{1-2qr} .
\]
These numbers are not negative, and a comparison of the matrix elements shows that $\lambda_3\id+\lambda_2P_{v_j}-3P_\phi=\lambda_1P_{u_j}+\frac12\lambda_3P_{k-l}$ for every $j$. In an LHS model with the hidden states $x$ of Alice let $X_j=\int p(j|1,x)\,p(\phi|2,x)\,H(dx)$. Then $0\le X_j\le\sigma_{j|1}$ and $\sum_jX_j=\sigma_{\phi|2}$. All LHS models thus obey
\begin{equation}
 \lambda_3\Tr\sigma_{\phi|2}+\lambda_2\sum_j\langle v_j|\sigma_{j|1}|v_j\rangle-3\,\langle\phi|\sigma_{\phi|2}|\phi\rangle
 =\sum_j\Tr\Bigl[\bigl(\lambda_1P_{u_j}+\tfrac12\lambda_3P_{k-l}\bigr)X_j+\lambda_2P_{v_j}\bigl(\sigma_{j|1}-X_j\bigr)\Bigr]\ge0 .
 \label{S:exacttest}
\end{equation}
For $r=0$ this is Eq.~\eqref{S:threeprob}. For $r>0$ the vectors $v_j$ are not orthogonal. Alice can then replace the measurement of the levels by a POVM with the effects $P_{v_j}/(1+2r)^2$ for $j=1,2,3$ and a fourth effect that completes them. The fourth effect is positive, because $\sum_jP_{v_j}$ has the eigenvalue $(1+2r)^2$ and twice the eigenvalue $(1-r)^2$. Let $p_r$ be the probability that both parties find the same $j$ in this setting, where the fourth effect counts as a failure. With $p_B$ and $p_{AB}$ as above Eq.~\eqref{S:exacttest} then reads
\[
 3p_{AB}\le\lambda_3\,p_B+(1+2r)^2\lambda_2\,p_r .
\]

Now let $q=h/(\mu+fd)$ and $r=fd/(2h)$ with $d=d_*$. There $h>0$, because $h$ vanishes only at a larger $d$, for which the condition holds strictly. Since $h<\frac16\varepsilon$ and $\varepsilon<\frac12$, one has $q<\varepsilon/(6\mu)<\frac14$, and $d(1-f)(\mu+fd)=2h^2$ gives $r=qf/(1-f)<q$. In the model above $X_j$ is a multiple of $\tilde X_j$, which annihilates $u_j$ and $\ket{k-l}$, whereas $\tilde\sigma_j-\tilde X_j$ annihilates $v_j$. The left side of Eq.~\eqref{S:exacttest} is therefore zero at the weight $\nu_*$. It is a linear function of $\nu$ and positive for pure white noise. For all $\nu<\nu_*$ it is thus negative, and the test shows steering. The script \texttt{three\_probabilities.py} confirms these results in fractions.

\emph{How strong can the effect be?---}Other bound entangled states tolerate more noise. Take $t=\frac{35}{13}$ and the largest value $\varepsilon=\frac5{13}$ for this $t$, and let Alice apply the filter $\id-\frac3{14}P_\phi$ and Bob the filter $\id+\frac{10}{39}P_\phi$ to $\rho_{t,\varepsilon}$. Mix the filtered and normalized state with white noise of the weight $\nu$. For the same two measurements of Bob Eq.~\eqref{S:exacttest} with $q=\frac4{41}$ and $r=\frac4{37}$ then shows steering for all $\nu<13968/1093729\simeq1.2771\%$ (script \texttt{three\_probabilities.py}, in fractions). A numerical search found hardly more, $1.2773\%$, as the largest value for two qutrits with a positive partial transpose and two measurements of Bob with three outcomes. Semidefinite programs optimized the state, the steering test, and Bob's measurements, one at a time, until the weight grew by less than $10^{-7}$ over eight rounds together (script \texttt{bound\_entangled\_\allowbreak noise.py} with the log of all runs). Of $40$ runs from random members of the family \eqref{S:bestate} and from randomly turned measurements $26$ ended at this value and $14$ at the weight zero, up to $3\times10^{-7}$. This is a local search. It proves no upper bound and does not decide whether the last $14$ states are steerable.

Without noise the state that tolerates $1.277\%$ is not one-way, because Alice can steer with it as well. This follows with an argument of Ref.~\cite{petkov}. For $j=1,2,3$ the product vectors $(\id+\frac3{11}P_\phi)\ket j\otimes(\id-\frac{10}{49}P_\phi)\ket j$ and $(\id-\frac{13}{11}P_\phi)\ket j\otimes(\id-\frac{46}7P_\phi)\ket j$ are impossible coincidences of this state $\rho$. Denote them by $x_i\otimes y_i$ with $i=1,\dots,6$, and let Alice measure whether she finds $x_i$. Any three of the vectors $y_i$ are linearly independent, so that a hidden state of Bob is orthogonal to at most two of them. In an LHS model it thus answers yes for at most two $i$, and what the six answers yes leave to Bob adds up to at most $2\rho_B$. But with $E=\sum_i\pr{x_i}/\langle x_i|x_i\rangle$ one finds $\Tr[\rho\,(E-2\,\id)\otimes(\id-P_\phi)]=31869513/1007437814>0$ (script \texttt{three\_probabilities.py}, in fractions).

\section*{VI. Relation to earlier work}\label{S:prior}
Table~S3 compares the results with the closest earlier ones that we found. The entries of its last column are new to our knowledge, and so are Propositions~S1 to~S4 and~S7, Lemmas~S3 to~S5 and~S8, Corollaries~S1 to~S3, S4(a) and~S5 and the explicit thresholds \eqref{S:axialthreshold}. Several of the sources are recent preprints or postings that have not been refereed.

\emph{Filters.---}Filters of the untrusted party do not belong to the free operations of the resource theory of steering \cite{gallego}. Impossible events are also the basis of Hardy's argument \cite{hardy} and of all-versus-nothing proofs of steering \cite{avn}, which do not consider filters.

\emph{Two qubits.---}Reference~\cite{hao} realizes all four steering patterns with one family of states. For three settings it finds, in part numerically, that filters do not help if the Werner state from which the family arises is not steerable. An influence of the local purities was seen with entropic inequalities \cite{schneeloch}, and that the correlation matrix alone does not fix the thresholds of X states was noted in Ref.~\cite{trinh}. For three outcomes numerical work on Werner states found no advantage over projective measurements \cite{nguyen20}, in agreement with Proposition~S4.

\emph{Incompatibility.---}Let a channel act on Bob's half of a maximally entangled pair. He can steer by measurements of a given class if and only if the channel does not break the incompatibility of this class \cite{heinosaari,kiukas}. For qubits the proof of Theorem~2(a) thus shows: If the channel ends Alice's steering by projective measurements, it breaks the incompatibility of all POVMs of Bob with at most three outcomes. By Corollary~S5 this fails for all $d\ge3$, even if Alice may use all POVMs and Bob only measurements with two outcomes.

\emph{Gaussian states.---}One-way steering was first predicted \cite{midgley} and observed \cite{handchen} for Gaussian states and Gaussian measurements. How its direction depends on loss and noise in one mode was studied there in detail \cite{qin}. It can point to either side, so that Theorem~2(a) does not follow from these results.

\emph{Cloning and loss.---}Whether the single copies of a cloning machine can still take part in steering was studied with different criteria and opposite conclusions \cite{nocloning,cloning2}. For $v=1$ each copy shares with Alice a Werner state with $w=\frac23$, with which both parties can steer. We consider both copies together and compare the two directions. The state with $v=\frac34$ was introduced in Ref.~\cite{twoconstructive}. In experiments losses make states one-way, and the vacuum is the third level \cite{wollmann,tischler}. Such a direction can be reversed, because a filter that heralds the particle undoes the loss.

\emph{Local models.---}For two qubits and the CHSH inequality a difference between steering and nonlocality behind certain filters was noted before \cite{pramanik}. We found no earlier proof that states with which a party can steer may violate no Bell inequality even after LOCC on single pairs. The finite check in the proof of Theorem~3(b) builds on algorithmic constructions of local models \cite{cavalcanti,hirschalg}, which Ref.~\cite{hirsch} extended to all filters for Werner states, and on linear programs with fixed hidden states \cite{porto}.

\emph{Bound entanglement.---}It was conjectured that states with a positive partial transpose are not steerable \cite{pusey}. Counterexamples in two qutrits were found in Ref.~\cite{moroder}, one of them violates a Bell inequality \cite{vb}, and their structure was clarified in Ref.~\cite{singh}. Reference~\cite{yuoh} extends them to all local dimensions $d\ge3$ and gives sufficient conditions for steering, separately for each direction. From six product vectors in the kernel Ref.~\cite{petkov} derives a steering inequality that single pairs of certain two-qutrit states with a positive partial transpose violate in both directions, also after weak white noise. Like the proof of Proposition~S6(a) it uses that results which never occur together restrict the hidden states. States with product vectors in the kernel, like those of Eq.~\eqref{S:bestate}, were studied before without regard to steering \cite{hansen}. For a bound entangled state of a qubit and a four-level system a computer-assisted argument was posted that the qubit cannot steer behind any filter \cite{pcissue}. The other direction is not discussed there. A numerical search found no steering in this direction either (script \texttt{reverse\_direction\_2x4.py}).

The review \cite{review} treats one-way steering and bound entanglement without connecting them. To our knowledge no bound entangled state has been shown to be one-way steerable before, although known results on noise and loss imply examples (Sec.~V). One of them is the state with a flag in Theorem~3 of Ref.~\cite{flagged}, which was constructed as an example of hidden nonlocality. The reference proves that this state has an LHS model for all POVMs of Alice and that it violates a Bell inequality after she has projected on the levels without the flag. It does not discuss whether Bob can steer already without the projection. He can (Sec.~V), so that the state is one-way. In a numerical example the same reference considers the state of Ref.~\cite{yuoh} with the parameters $(x,y)=(0.473,0.182)$. It reports that Bob can steer Alice with single pairs, but finds no steering by Alice for the settings used. We confirm with two measurements that Bob can steer. With four projective measurements, however, Alice can steer as well (script \texttt{yu\_oh\_state.py}, in fractions), so that this state is not one-way. We found no earlier bound entangled state with an intrinsic direction.

\emph{Several pairs.---}Joint measurements on several pairs can enable steering \cite{superactivation}. At the threshold for projective measurements two pairs suffice, as was shown for Werner states \cite{chitambar} and then for all entangled states of two qubits \cite{critical}. Lemma~S8 is of a different kind, because its protocol is completed before the settings are chosen. We do not claim that Alice can steer by joint measurements on the two original pairs. We found no earlier example of a direction that survives filters or LOCC on several pairs. The strong loss that Ref.~\cite{critical} uses for any given number of pairs is undone by a filter.

\medskip\noindent\begin{minipage}{\textwidth}
\centering\small
TABLE S3. What was known and what is new.\\[3pt]
\footnotesize
\begin{tabular}{@{}p{.135\textwidth}@{\hspace{.02\textwidth}}p{.40\textwidth}@{\hspace{.02\textwidth}}p{.40\textwidth}@{}}
\hline\noalign{\vskip3pt}
Result & Closest earlier work & New here\\
\noalign{\vskip2pt}\hline\noalign{\vskip3pt}
\raggedright Theorem 1 & An impossible coincidence without a classical explanation implies two-way steering, for two qubits \cite{song,boundary} and in any dimension, with a bound on the number of settings \cite{rankzc}. Strong loss that a flag reports removes the steering of the party that suffers it, after a little noise for every state \cite{unlimited}, and for states of full rank also for any given number of copies \cite{critical}. With LOCC every steerable state can therefore be made one-way. & The complete converse. If every impossible coincidence has a classical explanation, one invertible filter, without a flag or noise, removes the steering of a party for all POVMs.\\
\noalign{\vskip3pt}\raggedright Theorem 2(a), (b) & The normal form \eqref{S:normal} \cite{verstraete}. A criterion for projective measurements that is exact in the ellipsoid \cite{ens,spectral}, and its extension to all POVMs in a part of it \cite{ens}. Families of states in which filters create or reverse one-way steering \cite{pramanik,hao,ens}. & One set $\mathcal S$ for both directions. The direction under noise on one qubit and the purity rule, up to three outcomes, for all POVMs if $5\%$ of the answers are random, and for all POVMs with one coherence if $|s_3|\le0.95$ or $|s_1|\ge0.39$.\\
\noalign{\vskip3pt}\raggedright Theorem 2(c) & Which Bell-diagonal states are steerable \cite{jevtic,nguyenvu}. The absence of hidden steering for all POVMs for Werner states with $w\lesssim0.366$ \cite{hirsch}. & For every two-qubit state the condition under which some filter enables steering, up to three outcomes or if $5\%$ of the answers are random. For Werner states the exact limit $w=\frac12$ for all POVMs, Eq.~\eqref{S:wernerhalf}.\\
\noalign{\vskip3pt}\raggedright Two qubits, all POVMs & The conjecture that POVMs give no advantage \cite{nguyen}. Models for Bell-diagonal states, first with a loss \cite{bdpovm}, then without loss for Werner states \cite{wernerzc,renner} and in general \cite{unital,ens}. & Let the filter vector of the steering party lie in the ellipsoid \eqref{S:ellipsoid}. Then POVMs in a plane give no advantage, and no POVMs do if the state has one coherence and $|s_3|\le0.95$, or if $5\%$ of the answers are random.\\
\noalign{\vskip3pt}\raggedright Theorem 3(a) & Reversal by filters for one family of two-qubit states \cite{hao}. & Every one-way state of two qubits can be reversed. If a qubit steers by projective measurements, a filter enables its partner, whatever its dimension.\\
\noalign{\vskip3pt}\raggedright Theorem 3(b) & One-way states beyond two qubits, also for all POVMs \cite{quintino,wollmann,zeng,unlimited,twoconstructive}. & States with which one party can steer, while no filter and no LOCC protocol on single pairs enables the other one. In all dimensions $m\ge2$ and $n\ge3$ there is an open set of them for which LOCC on two independent pairs reverses the direction with certainty.\\
\noalign{\vskip3pt}\raggedright Theorem 4 & Steerable bound entangled states \cite{moroder,vb,yuoh,singh,petkov}. Examples of one-way states that follow from results on noise and loss \cite{unlimited,critical,flagged} and whose direction a filter removes (Sec.~V). A state with which a qubit cannot steer behind any filter \cite{pcissue}. Games that many bound entangled pairs always win \cite{huff,petkovgame}. For every $N$ entangled states of two qubits \cite{critical} and open sets of bound entangled states of a qubit and a four-level system \cite{multicopy} with which joint POVMs on $N$ identical pairs do not show steering. & Bound entangled states that are shown to be one-way, after filters or with an intrinsic direction. A party that can steer with such a state can switch off its steering by an invertible filter, without noise or a flag, and the state remains bound entangled. For every $N$ there are open sets with which one party can steer, while no LOCC protocol on $N$ independent pairs, which may be in different states of the set, enables the other one.\\
\noalign{\vskip2pt}\hline
\end{tabular}
\end{minipage}\par\medskip

\section*{VII. Files of the computer-assisted proofs}\label{S:files}
Table~S4 names the ancillary files without which the computer-assisted statements cannot be checked. The programs read their complete input from the data files listed here, and the output files are the logs of complete runs. The file \texttt{CERTIFICATES.md} lists for each statement the command, the compiler options, the assumptions on the arithmetic, the condition for passing, the checksums, and which runs were complete. It also states the purpose of every other file, among them numerical tests on which no proof rests. The script \texttt{reproduce.py} repeats the exact checks, the three longest ones for a sample, and the main numerical tests, and prints one line for each of them. In the programs for Lemma~S5 the ratio $\tau$ is called \texttt{chi}, and in those for Theorem~4 the parameter $\varepsilon$ is called \texttt{eps}.

\medskip\noindent\begin{minipage}{\textwidth}
\centering\small
TABLE S4. Files that belong to computer-assisted proofs. The times refer to one processor core. An asterisk marks the three proofs of which \texttt{reproduce.py} repeats only a sample.\\[3pt]
\footnotesize
\begin{tabular}{l@{\hspace{.7em}}l@{\hspace{.7em}}l@{\hspace{.7em}}l}
\hline\noalign{\vskip3pt}
Statement & Programs, data and outputs & Arithmetic & Time\\
\noalign{\vskip2pt}\hline\noalign{\vskip3pt}
Example after Eq.~\eqref{S:weak} & \texttt{opposite\_directions.py} & fractions & 6 s\\
Lemma S3, numbers & \texttt{visibility\_095.py} & fractions & 1 s\\
Lemma S5, $0.1\le\tau\le20$ & \texttt{critical\_arcs.cpp}, \texttt{elementary.h}, \texttt{critical\_arcs\_output.txt} & intervals & 2.8 h$^*$\\
Lemma S5, $0<\tau\le2.8$ & \texttt{axial\_povm.cpp}, \texttt{elementary.h}, \texttt{axial\_povm\_output.txt} & intervals & 3.1 h$^*$\\
Lemma S5, coverage & \texttt{interval\_proof.py} & & 1 s\\
Corollary S3, constant $0.467$ & \texttt{constant\_0467.py} & integers & 1 s\\
Lemma S7(c), all POVMs, $v\le0.69$ & \texttt{povm\_exact.py}, \texttt{povm\_exact.c}, \texttt{povm\_exact.json}, \texttt{povm\_exact\_output.txt} & integers & 1.9 h$^*$\\
Lemma S7(c), independent counts & \texttt{povm\_exact\_faces.py}, \texttt{povm\_exact\_count.c} & integers & 5 s\\
Lemma S7(c), projective, $v\le0.702$ & \texttt{intrinsic\_projective.py}, \texttt{intrinsic\_projective.json} & fractions & 30 s\\
Test with ten spin measurements & \texttt{few\_settings.py} & integers & 4 s\\
Proposition S6(b), ten states & \texttt{bound\_entangled\_certificate.py}, \texttt{bound\_entangled\_certificate.json} & fractions & 17 s\\
Proposition S6(b), eight states & \texttt{bound\_entangled\_check.py}, \texttt{bound\_entangled\_limit.py} & fractions, $\sqrt2$ & 25 s\\
Eight values of $\delta_t$ & \texttt{bound\_entangled\_limit.py} & integers & 5 s\\
State that tolerates $1.277\%$ & \texttt{three\_probabilities.py} & fractions & 8 s\\
Filters after Eq.~\eqref{S:besym} & \texttt{bound\_entangled\_symmetric.py} & fractions, $\sqrt3$ & 2 s\\
State of Ref.~\cite{yuoh} in Sec.~VI & \texttt{yu\_oh\_state.py} & fractions & 1 s\\
Bell violation of $\rho_{\rm VB}$, Sec.~V & \texttt{bound\_entanglement.py} & fractions, roots & 8 s\\
\noalign{\vskip2pt}\hline
\end{tabular}
\end{minipage}\par\medskip

\end{document}